\documentclass[10pt,twocolumn]{article}

\usepackage[T1]{fontenc}
\usepackage[utf8]{inputenc}
\usepackage[margin=2.0cm]{geometry}
\usepackage{microtype}
\usepackage{amsmath,amssymb}
\usepackage[table]{xcolor}
\usepackage{graphicx}
\usepackage{booktabs}
\usepackage{array}
\usepackage{caption}
\usepackage{algorithm}
\usepackage[noend]{algpseudocode}
\usepackage{enumitem}
\usepackage{titlesec}
\usepackage{tocloft}
\usepackage[numbers,sort&compress]{natbib}
\usepackage{bibunits}   % two separate reference lists in one file
\usepackage[hyphens]{url}
\usepackage[hidelinks]{hyperref}
\graphicspath{{figs/}}
\defaultbibliographystyle{sn-nature}
\defaultbibliography{refs}

\renewcommand{\figurename}{Fig.}
\newcolumntype{Q}{>{\centering\arraybackslash}p{1.22cm}}

\newcommand{\state}{\mathbf{z}}
\newcommand{\obs}{\mathbf{y}}
\newcommand{\obsop}{G}
\newcommand{\cleanstate}{\mathbf{z}}

\newcommand{\nens}{N}
\newcommand{\dimx}{d}
\newcommand{\Rd}{\mathbb{R}^{\dimx}}
\newcommand{\obsnoise}{\boldsymbol{\varepsilon}}
\newcommand{\obscov}{\mathsf{R}}
\newcommand{\Id}{\mathsf{I}}
\newcommand{\misfit}{\Phi}
\NewDocumentCommand{\obsjac}{s O{}}{\IfBooleanTF{#1}{(G_{#2}')^{\top}}{G_{#2}'}}
\newcommand{\gauss}[2]{\mathcal{N}(#1,#2)}
\newcommand{\denoiser}{D_\theta}
\newcommand{\sig}{\sigma}
\newcommand{\lev}{\tau}
\newcommand{\nlev}{T}
\newcommand{\pfode}{PF-ODE}

\newcommand{\score}{\nabla_{\noisy}\log p_{\sig}(\noisy)}
\newcommand{\gaussden}[3]{\mathcal{N}(#1;\,#2,#3)}
\newcommand{\noisy}{\mathbf{u}}
\newcommand{\denoised}{\mathbf{z}^{\mathrm{f}}}
\newcommand{\dmean}{\bar{\mathbf{z}}^{\mathrm{f}}}
\newcommand{\tmean}{\mathbf{m}}
\newcommand{\warm}{\hat{\mathbf{z}}}
\newcommand{\post}{\mathbf{z}^{\mathrm{a}}}
\newcommand{\pos}{\mathbf{z}}
\newcommand{\vel}{\mathbf{v}}
\newcommand{\renoise}{\boldsymbol{\xi}}
\NewDocumentCommand{\Ctw}{s O{}}{\mathsf{C}_{#2}^{\mathrm{tw}\IfBooleanT{#1}{\top}}}
\NewDocumentCommand{\Cens}{s O{}}{\mathsf{C}_{#2}^{\mathrm{ens}\IfBooleanT{#1}{\top}}}
\newcommand{\kstep}{\alpha}
\newcommand{\target}{\pi}
\newcommand{\smooth}{s}
\newcommand{\smoothratio}{r}
\newcommand{\precond}{\mathsf{P}}
\newcommand{\taper}{\mathsf{L}}
\newcommand{\eigmax}{q}
\newcommand{\floor}{\varrho}
\newcommand{\fric}{\gamma}
\newcommand{\wiener}{\mathbf{W}}
\newcommand{\dev}{\mathbf{b}}
\newcommand{\pnoise}{\boldsymbol{\zeta}}
\newcommand{\gdraw}{\boldsymbol{\psi}}
\newcommand{\dstep}{h}
\newcommand{\nsteps}{K}
\newcommand{\retain}{\beta}
\newcommand{\curv}{\mathsf{H}}
\newcommand{\stepfrac}{\kappa}

\newcommand{\dd}{\mathrm{d}}
\newcommand{\T}{^{\top}}
\newcommand{\norm}[1]{\lVert #1 \rVert}
\newcommand{\crps}{\mathrm{CRPS}}
\newcommand{\ssr}{\mathrm{SSR}}
\DeclareRobustCommand{\swatch}[1]{\raisebox{-0.2ex}{\textcolor[HTML]{#1}{\rule{1.6ex}{1.6ex}}}}
\DeclareRobustCommand{\swatchbox}[1]{\raisebox{-0.2ex}{\begingroup\fboxsep=0pt\fboxrule=0.4pt\textcolor{black!35}{\fbox{\textcolor[HTML]{#1}{\rule{1.5ex}{1.5ex}}}}\endgroup}}
\newcolumntype{N}{>{\centering\arraybackslash}p{1.24cm}}
\newcolumntype{M}{>{\centering\arraybackslash}p{0.94cm}}

\algrenewcommand\algorithmicrequire{\textbf{Input:}}
\algrenewcommand\algorithmicensure{\textbf{Output:}}

\begin{document}
\raggedbottom

% =====================================================================
% Main text
% =====================================================================
\begin{bibunit}
\twocolumn[{
  \begin{center}
    {\LARGE\bfseries Principled generative data assimilation through interacting particle sampling\par}
    \vspace{1em}

    {\normalsize
      Zhuo-Ran Liu\textsuperscript{1,2},\;
      Baris Turan\textsuperscript{1,2},\;
      Wolfgang Nowak\textsuperscript{1,3},\;
      Heng Xiao\textsuperscript{1,2,*}\par
    }
    \vspace{0.6em}

    {\small
      \textsuperscript{1}Stuttgart Center for Simulation Science, University of Stuttgart, Stuttgart 70569, Germany\\
      \textsuperscript{2}Institute of Aerospace Thermodynamics, University of Stuttgart, Stuttgart 70569, Germany\\
      \textsuperscript{3}Institute for Modeling Hydraulic and Environmental Systems, University of Stuttgart, Stuttgart 70569, Germany\\[4pt]
      \textsuperscript{*}Corresponding author: \texttt{heng.xiao@simtech.uni-stuttgart.de}
    }
    \vspace{1em}

    \begin{minipage}{0.9\textwidth}
      \begin{abstract}
Predicting complex systems requires assimilating observations into physical simulations. However, with sparse observations, a single state estimate conceals its uncertainty. Such uncertainty is quantified in Bayesian data assimilation using a physical prior. In generative data assimilation, this prior comes from a pretrained diffusion model. Unfortunately, existing methods for conditioning such models often capture the posterior mean but not the full distribution; consequently, principled data assimilation that samples the full posterior remains elusive. To overcome this difficulty, we propose the generative interacting particle sampler (GenIPS), inspired by ensemble-variational assimilation. GenIPS first draws each particle towards observations via a Kalman update informed by the model's denoising uncertainty. These particles then interact through a shared ensemble covariance guiding Langevin sampling of the posterior. Across benchmarks, turbulence, weather and groundwater, GenIPS matches or surpasses competing methods in accuracy, with better-calibrated uncertainty overall. Such calibrated uncertainty can bring generative data assimilation closer to operational forecasting.
      \end{abstract}
      \vspace{0.6cm}

    \end{minipage}
    \vspace{0.6cm}
  \end{center}
}]

Predicting complex physical systems, from atmospheric circulation to groundwater dynamics and turbulent engineering flows, relies on data assimilation, which infers the current state of a system by combining observations with physical simulations.
Data assimilation underpins modern weather forecasting~\cite{Bauer2015-quiet-revolution,Allen2025-aardvark}, water-resource management and many other decisions that society makes under risk.
However, across these settings, observations are often sparse and noisy.
They constrain the system only partially and leave many distinct states consistent with the available data.
In weather forecasting, for example, different atmospheric states consistent with the same ground-based and satellite observations may evolve into markedly different outcomes, ranging from calm conditions to severe storms~\cite{Price2024-gencast,Houtekamer2016-enkf}.
A single best estimate can thus obscure the risk of extreme events.
Assessing this risk requires quantifying the uncertainty across plausible states and their future trajectories~\cite{Wan2026-genfocal}.
This uncertainty is quantified in Bayesian data assimilation through the posterior distribution, which combines prior knowledge of the system with observations~\cite{Stuart2010-bayesian-inverse}.

Classical data assimilation estimates this posterior by alternating between two stages: a forecast stage, in which physical simulations supply the prior, and an analysis stage, which updates that prior with observations.
At the analysis stage, updating unobserved parts of the system relies on prior error covariances.
Variational methods typically use a static background error covariance estimated from past forecast errors~\cite{Bannister2017-envar}, whereas ensemble Kalman methods estimate state-dependent covariances across the current forecast ensemble~\cite{Evensen1994-enkf,Houtekamer2016-enkf}.
However, advancing every ensemble member requires running the physical solver, so computational cost limits the affordable ensemble size.
Small ensembles introduce errors into the estimated covariances and restrict how well they represent the prior distribution~\cite{Houtekamer2016-enkf}.
Pretrained diffusion models can overcome this forecast-stage cost by learning a fixed prior distribution over physical states offline and generating ensembles without further solver runs~\cite{Ho2020-ddpm-neurips,Li2024-lagrangian-turbulence,Wang2026-fundiff,Rozet2023-sda-neurips,Hodyss2026-diffusion-da,Price2024-gencast,Zhou2026-engf}.
Unlike a physical solver, which only evolves individual states, a pretrained diffusion model directly encodes the full prior distribution and thus carries far richer prior information for the analysis stage.
To harness this information, the central challenge in generative data assimilation is how to condition the pretrained diffusion model on observations so that the generated states accurately represent the posterior distribution~\cite{Janati2025-dps-mc-survey,Turan2026-daps-e}.

Conditioning a pretrained diffusion model on observations can be achieved either by retraining the model or by guiding its sampling process without retraining.
Training-based methods~\cite{Oommen2026-adv-no} fine-tune the diffusion model or learn an auxiliary guidance network on paired state-observation data~\cite{Denker2024-deft,Venkatraman2024-rtb}.
Once trained, they sample rapidly, but they remain tied to the observation setup seen during training.
On the other hand, training-free posterior samplers keep the pretrained diffusion model fixed and introduce observations only at sampling time, allowing one pretrained diffusion model to handle diverse observation setups~\cite{Janati2025-dps-mc-survey,Du2024-confild}.
In practice, observation setups vary widely, so this work focuses on training-free posterior samplers.

A central challenge for training-free posterior samplers is that observations relate directly to the clean physical state rather than to intermediate noisy states along the diffusion process.
Many plausible clean states can produce the same noisy state, so each noisy state defines a conditional distribution over clean states.
How a sampler approximates the uncertainty of this distribution plays the role of the background error covariance in classical data assimilation, governing how observations update unobserved variables.
Early samplers collapse this conditional distribution to a single clean estimate and evaluate the observation likelihood there~\cite{Chung2023-dps-iclr}, whereas subsequent schemes place a fixed isotropic Gaussian covariance around that estimate~\cite{Song2023-pigdm,Rozet2023-sda-neurips}.
Moment matching posterior sampling (MMPS) computes a full, state-dependent Gaussian covariance from the diffusion model via Tweedie's formula~\cite{Efron2011-tweedie,Boys2023-tmpd-arxiv,Rozet2024-diem-neurips}, capturing prior correlations across the state at the cost of differentiating the diffusion model at every reverse level.
Unlike those methods, decoupled annealing posterior sampling (DAPS) mirrors classical data assimilation by updating clean states rather than noisy ones~\cite{Zhang2025-daps-cvpr}.
At each reverse level, it fully denoises the noisy state and assimilates observations on the resulting clean state via Langevin Monte Carlo updates before re-noising.
Nevertheless, DAPS still approximates the conditional distribution around the denoised state by an isotropic Gaussian.
Despite their different approximations, these methods all evolve each generated state as an independent particle.
Therefore, they rely on a single-particle covariance rather than an ensemble covariance.
In analogy with classical data assimilation, we refer to them as variational-type samplers.

In contrast, ensemble-type samplers evolve a group of particles jointly, estimating state correlations directly from the ensemble without differentiating the diffusion model.
Early ensemble Kalman guidance uses this strategy only to locate a single maximum a posteriori estimate and thus cannot sample the posterior distribution~\cite{Zheng2025-enkg-tmlr}.
A recent derivative-free sampler called Blade samples the full posterior by moving all particles jointly with Langevin updates scaled by the ensemble covariance~\cite{Zheng2025-blade-arxiv}, building on ensemble-preconditioned Langevin dynamics~\cite{Leimkuhler2018-ensemble-precond} and ensemble Kalman samplers~\cite{GarbunoInigo2020-eks,GarbunoInigo2020-aldi}.
However, in high-dimensional systems, a small ensemble restricts each update to the directions spanned by the ensemble~\cite{Evensen2022-da-fundamentals}.
Moreover, because Blade is derivative-free, it replaces gradients of the observation operator with a linearised ensemble approximation, which introduces errors when observations are nonlinear~\cite{Zheng2025-blade-arxiv,GarbunoInigo2020-eks,GarbunoInigo2020-aldi}.
Other Monte Carlo methods avoid these approximations by weighting and resampling particles directly, either during denoising~\cite{Wu2023-tds,Kelvinius2025-ddsmc} or after generation~\cite{Wei2026-surge}.
Although asymptotically accurate, these methods become computationally expensive and unstable in high dimensions because the weights collapse onto a few particles~\cite{Snyder2008-pf,vanLeeuwen2019-pf}.
As a result, on challenging high-dimensional inverse problems, existing diffusion-based posterior samplers often struggle to capture the full posterior distribution despite producing accurate mean estimates~\cite{Zach2025-dps-benchmark,Qiu2026-posterior-fidelity,Yao2026-posteriorbench-arxiv}.

\begin{figure*}[tp]
\centering
\includegraphics[width=130mm]{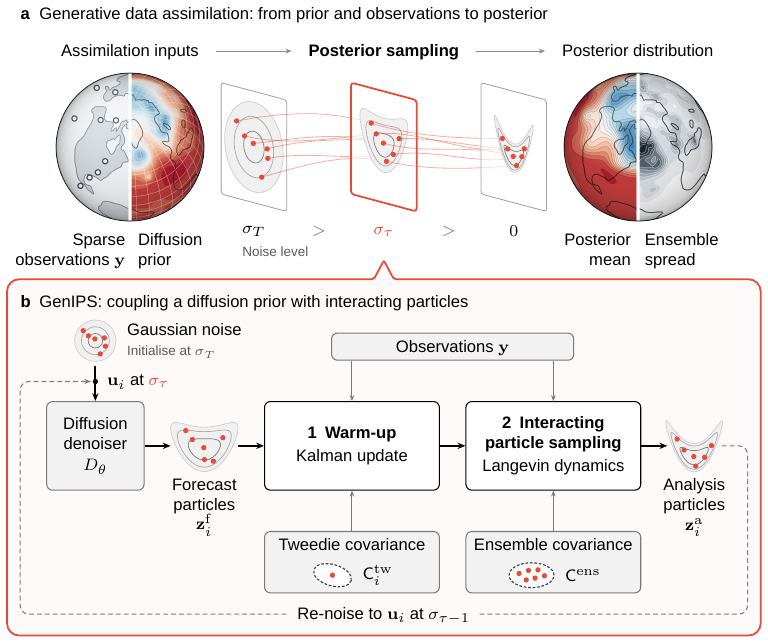}
\caption{\textbf{GenIPS performs generative data assimilation by coupling a pretrained diffusion prior with interacting particles.}
\textbf{a}, Generative data assimilation, illustrated on a global weather case.
Sparse observations~$\mathbf{y}$ and a pretrained diffusion prior guide an ensemble across decreasing noise levels from~$\sigma_T$ to~$0$ into a posterior distribution summarised by its mean and spread.
\textbf{b}, The GenIPS assimilation cycle at noise level~$\sigma_\tau$, where each particle~$i$ alternates between a noisy state~$\mathbf{u}_i$ and clean states~$\mathbf{z}_i^{\mathrm f}$ and~$\mathbf{z}_i^{\mathrm a}$.
Particles enter the denoiser~$D_\theta$ as Gaussian noise only at the initial level~$\sigma_T$, and re-enter via the dashed return loop at all subsequent levels.
At each level, denoiser~$D_\theta$ maps each noisy particle~$\mathbf{u}_i$ to a forecast particle~$\mathbf{z}_i^{\mathrm f}$.
Step~1 pulls each forecast particle towards the observations~$\mathbf{y}$ via a Kalman update using its local Tweedie covariance~$\mathsf{C}_i^{\mathrm{tw}}$.
Step~2 then refines the ensemble through Langevin dynamics guided by the ensemble covariance~$\mathsf{C}^{\mathrm{ens}}$, yielding analysis particles~$\mathbf{z}_i^{\mathrm a}$ that are re-noised to~$\sigma_{\tau-1}$ for the next noise level.}
\label{fig:method}
\end{figure*}

In classical data assimilation, hybrid ensemble-variational methods combine static background covariances with ensemble covariances to gain the benefits of both~\cite{Bannister2017-envar}.
Inspired by this hybrid principle, we introduce the generative interacting particle sampler (GenIPS) as its generative counterpart (Fig.~\ref{fig:method}).
Rather than relying on variational-type or ensemble-type conditioning alone, GenIPS unites distribution-level information from both the pretrained diffusion prior and the evolving ensemble with individual particle updates.
At each noise level, GenIPS first pulls each denoised particle independently towards the observations using a particle-specific local covariance derived from the diffusion model.
The particles then interact through a shared preconditioner built from the ensemble covariance, scaling Langevin updates so particles explore uncertain directions more freely~\cite{Leimkuhler2018-ensemble-precond}.
We evaluate GenIPS against representative variational-type (DAPS and MMPS) and ensemble-type (Blade) samplers across five physical systems, spanning two idealised benchmarks with reference posteriors and three high-dimensional applications with only true states: turbulent convection, global weather and groundwater hydrology.
Across these systems, GenIPS matches or surpasses competing samplers in accuracy while providing more consistently calibrated uncertainty, showing how hybrid generative conditioning enables reliable posterior sampling across physical scales.

\section*{GenIPS}\label{sec:GenIPS}

GenIPS performs generative data assimilation by combining a pretrained diffusion prior with sparse, noisy observations~$\mathbf{y}$ to sample the posterior distribution with an ensemble of~$N$ particles (Fig.~\ref{fig:method}a).
Like classical ensemble data assimilation, this framework uses a prior ensemble to quantify uncertainty, but replaces the physical forecast model with a pretrained diffusion model that generates clean physical states from Gaussian noise by repeatedly applying a denoiser~$D_\theta$.
Following the decoupled annealing strategy of DAPS~\cite{Zhang2025-daps-cvpr}, GenIPS initialises its particles from Gaussian noise at~$\sigma_T$ and guides them across decreasing noise levels~$\sigma_\tau$ through one forecast-and-analysis cycle per level (Fig.~\ref{fig:method}b).
Within each cycle, GenIPS first calls the denoiser~$D_\theta$ a few times to integrate the probability-flow ordinary differential equation, mapping each noisy particle~$\mathbf{u}_i$ to a denoised forecast particle~$\mathbf{z}_i^{\mathrm f}$~\cite{Song2021-score-sde-iclr}.
Working on these clean forecast particles allows the observations~$\mathbf{y}$ to enter directly through the observation operator, just as in classical data assimilation.
GenIPS then assimilates the observations in two steps, warm-up and interacting particle sampling (Steps~1 and~2, respectively, in Fig.~\ref{fig:method}b), turning these forecast particles into intermediate analysis particles~$\mathbf{z}_i^{\mathrm a}$.
Finally, along the dashed return loop, it re-noises the analysis particles to~$\sigma_{\tau-1}$ for the next noise level and repeats the cycle until noise reaches zero, yielding the final posterior ensemble.

In Step~1, the particles do not interact: GenIPS pulls each forecast particle~$\mathbf{z}_i^{\mathrm f}$ independently towards the observations~$\mathbf{y}$ through a single Kalman warm-up update~\cite{Rozet2024-diem-neurips}.
Because each forecast particle is denoised without the observations, it can start far from the high-likelihood region when the prior is broad.
The Kalman update bridges this gap using each particle's local Tweedie covariance~$\mathsf{C}_i^{\mathrm{tw}}$ as its background error covariance.
This covariance is computed from~$D_\theta$ and its Jacobian at~$\mathbf{u}_i$, quantifying the conditional uncertainty of the clean state given~$\mathbf{u}_i$.
Where the diffusion prior tightly constrains a direction, covariance~$\mathsf{C}_i^{\mathrm{tw}}$ assigns low variance and the update moves the particle little.
Where the prior is uncertain,~$\mathsf{C}_i^{\mathrm{tw}}$ assigns high variance and allows larger shifts towards the observations.
This single update moves every particle rapidly into the high-likelihood region.
However, it relies on a local Gaussian approximation and a linearised observation operator, so it misses non-Gaussian prior structure and cannot calibrate ensemble spread on its own.

In Step~2, GenIPS moves from independent updates to interacting particle sampling to correct these approximations.
Rather than evolving each particle in isolation, interacting particle systems evolve an ensemble jointly so that each particle's updates draw on collective statistics of the ensemble.
Ensemble Kalman samplers are one widely studied realisation of this general Monte Carlo framework~\cite{GarbunoInigo2020-eks,GarbunoInigo2020-aldi,Leimkuhler2018-ensemble-precond}.
In GenIPS, this interaction enters through a shared preconditioner~$\mathsf{P}$ built from the ensemble covariance~$\mathsf{C}^{\mathrm{ens}}$ of the forecast particles~$\mathbf{z}_i^{\mathrm f}$.
Starting from each warmed-up particle, GenIPS runs underdamped Langevin dynamics to sample the conditional posterior over clean states~$\mathbf{z}$ given~$\mathbf{u}_i$ and~$\mathbf{y}$, producing the analysis particle~$\mathbf{z}_i^{\mathrm a}$~\cite{Leimkuhler2013-baoab,Leimkuhler2018-ensemble-precond}.
Unlike standard overdamped Langevin updates, these dynamics retain momentum across iterations, helping particles traverse flat or elongated regions of the posterior more efficiently~\cite{Tan2026-pickles-arxiv}.
By scaling these updates with~$\mathsf{P}$, GenIPS lets particles take larger steps along directions where the ensemble disagrees and smaller steps where it agrees, capturing non-Gaussian structure and giving a better-calibrated ensemble spread.

GenIPS translates the principle of hybrid ensemble-variational data assimilation~\cite{Bannister2017-envar}, which blends static and ensemble covariances inside one optimisation, into two sequential steps.
The diffusion model's local Tweedie covariance directs each particle's warm-up, while the shared ensemble covariance scales the subsequent interacting particle sampling.
Together, these two steps balance prior accuracy with ensemble exploration to give both accurate states and reliable posterior uncertainty.
Mathematical formulations are given in Methods, with numerical details and problem-specific configurations in Supplementary Information.

\section*{Overall performance across physical systems}\label{sec:results-overview}

\begin{figure*}[tp]
\centering
\includegraphics[width=130mm]{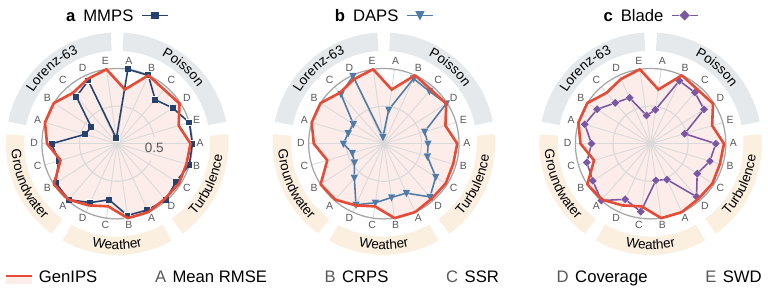}
\caption{\textbf{GenIPS outperforms DAPS and Blade across most metrics, while matching MMPS in accuracy and improving calibration overall.}
Comparison of GenIPS with \textbf{a}, MMPS, \textbf{b}, DAPS and \textbf{c}, Blade across five physical systems named along the outer edge.
Grey arcs mark the two benchmarks with reference posteriors, and yellow arcs mark the three applications evaluated against true states.
Spokes show the five metrics: A, mean RMSE; B, CRPS; C, SSR; D, 90\% interval coverage; and E, SWD on the two benchmarks.
Every metric is normalised so that the outer ring at $1.0$ is best.
For each metric value $c$, mean RMSE, CRPS and SWD are plotted as $c_{\min}/c$ relative to the lowest value $c_{\min}$ among the four samplers, while SSR and 90\% coverage are plotted as $\min(c/c^*,\, c^*/c)$ relative to their target $c^*$, where $c^*=1.0$ for SSR and $c^*$ for 90\% coverage is adjusted below 90\% for finite ensemble size (Supplementary Information).}
\label{fig:overview}
\end{figure*}

Across five diverse physical systems, GenIPS outperforms representative variational-type samplers (DAPS and MMPS) and an ensemble-type sampler (Blade) overall (Fig.~\ref{fig:overview}; Table~\ref{tab:accuracy-spread}).
These five systems span two idealised benchmarks with reference posterior distributions, Lorenz-63~\cite{Lorenz1963-deterministic} and Poisson source inversion~\cite{Yao2026-posteriorbench-arxiv}, allowing direct distributional comparisons.
They also include three high-dimensional applications, turbulent Rayleigh--B\'enard convection~\cite{burns2020dedalus,Turan2026-daps-e}, global ERA5 weather~\cite{Rasp2024-weatherbench2} and continental US groundwater~\cite{ONeill2021-parflow-conus}, where we evaluate each sampler against true physical states.
Because no single scalar captures every facet of a posterior ensemble, we assess both accuracy and uncertainty calibration across these systems.
Mean accuracy is measured by ensemble-mean root-mean-square error (mean RMSE).
Overall ensemble accuracy is measured by the continuous ranked probability score (CRPS)~\cite{Ferro2014-fair-crps,Gneiting2007-proper-scores}, which extends absolute error from a single estimate to the ensemble distribution of each variable.
A lower CRPS reflects both smaller errors and better-calibrated spread.
Uncertainty calibration is measured directly by 90\%~interval coverage and the spread-skill ratio (SSR)~\cite{Fortin2014-spread-skill}, which compares the ensemble spread, defined as the ensemble standard deviation, with the ensemble-mean error.
On the two idealised benchmarks, we additionally measure joint distributional distance to the reference posterior using the sliced Wasserstein distance (SWD)~\cite{Bonneel2015-sliced-wasserstein}.

Across all five metrics, we compare GenIPS against MMPS, DAPS and Blade in three pairwise radar plots, normalising every metric from zero at the centre to one at the outer ring so that further out is always better (Fig.~\ref{fig:overview}).
GenIPS outperforms DAPS and Blade on nearly every combination of system and metric (Fig.~\ref{fig:overview}b,c).
Against MMPS, GenIPS matches accuracy closely overall while improving uncertainty calibration on most systems (Fig.~\ref{fig:overview}a).

To quantify these differences across all five systems, we focus on two primary metrics: CRPS for overall ensemble accuracy and SSR for spread calibration (Table~\ref{tab:accuracy-spread}).
GenIPS achieves lower CRPS than DAPS and Blade on every system.
In particular, it cuts CRPS by more than half relative to DAPS on \mbox{Lorenz-63} and groundwater, and relative to Blade on weather.
Compared with MMPS, GenIPS achieves similar CRPS across four systems and reduces it by more than half on \mbox{Lorenz-63}.
For spread calibration, where an SSR of~$1.0$ is ideal, GenIPS remains closest to this target overall.
Competing samplers produce spreads that are too wide, drifting above~$1.0$ for Blade on turbulence and MMPS on \mbox{Lorenz-63}, or too narrow, falling below~$1.0$ for DAPS on groundwater.
Although Blade sits slightly nearer~$1.0$ in SSR on weather and groundwater cases, it yields substantially lower 90\%~coverage than GenIPS.
Because an SSR near~$1.0$ alone does not guarantee posterior fidelity~\cite{Dirkson2026-reliability}, mean RMSE, 90\%~coverage and SWD remain essential for a complete assessment (Fig.~\ref{fig:overview}).

\begin{table*}[tp]
\centering
\caption{\textbf{Overall ensemble accuracy and spread calibration across all five physical systems.}
Left: CRPS of each competing sampler divided by that of GenIPS, where values above~$1.0$ favour GenIPS and values below~$1.0$ favour the comparator.
Right: spread-skill ratio, or ratio to the exact reference spread on Poisson, where $1.0$ indicates calibrated spread, values below~$1.0$ are too narrow and values above~$1.0$ are too wide.
Cell shading follows a shared log scale centred at~$1.0$: \mbox{\swatch{98A3AF}\,$0.5$, \swatchbox{FFFEFE}\,$1.0$, \swatch{F6CFB0}\,$1.5$, \swatch{EFA973}\,$2.0$}.}
\label{tab:accuracy-spread}
\footnotesize
\setlength{\tabcolsep}{3.5pt}
\renewcommand{\arraystretch}{1.35}
\begin{tabular}{@{}l@{\hspace{10pt}} QQQ @{\hspace{14pt}} Q@{\hspace{10pt}}QQQ@{}}
\toprule
 & \multicolumn{3}{c}{\textbf{Ensemble accuracy} (CRPS ratio)} & \multicolumn{4}{c}{\textbf{Spread calibration} (SSR)} \\[-3pt]
 & \multicolumn{3}{c}{{\fontsize{6}{7}\selectfont\textcolor{black!65}{Above $1.0$: GenIPS better}}} & \multicolumn{4}{c}{{\fontsize{6}{7}\selectfont\textcolor{black!65}{Closer to $1.0$: better}}} \\
\cmidrule(lr){2-4} \cmidrule(lr){5-8}
Problem & MMPS & DAPS & Blade & \multicolumn{1}{c}{\textbf{GenIPS}} & MMPS & DAPS & Blade \\
\midrule
Lorenz-63   & \cellcolor[HTML]{E8873E}2.44 & \cellcolor[HTML]{EEA369}2.07 & \cellcolor[HTML]{FBECE0}1.18 & \cellcolor[HTML]{F1F3F5}0.89 & \cellcolor[HTML]{FAE8D9}1.21 & \cellcolor[HTML]{FCEFE4}1.15 & \cellcolor[HTML]{D6DCE1}0.72 \\
Poisson     & \cellcolor[HTML]{FFFEFE}1.00 & \cellcolor[HTML]{FEF9F5}1.05 & \cellcolor[HTML]{FDF5EE}1.09 & \cellcolor[HTML]{FEF9F5}1.05 & \cellcolor[HTML]{E1E6EA}0.77 & \cellcolor[HTML]{FDF6F0}1.08 & \cellcolor[HTML]{F3F5F7}0.90 \\
Turbulence  & \cellcolor[HTML]{FAFBFC}0.96 & \cellcolor[HTML]{F5C8A4}1.59 & \cellcolor[HTML]{FBECE0}1.17 & \cellcolor[HTML]{FDFDFE}0.98 & \cellcolor[HTML]{FDF7F2}1.07 & \cellcolor[HTML]{FAE8D9}1.22 & \cellcolor[HTML]{F8DBC2}1.36 \\
Weather     & \cellcolor[HTML]{FEFAF7}1.04 & \cellcolor[HTML]{F8D9BF}1.39 & \cellcolor[HTML]{EEA56D}2.03 & \cellcolor[HTML]{EBEEF1}0.84 & \cellcolor[HTML]{DDE2E7}0.75 & \cellcolor[HTML]{E4E8EC}0.79 & \cellcolor[HTML]{F5F6F8}0.91 \\
Groundwater & \cellcolor[HTML]{FEFCF9}1.03 & \cellcolor[HTML]{ED9E60}2.14 & \cellcolor[HTML]{FDF5EE}1.09 & \cellcolor[HTML]{E3E7EB}0.78 & \cellcolor[HTML]{E7EAEE}0.81 & \cellcolor[HTML]{7C8895}0.44 & \cellcolor[HTML]{F1F3F5}0.88 \\
\bottomrule
\end{tabular}
\end{table*}

\section*{Posterior sampling on benchmarks and applications}\label{sec:results-cases}

We examine the five systems individually, first on two benchmarks with reference posteriors and then on three high-dimensional applications.

\subsection*{Benchmarks with reference posteriors}\label{sec:results-reference}

\begin{figure*}[tp]
\centering
\includegraphics[width=130mm]{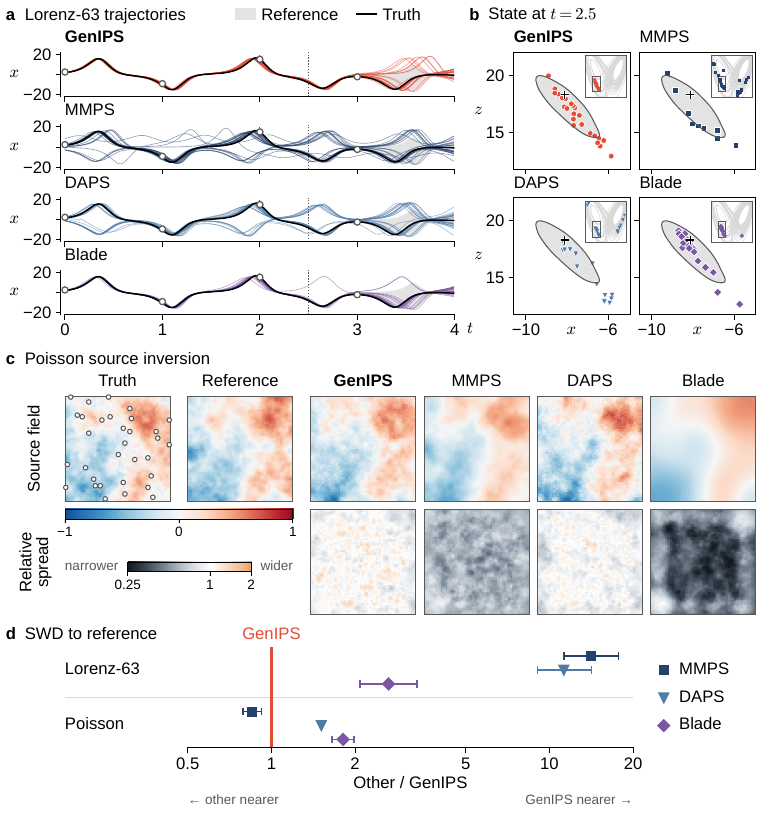}
\caption{\textbf{Direct comparisons against reference posteriors on Lorenz-63 and Poisson.}
Reference posteriors come from a particle smoother on Lorenz-63 and exact draws on Poisson.
\textbf{a}, Representative Lorenz-63 trajectories, with the 5--95\% reference band in grey, true state in black, ensemble members as thin lines and observations as circles.
\textbf{b}, Phase-space state at~$t = 2.5$, showing the 90\%~reference region in grey, true state as a cross and full-attractor insets.
\textbf{c}, Representative Poisson case, showing the true source field with observation sites, one reference draw and one posterior sample from each sampler in the top row, and the pointwise sampler-to-reference standard deviation ratio with white at~$1.0$ in the bottom row.
\textbf{d}, Summary SWD ratios of each competing sampler divided by GenIPS across independent test cases, where values above~$1.0$ favour GenIPS.
Error bars denote 90\% bootstrap confidence intervals across test cases, with intervals narrower than a marker omitted (Methods; Supplementary Information).}
\label{fig:reference}
\end{figure*}

On the chaotic Lorenz-63 system, small errors grow rapidly between observation times, so a reliable sampler must widen its spread across unobserved gaps and contract whenever observations arrive.
Rather than evolving the system autoregressively, each sampler generates the entire trajectory window jointly as a single state.
To evaluate these trajectories, we compute a reference posterior with a particle smoother.
In a representative test case, GenIPS trajectories track this reference closely across both observed and unobserved segments (Fig.~\ref{fig:reference}a).
Halfway between observations, at $t = 2.5$, GenIPS is the only sampler that keeps every particle on the correct attractor wing around the reference region, whereas MMPS and DAPS scatter many trajectories onto the opposite wing (Fig.~\ref{fig:reference}b).
Blade clusters tightly inside the reference region, yet still sends a stray trajectory onto the wrong wing and under-disperses across the test set (Fig.~\ref{fig:reference}a,b).
To test reliability beyond a single example, we repeat this comparison across 60 independent test cases, each with a different true trajectory and noisy observations.
Across this test set, GenIPS achieves the lowest SWD to the reference posterior, with the competing-to-GenIPS SWD ratio and its 90\% bootstrap confidence interval remaining well above $1.0$ for every other sampler (Fig.~\ref{fig:reference}d).

In our second benchmark, two-dimensional Poisson source inversion~\cite{Yao2026-posteriorbench-arxiv}, each sampler infers a hidden spatial source field from sparse observations of its potential.
Because the Poisson equation and sparse point measurements are linear, pairing them with a Gaussian mixture prior yields an exact closed-form posterior from which we draw reference states directly.
In a representative case, individual posterior samples from GenIPS, MMPS and DAPS capture both the large-scale source pattern and fine spatial texture of the reference, whereas Blade produces an overly smooth field that loses small-scale detail (Fig.~\ref{fig:reference}c, top).
Pointwise relative spread, where white marks agreement with the reference spread, separates the samplers further (Fig.~\ref{fig:reference}c, bottom).
GenIPS stays close to $1.0$ across the domain with mild local over-dispersion, whereas MMPS shrinks spread almost uniformly and Blade suppresses variability across the interior.
Across 64 independent test source fields, GenIPS achieves clearly lower SWD than DAPS and Blade.
Although its SWD is slightly higher than that of MMPS, GenIPS delivers better-calibrated overall spread and 90\% coverage (Figs.~\ref{fig:overview} and~\ref{fig:reference}d; Table~\ref{tab:accuracy-spread}).

\subsection*{Applications without reference posteriors}\label{sec:results-applications}

\begin{figure*}[tp]
\centering
\includegraphics[width=130mm]{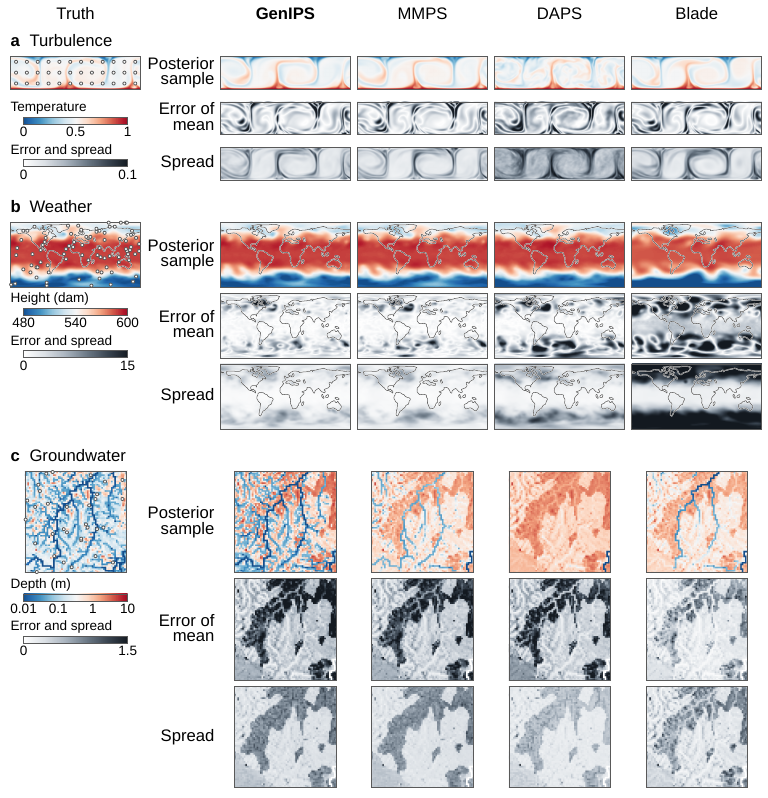}
\caption{\textbf{Physical fields, ensemble-mean error and ensemble spread on three high-dimensional applications.}
Each application shows the true field alongside one posterior sample, the absolute error of the ensemble mean and the ensemble spread.
The error and spread panels share a common colour scale to visualise spread calibration, as calibrated spread matches the ensemble-mean error in magnitude.
Circles on each true field mark the observation sites, covering about 1\% of the grid.
Representative cases are selected by the median GenIPS-to-MMPS CRPS ratio.
\textbf{a}, Turbulence: Rayleigh--B\'enard convection temperature after the observation window, observed on a regular grid, drawn coarser for clarity.
\textbf{b}, Weather: global ERA5~500~hPa geopotential height in decametres, where~\mbox{$1~\mathrm{dam}=10~\mathrm{m}$}, at~\mbox{$t=84$~h} within the assimilation window, observed at sparse random columns.
\textbf{c}, Groundwater: continental US water-table depth on a logarithmic scale at forecast end, observed at sparse random wells.}
\label{fig:applications}
\end{figure*}

In the three high-dimensional applications, where no reference posterior exists, we assimilate sparse observations covering about~1\% of the spatial grid and assess individual posterior samples alongside ensemble-mean error and ensemble spread (Fig.~\ref{fig:applications}).
Within each system, the error and spread panels share a common colour scale to visualise spread calibration, since a calibrated ensemble matches its spread in magnitude to the ensemble-mean error, consistent with an SSR of~$1.0$.
In turbulent Rayleigh--B\'enard convection, observed on a regular grid, GenIPS and MMPS capture the rising and sinking thermal plumes while concentrating spread along their sharp, high-error edges (Fig.~\ref{fig:applications}a).
Blade yields a broadly similar temperature field with moderately larger errors and wider spread, whereas DAPS introduces spurious flow structures and overly wide spread across the domain.
As in turbulence, GenIPS and MMPS perform best on global ERA5 weather assimilation, observed at sparse random atmospheric columns (Fig.~\ref{fig:applications}b).
Both capture the large-scale circulation in 500~hPa geopotential height with small ensemble-mean errors and similar spread.
In contrast, DAPS shows larger regional errors, while Blade exhibits substantial errors and excessive spread at high latitudes.

In continental US groundwater forecasting, observed at sparse random wells, GenIPS stands out in the physical fidelity of its individual water-table fields (Fig.~\ref{fig:applications}c).
Although MMPS and Blade achieve comparable aggregate errors across the test set, only GenIPS preserves the full branching network of shallow river valleys in this representative tile, while competing samplers capture only fragments of this drainage pattern.
GenIPS also concentrates its spread in the high-error regions, whereas DAPS suppresses spread across the entire tile.

Across the full test sets of all three high-dimensional applications, GenIPS outperforms DAPS and Blade in both accuracy and uncertainty calibration (Figs.~\ref{fig:overview} and~\ref{fig:applications}).
Compared with MMPS, GenIPS achieves comparable accuracy while delivering better uncertainty calibration overall.
In particular, GenIPS gives better-calibrated ensemble spread on turbulence and weather, higher 90\% interval coverage on groundwater, and sharper physical structure in the representative groundwater case.

\section*{Roles of warm-up and interacting particle sampling}\label{sec:results-parts}

\begin{figure*}[tp]
\centering
\includegraphics[width=130mm]{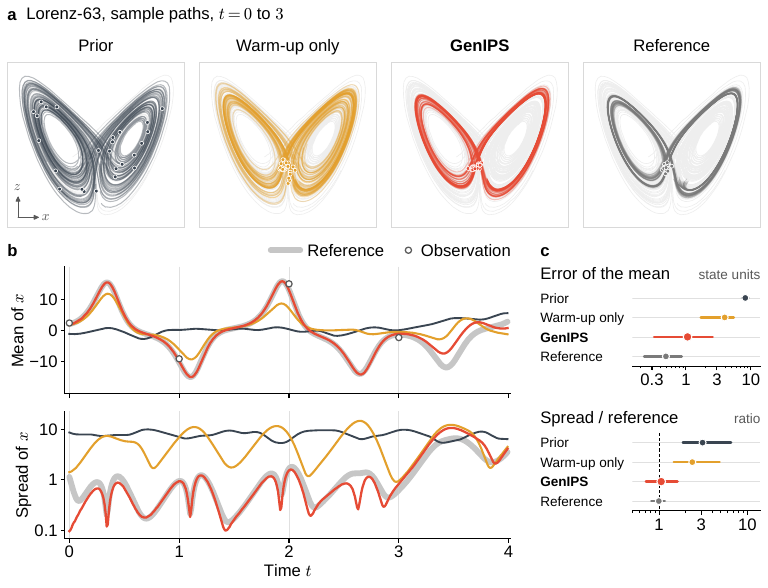}
\caption{\textbf{Roles of warm-up and interacting particle sampling on Lorenz-63.}
Prior, warm-up only and GenIPS are final ensembles from separately run samplers, compared against the particle-smoother reference.
\textbf{a}, Sample trajectories of 25 ensemble members in the $(x, z)$ plane over the observation window for a representative test case, with dots marking states at~$t = 3$ and pale grey lines showing the full prior.
\textbf{b}, Ensemble mean and spread of~$x$ over time for the same case, with the reference in grey and observations as circles.
\textbf{c}, Ensemble-mean error and spread ratio relative to the reference across the test set, showing medians as dots and 5th to 95th percentiles as bars.
The reference row reflects finite-sample variation of~\mbox{25-member} draws.}
\label{fig:mechanism}
\end{figure*}

Across these benchmarks and applications, GenIPS sustains strong accuracy and well-calibrated uncertainty.
To see how its two assimilation steps produce this behaviour, we dissect Lorenz-63 against the particle-smoother reference by comparing three separately run ensembles: the unconditional diffusion prior, warm-up alone and full GenIPS (Fig.~\ref{fig:mechanism}).
In phase space, warm-up pulls trajectories from the diffusion prior towards the observed region, whereas adding interacting particle sampling tightens them into bundles matching the reference (Fig.~\ref{fig:mechanism}a).
Over time, warm-up alone captures the coarse timing of the trajectory swings, yet leaves the ensemble mean damped and the spread far too wide (Fig.~\ref{fig:mechanism}b).
With interacting particle sampling added, full GenIPS tracks both the reference mean and the sharp contraction of spread at observations and expansion between them.
Across the full Lorenz-63 test set, warm-up lowers both ensemble-mean error and excess spread relative to the prior, yet leaves large gaps in both.
Interacting particle sampling then reduces the remaining ensemble-mean error sharply towards the finite-sample reference floor and aligns ensemble spread with the reference (Fig.~\ref{fig:mechanism}c).

Ablations across the five systems show that this division of labour holds across physical scales (Supplementary Information).
The warm-up step supplies an informed initialisation that is most valuable on high-dimensional fields: it changes CRPS little on the two lower-dimensional benchmarks, but cuts CRPS by roughly 25\% on turbulence and nearly 30\% on groundwater.
However, even where the warm-up captures the mean state well, its local Gaussian update leaves ensemble spread miscalibrated.
Interacting particle sampling corrects this spread mismatch and reduces remaining benchmark error.
On \mbox{Lorenz-63}, it cuts CRPS by over~40\% while contracting the overly wide warm-up ensemble onto the reference spread (Fig.~\ref{fig:mechanism}b,c).
On systems where the warm-up already estimates the mean well, such as weather, interacting particle sampling contributes primarily to uncertainty calibration, expanding an overly narrow warm-up ensemble towards the target spread.

This division of labour succeeds because practical posterior sampling must balance two distinct sources of error.
Target error arises from approximating the posterior distribution, whereas sampling error arises from exploring that distribution in a finite number of Langevin iterations.
Warm-up alone incurs large target error through its local Gaussian approximation, so GenIPS retains the pretrained diffusion prior inside the Step~2 target distribution, introducing only mild prior smoothing for tractability (Methods).
Conversely, sampling that target directly in a short Langevin chain incurs large sampling error, which GenIPS curbs by pairing warm-up initialisation with ensemble preconditioning.
By scaling Langevin updates along directions of ensemble uncertainty, ensemble preconditioning widens spread on weather by nearly~20\% towards calibration compared with unpreconditioned sampling (Supplementary Information).
Preserving a faithful target distribution while suppressing sampling error thus explains why GenIPS outperforms samplers that oversimplify the posterior or struggle to sample it accurately.

\section*{Discussion}\label{sec:discussion}

GenIPS extends the hybrid ensemble-variational principle of classical data assimilation~\cite{Bannister2017-envar} to generative modelling by pairing distribution-level information with individual particle updates.
Specifically, it draws distribution-level information from two sources: the pretrained diffusion prior, which encodes the prior distribution directly, and the evolving particle ensemble.
GenIPS applies these two sources sequentially across a warm-up step and an interacting particle sampling step.
Across five physical systems, the warm-up step uses the diffusion model's local covariance to pull forecast particles rapidly towards the observations, supplying an accurate initialisation on high-dimensional fields.
Interacting particle sampling~\cite{Leimkuhler2018-ensemble-precond,GarbunoInigo2020-eks,Liu2025-ekhmc} then uses the shared ensemble covariance inside preconditioned Langevin dynamics to refine state estimates and ensemble spread, correcting the miscalibration left by the warm-up.

Despite these gains, two methodological limitations remain.
First, like other diffusion-based samplers, GenIPS cannot directly apply a Metropolis-Hastings acceptance test to remove discretisation bias from finite Langevin step sizes~\cite{Sprungk2025-metropolis-ips}.
This restriction arises because diffusion models provide only the gradient of the log-prior, known as the score, rather than a tractable prior density.
Without access to this density, exact Metropolis corrections require moving acceptance tests to a space with a known prior, such as the initial Gaussian noise space~\cite{Xia2026-nhmc}, or using likelihood-only proposals~\cite{Takao2026-waltz-arxiv}.
Second, enforcing the exact clean prior inside Step~2 requires evaluating the diffusion score near zero noise, where it becomes numerically stiff and difficult to sample in a few iterations.
GenIPS thus replaces the clean prior score with a mildly noise-smoothed score, trading target accuracy against sampling ease: stronger smoothing widens the target distribution away from the true posterior, whereas weaker smoothing reintroduces stiffness that a short Langevin chain cannot sample reliably.

More broadly, the main strength of training-free posterior sampling lies in separating prior training from data assimilation.
Once a diffusion or flow-matching foundation model is trained on a physical system, it can support diverse observation setups and inference tasks without retraining.
However, turning such models into trustworthy scientific tools requires more than generating plausible physical states: it requires quantifying the uncertainty that remains under sparse observations.
GenIPS illustrates how classical data-assimilation principles can be brought to modern generative modelling. The result is a step towards principled generative data assimilation, which samples the full posterior and thus turns pretrained state generators into calibrated inference engines across the physical sciences.

\section*{Methods}\label{sec:methods}

\subsection*{Problem formulation}\label{sec:methods-setup}

Our goal is to sample an ensemble of~$N$ plausible physical states~$\mathbf{x}$ consistent with sparse, noisy observations~$\mathbf{y}$.
We represent each clean state by a vector~$\mathbf{z}\in\mathbb{R}^d$, either directly in physical space with~$\mathbf{z}=\mathbf{x}$ or in the latent space of a pretrained autoencoder.
With a differentiable observation operator~$G$ and Gaussian noise~$\boldsymbol{\varepsilon}$ of covariance~$\mathsf{R}$, the observations satisfy
\begin{equation}
\mathbf{y}=G(\mathbf{z})+\boldsymbol{\varepsilon},\quad \boldsymbol{\varepsilon}\sim\mathcal{N}(0,\mathsf{R}).
\label{eq:obs}
\end{equation}
In latent-space problems, operator~$G$ composes the frozen decoder with the physical observation operator.
Combining this likelihood with the prior~$p(\mathbf{z})$ defines the target posterior
\begin{equation}
\begin{aligned}
p(\mathbf{z}\mid \mathbf{y})&\propto p(\mathbf{z})\,e^{-\Phi(\mathbf{z})},\\
\Phi(\mathbf{z})&=\tfrac12\bigl\lVert \mathsf{R}^{-1/2}\bigl(\mathbf{y}-G(\mathbf{z})\bigr)\bigr\rVert^2,
\end{aligned}
\label{eq:posterior}
\end{equation}
where $\Phi(\mathbf{z})$ is the data misfit.

A pretrained diffusion model represents the prior~$p(\mathbf{z})$ by generating clean states~$\mathbf{z}$ from Gaussian noise through iterative denoising across decreasing noise levels~$\sigma$~\cite{Karras2022-edm}.
At any noise level~$\sigma$, its denoiser~$D_\theta(\mathbf{u},\sigma)$ takes a noisy state~$\mathbf{u}$ and predicts the corresponding clean state.
Standard diffusion sampling maps Gaussian noise to clean states by integrating a reverse stochastic differential equation, which requires many small integration steps and is costly to repeat across noise levels.
Instead, GenIPS integrates the equivalent deterministic probability-flow ordinary differential equation (PF-ODE), which preserves identical marginal distributions~\cite{Song2021-score-sde-iclr} while estimating clean prior states from any noisy state~$\mathbf{u}$ in only a few denoiser evaluations.

\subsection*{Two-step posterior sampling}\label{sec:methods-algorithm}

GenIPS samples the target posterior~$p(\mathbf{z}\mid\mathbf{y})$ in equation~\eqref{eq:posterior} through a decoupled annealing loop~\cite{Zhang2025-daps-cvpr} that evolves~$N$ particles across decreasing noise levels~\mbox{$\sigma_T>\dots>\sigma_1>\sigma_0=0$}.
The ensemble starts at level~$\tau=T$ from Gaussian noise, \mbox{$\mathbf{u}_{T,i}\sim\mathcal{N}(0,\sigma_T^2\mathsf{I})$} for~\mbox{$i=1,\dots,N$}.
At each noise level~$\sigma_\tau$, GenIPS first integrates the PF-ODE to map each noisy particle~$\mathbf{u}_{\tau,i}$ to a denoised forecast particle~$\mathbf{z}_{\tau,i}^{\mathrm f}$.
It then assimilates the observations in two steps, Kalman warm-up in Step~1 and interacting particle sampling in Step~2, producing an intermediate analysis particle~$\mathbf{z}_{\tau,i}^{\mathrm a}$.
Each analysis particle is re-noised via \mbox{$\mathbf{u}_{\tau-1,i}=\mathbf{z}_{\tau,i}^{\mathrm a}+\sigma_{\tau-1}\boldsymbol{\xi}_i$} with independent noise~\mbox{$\boldsymbol{\xi}_i\sim\mathcal{N}(0,\mathsf{I})$} for the next noise level.
After the final level~$\tau=1$ reaches~$\sigma_0=0$, the analysis particles~$\{\mathbf{z}_{1,i}^{\mathrm a}\}_{i=1}^N$ form posterior samples of~$\mathbf{z}$, which are decoded to physical states~$\{\mathbf{x}_i\}_{i=1}^N$ in latent-space problems.

\paragraph*{Step~1: warm-up.}
Unconditional denoised forecast particles~$\mathbf{z}_{\tau,i}^{\mathrm f}$ can start far from sparse observations in high dimensions.
Step~1 bridges this gap with a Kalman update whose local prior moments come from Tweedie's formula~\cite{Efron2011-tweedie,Rozet2024-diem-neurips}:
\begin{equation}
\mathbf{m}_{\tau,i}=D_\theta(\mathbf{u}_{\tau,i},\sigma_\tau),\qquad
\mathsf{C}_{\tau,i}^{\mathrm{tw}}=\sigma_\tau^2\,\frac{\partial D_\theta}{\partial \mathbf{u}}(\mathbf{u}_{\tau,i},\sigma_\tau),
\label{eq:main-tweedie}
\end{equation}
giving the conditional mean~$\mathbf{m}_{\tau,i}$ and local covariance~$\mathsf{C}_{\tau,i}^{\mathrm{tw}}$ of the clean state given~$\mathbf{u}_{\tau,i}$.
Using these Tweedie moments, we compute the Kalman increment at the conditional mean~$\mathbf{m}_{\tau,i}$ and apply it to the denoised forecast particle~$\mathbf{z}_{\tau,i}^{\mathrm f}$ to obtain the warmed-up particle~$\hat{\mathbf{z}}_{\tau,i}$:
\begin{equation}
\begin{aligned}
\hat{\mathbf{z}}_{\tau,i} &= \mathbf{z}_{\tau,i}^{\mathrm f}+\mathsf{K}_{\tau,i}\bigl[\mathbf{y}-G(\mathbf{m}_{\tau,i})\bigr],\\
\mathsf{K}_{\tau,i} &= \mathsf{C}_{\tau,i}^{\mathrm{tw}}(G_{\tau,i}')^{\top}\bigl[G_{\tau,i}'\,\mathsf{C}_{\tau,i}^{\mathrm{tw}}(G_{\tau,i}')^{\top}+\mathsf{R}\bigr]^{-1},
\end{aligned}
\label{eq:main-warmup}
\end{equation}
where $\mathsf{K}_{\tau,i}$ is the Kalman gain matrix and the observation-operator Jacobian~$G_{\tau,i}'=G'(\mathbf{m}_{\tau,i})$ is evaluated at~$\mathbf{m}_{\tau,i}$.
We add this increment to~$\mathbf{z}_{\tau,i}^{\mathrm f}$ rather than to~$\mathbf{m}_{\tau,i}$ because the one-step Tweedie mean~$\mathbf{m}_{\tau,i}$ averages over many plausible clean states and blurs fine-scale structures at high noise.
On the other hand, multi-step PF-ODE integration generates a sharp clean state~$\mathbf{z}_{\tau,i}^{\mathrm f}$ that preserves those structures.
In high dimensions, we evaluate this linear solve matrix-free and damp the Kalman increment when needed for strongly nonlinear observations (Supplementary Information).

\paragraph*{Step~2: interacting particle sampling.}
Because the warm-up relies on a local linear-Gaussian approximation, it cannot fully capture non-Gaussian prior structure or ensure well-calibrated ensemble spread.
Therefore, Step~2 refines each warmed-up particle $\hat{\mathbf{z}}_{\tau,i}$ by targeting the conditional posterior at noise level $\tau$,
\begin{equation}
p(\mathbf{z}\mid\mathbf{u}_{\tau,i},\mathbf{y})
\propto p(\mathbf{z})\,p(\mathbf{u}_{\tau,i}\mid\mathbf{z})\,e^{-\Phi(\mathbf{z})},
\end{equation}
where $p(\mathbf{u}_{\tau,i}\mid\mathbf{z})=\mathcal{N}(\mathbf{u}_{\tau,i};\mathbf{z},\sigma_\tau^2\mathsf{I})$ describes the Gaussian perturbation of the clean state $\mathbf{z}$ at noise level $\tau$.
Evaluating the clean prior score $\nabla_{\mathbf{z}}\log p(\mathbf{z})$ near zero noise is numerically stiff in a short chain.
To balance target error against sampling error, we replace $p(\mathbf{z})$ with a mildly Gaussian-smoothed prior $p_{s_\tau}(\mathbf{z})$ at scale $s_\tau=r\sigma_\tau$ with $r\in(0,1]$, obtaining its score $\nabla_{\mathbf{z}}\log p_{s_\tau}(\mathbf{z})$ directly from $D_\theta(\mathbf{z},s_\tau)$~\cite{Karras2022-edm}.
With this smoothed prior, Step~2 targets the density:
\begin{equation}
\pi_{\tau,i}(\mathbf{z})\propto p_{s_\tau}(\mathbf{z})\,\exp\Bigl(-\frac{\lVert \mathbf{z}-\mathbf{u}_{\tau,i}\rVert^2}{2\sigma_\tau^2}\Bigr)\,e^{-\Phi(\mathbf{z})},
\label{eq:target}
\end{equation}
whose log-density gradient drives the Langevin updates:
\begin{equation}
\begin{aligned}
\nabla_{\mathbf{z}}\log\pi_{\tau,i}(\mathbf{z})={}&\nabla_{\mathbf{z}}\log p_{s_\tau}(\mathbf{z})+\frac{\mathbf{u}_{\tau,i}-\mathbf{z}}{\sigma_\tau^2}\\
&+G'(\mathbf{z})^{\top}\mathsf{R}^{-1}\bigl(\mathbf{y}-G(\mathbf{z})\bigr).
\end{aligned}
\label{eq:target-grad}
\end{equation}

Particle interaction enters through a shared preconditioner $\mathsf{P}_\tau$, constructed once per noise level from the forecast ensemble $\{\mathbf{z}_{\tau,i}^{\mathrm f}\}_{i=1}^N$ so that each particle's updates reflect the collective ensemble geometry while holding $\mathsf{P}_\tau$ fixed across the level preserves $\pi_{\tau,i}$ as the exact stationary distribution:
\begin{equation}
\mathsf{P}_\tau=\varrho\,\mathsf{I}+(1-\varrho)\,\frac{\mathsf{C}_\tau^{\mathrm{ens}}\circ \mathsf{L}}{q_\tau},
\label{eq:mass}
\end{equation}
where $\mathsf{C}_\tau^{\mathrm{ens}}$ is the sample covariance of~$\{\mathbf{z}_{\tau,i}^{\mathrm f}\}_{i=1}^N$, the matrix~$\mathsf{L}$ is a Gaspari--Cohn localisation taper~\cite{Gaspari1999-correlation} applied entrywise ($\circ$) to damp spurious long-range correlations, the factor~$q_\tau$ is the leading eigenvalue of~$\mathsf{C}_\tau^{\mathrm{ens}}\circ \mathsf{L}$, and the floor~$\varrho\in(0,1)$ keeps unresolved directions open~\cite{Leimkuhler2018-ensemble-precond}.
With preconditioner~$\mathsf{P}_\tau$ fixed across the level, each particle's position~$\mathbf{z}_i$ and velocity~$\mathbf{v}_i$ evolve in pseudo-time~$t$ under preconditioned underdamped Langevin dynamics~\cite{Leimkuhler2018-ensemble-precond,Tan2026-pickles-arxiv}:
\begin{equation}
\begin{aligned}
\mathrm{d}\mathbf{z}_i={}&\mathbf{v}_i\,\mathrm{d}t,\\
\mathrm{d}\mathbf{v}_i={}&\mathsf{P}_\tau\,\nabla_{\mathbf{z}}\log\pi_{\tau,i}(\mathbf{z}_i)\,\mathrm{d}t-\gamma\,\mathbf{v}_i\,\mathrm{d}t\\
&+\sqrt{2\gamma}\,\mathsf{P}_\tau^{1/2}\,\mathrm{d}\mathbf{W}_i,
\end{aligned}
\label{eq:langevin}
\end{equation}
with friction~$\gamma>0$ and independent standard Wiener processes~$\mathbf{W}_i$.
Starting from~$\mathbf{z}_i^{(0)}=\hat{\mathbf{z}}_{\tau,i}$ and initial velocity~\mbox{$\mathbf{v}_i^{(0)}\sim\mathcal{N}(0,\mathsf{P}_\tau)$}, we integrate equation~\eqref{eq:langevin} for~$K$ iterations with a symmetric splitting integrator~\cite{Leimkuhler2013-baoab} to obtain~$\mathbf{z}_{\tau,i}^{\mathrm a}=\mathbf{z}_i^{(K)}$.
Implementation details and full pseudocode are given in Supplementary Information.

\subsection*{Evaluation protocols}\label{sec:methods-eval}

We evaluate GenIPS against representative variational-type (DAPS and MMPS) and ensemble-type (Blade) samplers across all five physical systems.
All methods run in a shared codebase using identical pretrained diffusion priors and observation operators.
Full experimental setups, reference-posterior constructions and computational costs are provided in Supplementary Information.

Across these systems, we assess ensemble performance using two primary metrics: the fair continuous ranked probability score (CRPS) for overall ensemble accuracy and the finite-ensemble spread-skill ratio (SSR) for spread calibration.
For an evaluated physical-space ensemble $\{\mathbf{x}_i\}_{i=1}^N$ and true physical state $\mathbf{x}^\star$, these metrics are defined as
\begin{equation}
\begin{aligned}
\mathrm{CRPS}_j ={}&\frac{1}{N}\sum_{i=1}^{N}\bigl\lvert x_{i,j}-x^\star_j\bigr\rvert\\
&-\frac{1}{2N(N-1)}\sum_{i\neq i'}\bigl\lvert x_{i,j}-x_{i',j}\bigr\rvert,\\
\mathrm{SSR} ={}&\sqrt{\frac{N+1}{N}}\,\sqrt{\frac{\sum_{j}S_j^{2}}{\sum_{j}e_j^{2}}},
\end{aligned}
\label{eq:metrics}
\end{equation}
where the index~$j$ labels the scalar state entries of~$\mathbf{x}_i$ and~$\mathbf{x}^\star$, the variance~$S_j^{2}$ is the unbiased ensemble variance so that standard deviation~$S_j$ is the pointwise ensemble spread, the error~$e_j$ is the ensemble-mean error, and the score~$\mathrm{CRPS}_j$ is averaged over~$j$.
At each entry~$j$, the first term of~$\mathrm{CRPS}_j$ measures the average distance of the ensemble members from the true state and the second rewards ensemble diversity, reducing to the absolute error for a single-point prediction.
We also evaluate ensemble-mean root-mean-square error (mean RMSE) together with 90\%~interval coverage and, where reference posteriors exist, sliced Wasserstein distance (SWD).
For each physical system, all samplers are evaluated on identical test cases.
Confidence intervals are estimated by percentile bootstrapping, repeatedly resampling test cases with replacement and recomputing the paired metrics (Fig.~\ref{fig:reference}d; Supplementary Information).

\section*{Data availability}
This study uses three publicly available datasets: Poisson source inversion is adapted from PosteriorBench~\cite{Yao2026-posteriorbench-arxiv}, global atmospheric fields come from ERA5 reanalysis formatted via WeatherBench~2~\cite{Rasp2024-weatherbench2}, and continental US groundwater fields come from the ParFlow-CLM CONUS1 simulation~\cite{ONeill2021-parflow-conus}.
The Lorenz-63 trajectories and the Rayleigh--B\'enard convection fields (generated with the Dedalus solver~\cite{burns2020dedalus} at a single Rayleigh and Prandtl number, following a setup related to The Well~\cite{Ohana2024-well}) were simulated in-house and are publicly available alongside all data supporting the findings of this study.

\section*{Code availability}
The code used to produce the results presented in this work is publicly available on GitHub at \url{https://github.com/ITLR-DDSim/generative-interacting-particle-sampler}.

\section*{Acknowledgements}
The authors gratefully acknowledge the computing time granted by WestAI on the JURECA supercomputer at the J\"ulich Supercomputing Centre (JSC), Forschungszentrum J\"ulich, under project westai0134.
The authors also thank Dr.~Xu-Hui Zhou and Fabian Steinbrenner for insightful discussions.

\section*{Author contributions}
Z.-R.L., W.N. and H.X. designed the research.
Z.-R.L., B.T. and H.X. developed the methodology.
Z.-R.L. and B.T. conducted the simulations, model training and analysis.
All authors contributed to manuscript preparation.
H.X. supervised the research.
All authors reviewed and approved the manuscript.

\section*{Funding}
The authors acknowledge funding from the Deutsche Forschungsgemeinschaft (DFG, German Research Foundation) under Germany's Excellence Strategy -- EXC~2075 -- 390740016, and support from the Stuttgart Center for Simulation Science (SimTech).
B.T. acknowledges funding from the DFG under Grant No.~551388164 and support from the Carl Zeiss Foundation (CZS Project Number P2021-04012).

\section*{Competing interests}
The authors declare no competing interests.

\renewcommand{\refname}{References}
{\setlength{\bibsep}{2.0pt plus 0.5pt}\putbib}
\end{bibunit}

% =====================================================================
% Supplementary Information
% =====================================================================
\clearpage
\onecolumn
\begin{bibunit}

% Numbering restarts; the words "Supplementary Fig." etc. stand in the text, so the numbers stay plain
\setcounter{secnumdepth}{3}
\setcounter{section}{0}
\setcounter{figure}{0}
\setcounter{table}{0}
\setcounter{equation}{0}
\setcounter{algorithm}{0}
\renewcommand{\thesection}{\arabic{section}}
\renewcommand{\thefigure}{\arabic{figure}}
\renewcommand{\thetable}{\arabic{table}}
\renewcommand{\thealgorithm}{\arabic{algorithm}}
\renewcommand{\theequation}{S\arabic{equation}}
\renewcommand{\figurename}{Supplementary Fig.}
\renewcommand{\tablename}{Supplementary Table}
\floatname{algorithm}{Supplementary Algorithm}
\titleformat{\section}{\Large\bfseries}{Supplementary Note \thesection:}{0.5em}{}
\captionsetup{font=normalsize,labelfont=normalfont,labelsep=colon}
% Separate link targets, so that links of the Supplementary Information stay inside it
\renewcommand{\theHsection}{SI.\arabic{section}}
\renewcommand{\theHfigure}{SI.\arabic{figure}}
\renewcommand{\theHtable}{SI.\arabic{table}}
\renewcommand{\theHequation}{SI.\arabic{equation}}
\providecommand{\theHalgorithm}{}
\renewcommand{\theHalgorithm}{SI.\arabic{algorithm}}
\makeatletter   % the same for citations: a work cited in both parts has one entry in each reference list
\let\maintextnatlinkstart\hyper@natlinkstart
\let\maintextnatanchorstart\hyper@natanchorstart
\let\maintextnatlinkbreak\hyper@natlinkbreak
\def\hyper@natlinkstart#1{\maintextnatlinkstart{SI.#1}}
\def\hyper@natanchorstart#1{\maintextnatanchorstart{SI.#1}}
\def\hyper@natlinkbreak#1#2{\maintextnatlinkbreak{#1}{SI.#2}}
\makeatother

\begin{center}
  {\LARGE\textbf{Supplementary Information}\\[0.5em]
  \large Principled generative data assimilation through interacting particle sampling\par}
  \vspace{1.5em}
  {\large Zhuo-Ran Liu, Baris Turan, Wolfgang Nowak, Heng Xiao\par}
\end{center}
\vspace{1.5em}

\tableofcontents
\clearpage

\section{Details of the GenIPS sampler}\label{sec:genips}
The generative interacting particle sampler (GenIPS) combines a pretrained diffusion prior with ensemble-guided data assimilation across decreasing noise levels.
Below, we detail the mathematical formulation and algorithmic steps complementing Methods: assimilation on denoised states, Kalman warm-up with local prior covariance, and interacting particle sampling with ensemble covariance.
We first introduce the pretrained diffusion prior and explain why assimilating observations on denoised states mirrors classical data assimilation while avoiding the isotropic limitation of decoupled annealing posterior sampling (DAPS).
We then detail the two assimilation steps: the Kalman warm-up driven by the local prior covariance in Step~1, and interacting particle sampling driven by the ensemble covariance in Step~2 (summarised in Supplementary Algorithm~\ref{alg:ips}).

\subsection{Diffusion prior and assimilation on denoised states}\label{sec:prior-annealing}
GenIPS samples the Bayesian posterior using a prior learned by a pretrained diffusion model~\cite{Ho2020-ddpm-neurips}.
During training, a forward process gradually corrupts clean states $\cleanstate\in\Rd$ of dimension $\dimx$ with Gaussian noise until the signal disappears, while a neural network learns the reverse process that removes this noise to generate clean states from the prior~$p(\cleanstate)$.
Parameterising both processes by the noise standard deviation $\sig$, a noisy state is formed as $\noisy=\cleanstate+\sig\renoise$ with~\mbox{$\renoise\sim\gauss{0}{\Id}$}, giving the noise-blurred prior
\begin{equation}\label{eq:noisy-prior}
    p_\sig(\noisy) = \int p(\cleanstate)\,p_\sig(\noisy \mid \cleanstate)\,\dd\cleanstate =\int p(\cleanstate)\,\gaussden{\noisy}{\cleanstate}{\sig^2\Id}\,\dd\cleanstate .
\end{equation}
This distribution reduces to the clean prior $p(\cleanstate)$ at~$\sig=0$ and approaches Gaussian noise~$\gauss{0}{\sig^2\Id}$ when~$\sig$ far exceeds the spread of the data.

To sample clean states from $p(\cleanstate)$, the reverse denoising process can be written as a stochastic differential equation (SDE) in the noise level $\sig$~\cite{Song2021-score-sde-iclr,Karras2022-edm}:
\begin{equation}\label{eq:rev-sde}
    \dd\noisy = -2\sig\,\score\,\dd\sig + \sqrt{2\sig}\,\dd\wiener,
\end{equation}
where $\sig$ decreases towards zero, $\wiener$ is a reverse-time Wiener process, and $\score$ is the score function supplied by the diffusion model.
However, integrating this SDE accurately requires many small integration steps, making it too expensive to repeat at every noise level.
To generate clean states rapidly in only a few denoiser evaluations, GenIPS integrates the corresponding deterministic probability-flow ordinary differential equation (PF-ODE)~\cite{Song2021-score-sde-iclr}:
\begin{equation}\label{eq:pfode}
    \dd\noisy = -\sig\,\score\,\dd\sig .
\end{equation}
Because the PF-ODE follows smooth trajectories while preserving the exact same marginal distributions $p_\sig(\noisy)$ at every noise level, it maps noisy states to clean states in far fewer evaluations than the SDE~\cite{Song2021-score-sde-iclr}.

To evaluate this score in practice, the diffusion model is implemented as a denoiser $\denoiser(\noisy,\sig)$ that estimates the conditional mean $\mathbb{E}[\cleanstate\mid\noisy]$ of the clean states consistent with $\noisy$~\cite{Karras2022-edm}.
The score follows directly from this denoiser via
\begin{equation}\label{eq:denoiser-score}
    \score = \frac{\denoiser(\noisy,\sig)-\noisy}{\sig^2},
\end{equation}
a relation that is exact for the true conditional mean and approximated by the trained denoiser.
Notably, taking a single Euler step of the PF-ODE from $\sig$ to zero returns the conditional mean~$\denoiser(\noisy,\sig)$, which averages over many plausible clean states and thus appears blurred at high noise~\cite{Karras2022-edm}.
On the other hand, integrating multiple PF-ODE steps follows a single trajectory to a sharp clean state.

Conditioning this pretrained prior on sparse observations $\obs=\obsop(\cleanstate)+\obsnoise$ with Gaussian observation noise $\obsnoise\sim\gauss{0}{\obscov}$ (equation~(1) of the main text) introduces a fundamental mismatch: the observations constrain the clean state $\cleanstate$, whereas the reverse diffusion process operates on noisy states $\noisy$.
To resolve this mismatch, GenIPS adopts the outer decoupled annealing loop of DAPS~\cite{Zhang2025-daps-cvpr}, which denoises each particle first and assimilates observations directly on the denoised states, returning to noisy states only to move to the next noise level.
Assimilating on denoised states avoids differentiating through the diffusion model at every reverse level and directly mirrors the forecast-and-analysis cycle of classical data assimilation.
Specifically, along a decreasing schedule $\sig_\nlev>\sig_{\nlev-1}>\dots>\sig_1>\sig_0=0$, the outer loop tracks the sequence of noisy posteriors
\begin{equation}\label{eq:noisy-post}
    p_\sig(\noisy\mid\obs) = \int p(\cleanstate\mid\obs)\,\gaussden{\noisy}{\cleanstate}{\sig^2\Id}\,\dd\cleanstate ,
\end{equation}
which mirrors equation~\eqref{eq:noisy-prior} with the prior replaced by the target posterior.
At the highest level~$\sig_\nlev$, this noisy posterior is nearly indistinguishable from pure Gaussian noise~$\gauss{0}{\sig_\nlev^2\Id}$ regardless of the observations, and as $\sig$ drops to zero it converges to $p(\cleanstate\mid\obs)$.

The outer loop evolves an ensemble of $\nens$ particles indexed by~\mbox{$i=1,\dots,\nens$}, initialised from pure Gaussian noise~\mbox{$\noisy_{\nlev,i}\sim\gauss{0}{\sig_\nlev^2\Id}$}.
Here the first subscript indexes the noise level $\lev$ and the second indexes the particle $i$.
Within a single noise level we drop $\lev$ and write $\noisy_i$ and $\sig$.
Each level transitions from~$\sig_\lev$ to~$\sig_{\lev-1}$ in three stages:
\begin{enumerate}[label=(\alph*)]
    \item \textbf{Forecast (prior denoising):} integrate the PF-ODE of equation~\eqref{eq:pfode} over a few steps from $\noisy_i$ to zero noise, yielding a sharp denoised forecast particle $\denoised_i$ driven by the prior alone.
    \item \textbf{Analysis (clean-state assimilation):} starting from $\denoised_i$, draw an intermediate analysis particle $\post_i$ from the clean-state conditional $p(\cleanstate\mid\noisy_i,\obs)$ that combines the prior, the noisy anchor $\noisy_i$ and the observations $\obs$.
    \item \textbf{Re-noising:} advance each analysis particle to the next lower level via $\noisy_{\lev-1,i}=\post_{\lev,i}+\sig_{\lev-1}\renoise_{\lev-1,i}$ with independent $\renoise_{\lev-1,i}\sim\gauss{0}{\Id}$.
\end{enumerate}
At the final level $\sig_0=0$, stage~(c) is omitted and the resulting analysis particles~$\post_{1,i}$ form the posterior ensemble.
As established by Zhang et al.~\cite{Zhang2025-daps-cvpr}, whenever $\noisy_{\lev,i}$ follows $p_{\sig_\lev}(\noisy\mid\obs)$ and the analysis particle~$\post_{\lev,i}$ is an exact draw from~\mbox{$p(\cleanstate\mid\noisy_{\lev,i},\obs)$}, the re-noised particle $\noisy_{\lev-1,i}$ follows the next noisy posterior~$p_{\sig_{\lev-1}}(\noisy\mid\obs)$ exactly.
Starting from~\mbox{$\gauss{0}{\sig_\nlev^2\Id}\approx p_{\sig_\nlev}(\noisy\mid\obs)$}, exact clean-state conditional draws would thus yield exact samples from~\mbox{$p(\cleanstate\mid\obs)$} at~$\sig_0=0$.

Because the diffusion noise is independent of the observation noise, Bayes' rule factorises the clean-state conditional into three terms~\cite{Zhang2025-daps-cvpr}:
\begin{equation}\label{eq:clean-cond}
    p(\cleanstate\mid\noisy_i,\obs) \;\propto\; p(\cleanstate)\,
    \gaussden{\cleanstate}{\noisy_i}{\sig^2\Id}\,
    e^{-\misfit(\cleanstate)},
\end{equation}
where $\misfit(\cleanstate)$ is the data misfit defined in equation~(2) of the main text.
Together, these three factors require $\cleanstate$ to be plausible under the prior, stay within roughly $\sig$ of $\noisy_i$, and fit the observations.
At high noise the conditional is nearly as broad as the full posterior, and as $\sig$ decreases it contracts around $\noisy_i$.

However, sampling equation~\eqref{eq:clean-cond} directly is difficult because a pretrained diffusion model supplies the prior score only at positive noise levels rather than at $\sig=0$.
To bypass this obstacle, DAPS replaces the entire first two factors of equation~\eqref{eq:clean-cond} with a simple isotropic Gaussian centred on $\denoised_i$ and runs Langevin updates against the likelihood alone~\cite{Zhang2025-daps-cvpr}.
While convenient and closed-form, this isotropic Gaussian approximation is a severe limitation: it discards all spatial and cross-variable correlations encoded by the diffusion prior and assigns the same scalar variance to every component of the state, which can pull particles off the physical data manifold and miscalibrate ensemble spread.
To overcome this limitation while retaining assimilation on denoised states, GenIPS splits the analysis into two steps: Step~1 uses the diffusion model's full local covariance to pull each forecast particle rapidly towards the observations, and Step~2 retains a mildly smoothed diffusion prior inside interacting particle sampling guided by the ensemble covariance.

\subsection{Step 1: Kalman warm-up with local prior covariance}\label{sec:warmup}
Because the forecast particle $\denoised_i$ is denoised using the prior alone, it can lie far from the sparse observations whenever the prior is broad.
Relying on a short Langevin chain to bridge that gap from scratch wastes Langevin iterations on drift towards the data rather than exploring posterior uncertainty.
Therefore, Step~1 introduces a single Kalman update~\cite{Calvello2025-enkf-meanfield} that rapidly moves~$\denoised_i$ towards the observations, producing a warmed-up particle $\warm_i$ from which Step~2 begins.

To construct this update, we approximate the distribution of clean states consistent with the noisy particle~$\noisy_i$ by a local Gaussian whose mean and covariance follow from the denoiser via Tweedie's formulas~\cite{Efron2011-tweedie,Boys2023-tmpd-arxiv,Rozet2024-diem-neurips}:
\begin{equation}\label{eq:tweedie}
    \tmean_i = \denoiser(\noisy_i,\sig), \qquad
    \Ctw[i] = \sig^2\,\frac{\partial\denoiser}{\partial\noisy}(\noisy_i,\sig).
\end{equation}
Here $\tmean_i$ is the conditional mean and $\Ctw[i]$ is the particle-specific local Tweedie covariance, reproducing equation~(3) of the main text.
For the exact denoiser, covariance~$\Ctw[i]$ is symmetric and positive semidefinite.
For a trained denoiser, it provides a practical state-dependent approximation of prior correlations.

Conditioning this local Gaussian on the observations through the linearised observation operator $\obsjac[i]=\obsop'(\tmean_i)$ gives the Kalman increment.
Scaling this increment by a damping factor~$\kstep\in[0,1]$ and adding it to the forecast particle yields the warmed-up particle:
\begin{equation}\label{eq:warmup}
    \warm_i = \denoised_i + \kstep\,\Ctw[i]\,\obsjac*[i]\,\big[\obsjac[i]\,\Ctw[i]\,\obsjac*[i]+\obscov\big]^{-1}\big[\obs-\obsop(\tmean_i)\big],
\end{equation}
which reduces to equation~(4) of the main text when $\kstep=1$.
This update shifts the state strongly along directions that the diffusion prior leaves uncertain and the observations constrain tightly, while barely perturbing prior-constrained directions.
We apply this increment to the denoised state~$\denoised_i$ rather than to~$\tmean_i$, so that fine-scale physical structures blurred out in the conditional mean are preserved.

However, in high-dimensional systems, forming the $\dimx\times\dimx$ covariance~$\Ctw[i]$ explicitly is infeasible.
Instead, we solve the linear system with coefficient matrix $\obsjac[i]\,\Ctw[i]\,\obsjac*[i]+\obscov$ and right-hand side~$\obs-\obsop(\tmean_i)$ using a few iterations of an iterative Krylov solver that requires only matrix-vector products, then apply~$\Ctw[i]\,\obsjac*[i]$ to the solution.
Following moment matching posterior sampling (MMPS)~\cite{Rozet2024-diem-neurips}, each matrix-vector product is evaluated via automatic differentiation: one vector-Jacobian product (VJP) through the observation operator~$\obsop$, one VJP through the denoiser~$\denoiser$, and one Jacobian-vector product through~$\obsop$.
The pass through~$\denoiser$ applies the transposed Jacobian~\mbox{$\Ctw*[i]=\sig^2(\partial\denoiser/\partial\noisy)\T$}, which equals~$\Ctw[i]$ for an exact denoiser and differs only slightly for a trained one.
Whereas MMPS repeats this Krylov solve at every reverse diffusion level to steer the noisy score directly, GenIPS runs it only once per noise level to compute the warm-up increment.
The Krylov solver and iteration count used for each system are listed in Supplementary Note~\ref{sec:setups}.

Finally, because the clean prior is non-Gaussian, the observation operator~$\obsop$ is linearised at the conditional mean~$\tmean_i$, and the Krylov solve is truncated, a full step ($\kstep=1$) can occasionally overshoot and increase the data misfit~$\misfit$.
When damping is enabled, we start at $\kstep=1$ and repeatedly halve~$\kstep$ until the data misfit falls below that of~$\denoised_i$ (either per particle or in ensemble mean, as specified in Supplementary Note~\ref{sec:setups}), setting~$\kstep=0$ if a fixed number of halvings fails.
Because Step~2 targets the full nonlinear observation operator independently of its starting state, any approximation in this warm-up affects only the initialisation of the Langevin chain.

\subsection{Step 2: Interacting particle sampling with ensemble covariance}\label{sec:ips}
Because Step~1 relies on a local Gaussian prior and a linearised observation operator, it misses non-Gaussian structure and leaves ensemble spread miscalibrated.
Step~2 corrects these approximations through interacting particle sampling: all $\nens$ particles share their forecast ensemble covariance $\Cens$ inside a preconditioner $\precond$, steering preconditioned underdamped Langevin dynamics so particles move more freely along uncertain directions and less along well-constrained ones.
Starting from $\pos_i^{(0)}=\warm_i$, each particle's position $\pos_i$ and velocity $\vel_i$ evolve for $\nsteps$ iterations towards the target $\target_i(\pos)$ of main equations~(6) to~(9), yielding the intermediate analysis particle~\mbox{$\post_i=\pos_i^{(\nsteps)}$}.
Below we describe the four ingredients of Step~2, and Supplementary Algorithm~\ref{alg:ips} summarises one complete noise level.

\paragraph{Smoothed prior target and score.}
To retain the learned diffusion prior inside the clean-state conditional without evaluating the stiff score at zero noise, GenIPS replaces $p(\cleanstate)$ in equation~\eqref{eq:clean-cond} with a mildly Gaussian-smoothed prior $p_\smooth(\pos)$ at scale $\smooth=\smoothratio\sig$ ($\smoothratio\in(0,1]$).
This defines the per-particle target density of main equation~(6) and its prior score via equation~\eqref{eq:denoiser-score}:
\begin{equation}\label{eq:smooth-score}
    \target_i(\pos)\;\propto\; p_\smooth(\pos)\,\gaussden{\pos}{\noisy_i}{\sig^2\Id}\,e^{-\misfit(\pos)},
    \qquad
    \nabla_{\pos}\log p_\smooth(\pos) = \frac{\denoiser(\pos,\smooth)-\pos}{\smooth^2}.
\end{equation}
Unlike the competing samplers in Supplementary Note~\ref{sec:baselines}, which replace the first two factors of equation~\eqref{eq:clean-cond} by a single Gaussian, equation~\eqref{eq:smooth-score} preserves the learned diffusion prior directly inside the Langevin target.
Therefore, each evaluation of the target gradient $\mathbf{g}_i(\pos)=\nabla_{\pos}\log\target_i(\pos)$ in equation~(7) of the main text costs one denoiser forward pass and one backward pass through the observation operator~$\obsop$ for the data misfit.

\paragraph{Ensemble preconditioning.}
To couple particles through the ensemble covariance without forming the $\dimx\times\dimx$ preconditioner $\precond=\floor\Id+(1-\floor)(\Cens\circ\taper)/\eigmax$ of main equation~(8) (where $\floor\in(0,1)$ is the isotropic floor and~\mbox{$\eigmax=\lambda_{\max}(\Cens\circ\taper)$} is the leading eigenvalue of the localised ensemble covariance), GenIPS evaluates both the drift product~$\precond\mathbf{g}_i$ and the Gaussian noise~$\pnoise_i\sim\gauss{0}{\precond}$ directly from the $\nens$ forecast particles and the localisation taper~$\taper$.
Writing the scaled forecast deviations as $\dev_j=(\denoised_j-\dmean)/\sqrt{\nens}$ so that $\Cens=\sum_{j=1}^{\nens}\dev_j\dev_j\T$ (any scalar divisor cancels in $(\Cens\circ\taper)/\eigmax$), and factoring the taper as $\taper=\mathsf{S}\mathsf{S}\T$, any vector $\mathbf{w}$ and independent standard Gaussian draws~\mbox{$\gdraw_0,\dots,\gdraw_\nens\sim\gauss{0}{\Id}$} satisfy
\begin{equation}\label{eq:precond-ops}
\begin{gathered}
    (\Cens\circ\taper)\,\mathbf{w}=\sum_{j=1}^{\nens}\dev_j\circ\big(\taper\,(\dev_j\circ\mathbf{w})\big),\\
    \pnoise=\sqrt{\floor}\,\gdraw_0+\sqrt{\frac{1-\floor}{\eigmax}}\,\sum_{j=1}^{\nens}\dev_j\circ(\mathsf{S}\,\gdraw_j)\;\sim\;\gauss{0}{\precond},
\end{gathered}
\end{equation}
where $\circ$ denotes entrywise multiplication.
The first identity evaluates the drift product~$\precond\mathbf{w}$ as $\floor\,\mathbf{w}+(1-\floor)(\Cens\circ\taper)\mathbf{w}/\eigmax$. Repeatedly multiplying a test vector by~$\Cens\circ\taper$ and normalising it, a standard eigenvalue algorithm known as power iteration, also estimates the leading eigenvalue~\mbox{$\eigmax=\lambda_{\max}(\Cens\circ\taper)$}.
The second identity draws preconditioned Gaussian noise for the stochastic update.
Whereas moving-covariance ensemble preconditioners require an extra divergence correction whenever the preconditioner~$\precond$ depends on the live particle positions~\cite{Leimkuhler2018-ensemble-precond}, GenIPS builds~$\precond$ once from the forecast ensemble and freezes it across the $\nsteps$ iterations of the level, so the Langevin dynamics preserve~$\target_i(\pos)$ exactly without any divergence term.

\paragraph{Time integration.}
We discretise the preconditioned underdamped Langevin dynamics of main equation~(9) with the symmetric BAOAB splitting scheme~\cite{Leimkuhler2013-baoab}, which alternates velocity kicks from the gradient (B), position drifts (A) and an exact friction-and-noise update (O).
With step size $\dstep$, one BAOAB iteration for particle $i$ reads
\begin{equation}\label{eq:baoab}
\begin{gathered}
    \vel_i\leftarrow\vel_i+\tfrac{\dstep}{2}\,\precond\,\mathbf{g}_i(\pos_i),\qquad
    \pos_i\leftarrow\pos_i+\tfrac{\dstep}{2}\,\vel_i,\qquad
    \vel_i\leftarrow\retain\,\vel_i+\sqrt{1-\retain^2}\,\pnoise_i,\\
    \pos_i\leftarrow\pos_i+\tfrac{\dstep}{2}\,\vel_i,\qquad
    \vel_i\leftarrow\vel_i+\tfrac{\dstep}{2}\,\precond\,\mathbf{g}_i(\pos_i),
\end{gathered}
\end{equation}
where $\pnoise_i\sim\gauss{0}{\precond}$ is drawn anew via equation~\eqref{eq:precond-ops}, $\fric$ is the friction coefficient and~\mbox{$\retain=e^{-\fric\dstep}$} is the fraction of velocity retained over one iteration.
Because the friction update is exact, we prescribe the retained velocity fraction~$\retain$ directly rather than the friction~$\fric$, keeping momentum persistence constant as~$\dstep$ adapts across noise levels.
At the start of each level we draw~\mbox{$\vel_i\sim\gauss{0}{\precond}$} from its stationary distribution.
During the chain, consecutive half kicks share the same gradient and merge into one full kick (line~\ref{alg:ips-kick} of Supplementary Algorithm~\ref{alg:ips}), and the closing half kick of iteration $\nsteps$ is dropped because the next level redraws velocity anew, so $\nsteps$ iterations require exactly $\nsteps$ gradient evaluations.

\paragraph{Step-size selection and safeguard.}
Because the curvature of $\target_i(\pos)$ varies by orders of magnitude across noise levels, a fixed step size would either diverge at low noise or stall at high noise.
For a Gaussian target with constant negative-log-density Hessian $\curv$, the deterministic A and B updates in equation~\eqref{eq:baoab} remain stable whenever~\mbox{$\dstep^2\lambda_{\max}(\precond\curv)<4$}.
Therefore, we set $\dstep^2$ at each noise level to a safe fraction $\stepfrac<1$ of this stability limit using a three-term constant curvature estimate:
\begin{equation}\label{eq:step}
    \curv=\big(\smooth^{-2}+\sig^{-2}\big)\Id+\obsop'(\dmean)\T\obscov^{-1}\obsop'(\dmean),\qquad
    \dstep^2=\frac{4\stepfrac}{\lambda_{\max}(\precond\curv)},
\end{equation}
where the largest preconditioned curvature~$\lambda_{\max}(\precond\curv)$, namely the leading eigenvalue of~$\precond\curv$, is likewise estimated by a few matrix-free power iterations.
The three terms in the curvature matrix~$\curv$ correspond respectively to a conservative upper bound on the smoothed-prior curvature ($\smooth^{-2}\Id$), the exact curvature of the quadratic coupling to~$\noisy_i$ ($\sig^{-2}\Id$), and the Gauss--Newton curvature of the data misfit evaluated at the forecast mean~$\dmean$.
Whenever the prior term~$\smooth^{-2}\Id$ dominates the curvature matrix~$\curv$, smaller smoothing scales~$\smooth$ force proportionally smaller step sizes~$\dstep$, directly explaining why weak smoothing slows mixing over a fixed number of chain iterations.

However, because equation~\eqref{eq:step} relies on a local Gaussian curvature estimate, an individual gradient kick can still be overly large in strongly non-Gaussian regions.
As a simple safeguard, whenever a kick's displacement $\tfrac{\dstep^2}{2}\norm{\precond \mathbf{g}_i}$ exceeds~$\sig\sqrt{\dimx}$ (the typical Euclidean distance between a noisy state and its clean state), we rescale that kick down to~\mbox{$\sig\sqrt{\dimx}$} (line~\ref{alg:ips-guard} of Supplementary Algorithm~\ref{alg:ips}).
All Step~2 parameter values (chain length~$\nsteps$, retained velocity fraction~$\retain$, step-size fraction~$\stepfrac$, smoothing ratio~$\smoothratio$, isotropic floor~$\floor$, localisation tapers and safeguard flags) are listed by physical system in Supplementary Note~\ref{sec:setups}.

\begin{algorithm}[H]
\caption{Interacting particle sampling at one noise level $\sig$}\label{alg:ips}
\begin{algorithmic}[1]
\Require noisy particles $\noisy_i$, forecast particles $\denoised_i$ and warmed-up particles $\warm_i$ for $i=1,\dots,\nens$; observations $\obs$; localisation taper $\taper$; parameters $\smoothratio$, $\floor$, $\stepfrac$, $\retain$ and $\nsteps$
\Ensure analysis particles $\post_i$ for $i=1,\dots,\nens$
\State $\smooth\gets\smoothratio\,\sig$ \Comment{smoothing scale of the prior}
\State $\dmean\gets\frac{1}{\nens}\sum_j\denoised_j$ and $\dev_j\gets(\denoised_j-\dmean)/\sqrt{\nens}$ \Comment{$\Cens=\sum_j\dev_j\dev_j\T$}
\State $\eigmax\gets\lambda_{\max}(\Cens\circ\taper)$ \Comment{power iteration with equation~\eqref{eq:precond-ops}}
\State $\precond\gets\floor\,\Id+(1-\floor)\,(\Cens\circ\taper)/\eigmax$ \Comment{applied through equation~\eqref{eq:precond-ops}}
\State $\dstep\gets2\sqrt{\stepfrac/\lambda_{\max}(\precond\curv)}$ \Comment{step size, equation~\eqref{eq:step}}
\For{$i=1,\dots,\nens$} \Comment{the particles share $\precond$ and $\dstep$}
    \State $\pos_i\gets\warm_i$ and $\vel_i\gets\pnoise_i$ with $\pnoise_i\sim\gauss{0}{\precond}$ \Comment{start $\pos_i^{(0)}$; noise from equation~\eqref{eq:precond-ops}}
    \For{$k=1,\dots,\nsteps$}
        \State\label{alg:ips-guard} $\chi\gets\min\big\{1,\;\sig\sqrt{\dimx}\,\big/\,\big(\tfrac{\dstep^2}{2}\norm{\precond \mathbf{g}_i(\pos_i)}\big)\big\}$ with $\mathbf{g}_i=\nabla_{\pos}\log\target_i$ \Comment{safeguard factor $\chi\in(0,1]$}
        \State\label{alg:ips-kick} $\vel_i\gets\vel_i+c_k\,\dstep\,\chi\,\precond \mathbf{g}_i(\pos_i)$ with $c_1=\tfrac12$ and $c_k=1$ for $k>1$ \Comment{B, half kicks merged}
        \State $\pos_i\gets\pos_i+\tfrac{\dstep}{2}\,\vel_i$ \Comment{A}
        \State $\vel_i\gets\retain\,\vel_i+\sqrt{1-\retain^2}\,\pnoise_i$ with a fresh $\pnoise_i\sim\gauss{0}{\precond}$ \Comment{O}
        \State $\pos_i\gets\pos_i+\tfrac{\dstep}{2}\,\vel_i$ \Comment{A}
    \EndFor
    \State $\post_i\gets\pos_i$ \Comment{end $\pos_i^{(\nsteps)}$}
\EndFor
\end{algorithmic}
\end{algorithm}

\section{Competing samplers}\label{sec:baselines}
GenIPS builds on the denoised-state assimilation loop of decoupled annealing posterior sampling (DAPS)~\cite{Zhang2025-daps-cvpr} and is benchmarked against three representative training-free posterior samplers from the literature: the variational-type samplers DAPS~\cite{Zhang2025-daps-cvpr} and moment matching posterior sampling (MMPS)~\cite{Rozet2024-diem-neurips}, which evolve each particle independently using a single-particle covariance (assumed or computed from the diffusion model alone) rather than an ensemble covariance, and the ensemble-type sampler Blade~\cite{Zheng2025-blade-arxiv}, which evolves particles jointly using an ensemble covariance.
The four samplers differ clearly in the covariances they exploit (Supplementary Table~\ref{tab:covariances}): MMPS uses the full local covariance of the diffusion model, DAPS reduces it to an isotropic scalar variance, Blade uses only the covariance of its evolving ensemble, and GenIPS combines both covariances sequentially across Steps~1 and~2.
All four samplers run in a shared codebase with identical diffusion priors and observation operators on each physical system, using the tuned settings of Supplementary Note~\ref{sec:setups}.
To make the methodological differences directly comparable, all descriptions below follow the unified notation of Supplementary Note~\ref{sec:genips}, with noisy particle~$\noisy_i$ at noise level~$\sig$, prior-denoised forecast particle~$\denoised_i$, moving Langevin chain position~$\pos_i$ with step size~$\dstep$, intermediate analysis particle~$\post_i$, and data misfit~$\misfit(\pos)$.

\begin{table}[H]
\centering
\caption{\textbf{Covariances used by each sampler.}
Full denotes a full covariance matrix, isotropic a single scalar variance across all state components, and a dash an unused covariance.}\label{tab:covariances}
\small
\begin{tabular}{@{}lcccc@{}}
\toprule
 & \multicolumn{2}{c}{Variational-type} & Ensemble-type & Hybrid \\
\cmidrule(lr){2-3}\cmidrule(lr){4-4}\cmidrule(l){5-5}
 & DAPS & MMPS & Blade & GenIPS \\
\midrule
Covariance from the diffusion model & Isotropic & Full & -- & Full \\
Covariance from the ensemble & -- & -- & Full & Full \\
\bottomrule
\end{tabular}
\end{table}

\subsection{Decoupled annealing posterior sampling (DAPS)}\label{sec:daps}
DAPS introduces the outer denoised-state annealing loop described in Supplementary Note~\ref{sec:prior-annealing}, but replaces the unknown denoising distribution $p(\cleanstate\mid\noisy_i)$ inside the clean-state conditional with an isotropic Gaussian~\cite{Zhang2025-daps-cvpr}.
At each noise level $\sig$, a few Euler steps of the PF-ODE map each noisy particle $\noisy_i$ to a denoised forecast particle $\denoised_i$.
Assuming $p(\cleanstate\mid\noisy_i)\approx\gauss{\denoised_i}{\omega^2\Id}$ with heuristic scalar width $\omega$, DAPS forms the per-particle clean-state posterior target
\begin{equation}\label{eq:daps-target}
    \target_i^{\mathrm{DAPS}}(\pos)\;\propto\;\gaussden{\pos}{\denoised_i}{\omega^2\Id}\,e^{-\misfit(\pos)}.
\end{equation}
Starting from $\pos_i=\denoised_i$, each particle independently runs a fixed number of overdamped Langevin iterations of size $\dstep$ targeting $\target_i^{\mathrm{DAPS}}(\pos)$, returning the analysis particle $\post_i$ to be re-noised to the next level.

Because the isotropic Gaussian factor in equation~\eqref{eq:daps-target} is differentiated in closed form, DAPS evaluates the diffusion model only inside the PF-ODE and spends one backward pass through the observation operator~$\obsop$ per Langevin iteration.
However, this isotropic approximation discards all spatial and cross-variable correlations learned by the diffusion prior and assigns the same scalar variance to every state component, while evolving particles independently with a scalar step size.
To overcome these limitations, GenIPS keeps the same outer loop, adds the local-covariance warm-up of Step~1, replaces $\target_i^{\mathrm{DAPS}}(\pos)$ with the smoothed-prior target $\target_i(\pos)$ of equation~\eqref{eq:smooth-score}, and replaces independent chains with ensemble-preconditioned interacting particle sampling.

\subsection{Moment matching posterior sampling (MMPS)}\label{sec:mmps}
Whereas DAPS assumes an isotropic Gaussian for $p(\cleanstate\mid\noisy_i)$ and retains the nonlinear observation operator inside a Langevin chain, MMPS makes the opposite modelling trade-off~\cite{Rozet2024-diem-neurips}.
At each reverse diffusion level, MMPS approximates $p(\cleanstate\mid\noisy_i)$ by the full local Tweedie Gaussian~$\gauss{\tmean_i}{\Ctw[i]}$ of equation~\eqref{eq:tweedie} and linearises the observation operator~$\obsop$ at the conditional mean~$\tmean_i$ with Jacobian $\obsjac[i]=\obsop'(\tmean_i)$, defining the Gaussian clean-state posterior target
\begin{equation}\label{eq:mmps-target}
    \target_i^{\mathrm{MMPS}}(\pos)\;\propto\;\gaussden{\pos}{\tmean_i}{\Ctw[i]}\,\exp\!\Bigl(-\tfrac{1}{2}\bigl\lVert\obscov^{-1/2}\bigl(\obs-\obsop(\tmean_i)-\obsjac[i](\pos-\tmean_i)\bigr)\bigr\rVert^2\Bigr).
\end{equation}
Comparing equation~\eqref{eq:mmps-target} directly with equation~\eqref{eq:daps-target} highlights the core assumption difference: MMPS replaces DAPS's isotropic variance $\omega^2\Id$ with the full state-dependent prior covariance $\Ctw[i]$, while replacing the exact nonlinear misfit $\misfit(\pos)$ with its local linearisation.

Because $\target_i^{\mathrm{MMPS}}(\pos)$ is Gaussian, the noisy-state likelihood $p(\obs\mid\noisy_i)=\int p(\obs\mid\cleanstate)\,p(\cleanstate\mid\noisy_i)\,\dd\cleanstate$ has a closed form without running any Langevin chain.
Neglecting the derivative of $\Ctw[i]$ with respect to $\noisy_i$, its score correction to the reverse process is~\cite{Rozet2024-diem-neurips}
\begin{equation}\label{eq:mmps-score}
    \nabla_{\noisy_i}\log p(\obs\mid\noisy_i)\;\approx\;\frac{1}{\sig^2}\,\Ctw*[i]\,\obsjac*[i]\,\big[\obsjac[i]\,\Ctw[i]\,\obsjac*[i]+\obscov\big]^{-1}\big[\obs-\obsop(\tmean_i)\big],
\end{equation}
where $\Ctw*[i]=\sig^2(\partial\denoiser/\partial\noisy)\T$ equals the Tweedie covariance~$\Ctw[i]$ for an exact denoiser.
Comparing equation~\eqref{eq:mmps-score} with equation~\eqref{eq:warmup} shows that MMPS's score correction is exactly the undamped Kalman increment of GenIPS Step~1 divided by $\sig^2$.
By equation~\eqref{eq:denoiser-score}, adding this correction to the prior score shifts the conditional mean~$\tmean_i$ by that Kalman increment.

As in GenIPS Step~1, MMPS solves the linear system in equation~\eqref{eq:mmps-score} matrix-free using a few Krylov iterations via automatic differentiation through the denoiser~$\denoiser$ and observation operator~$\obsop$.
However, because MMPS repeats this linearised Gaussian update at every reverse level and evolves particles independently, its local Gaussian and tangent approximations govern the final ensemble spread directly and require differentiating through the diffusion model at every level.
GenIPS avoids this limitation by applying the same increment only once per noise level as a warm-up, leaving Step~2 to correct non-Gaussian structure and spread calibration.

\subsection{Derivative-free Bayesian inversion (Blade)}\label{sec:blade}
Blade is an ensemble-type sampler designed for black-box observation operators where gradients of $\obsop$ are unavailable~\cite{Zheng2025-blade-arxiv}.
It adopts a split-Gibbs formulation that separates the prior and likelihood onto two coupled clean states, alternating between a prior denoising step that produces forecast particles $\{\denoised_i\}_{i=1}^{\nens}$ from the diffusion model and a likelihood step that assimilates the observations at an annealed coupling width $\rho$.
Given $\denoised_i$, the likelihood step targets the per-particle conditional density
\begin{equation}\label{eq:blade-target}
    \target_i^{\mathrm{Blade}}(\pos)\;\propto\;\gaussden{\pos}{\denoised_i}{\rho^2\Id}\,\exp\!\Big(-\frac{\misfit(\pos)}{c^2}\Big),
\end{equation}
where $c$ scales the effective observation noise.
Written in this form, equation~\eqref{eq:blade-target} mirrors DAPS's isotropic coupling around~$\denoised_i$ in equation~\eqref{eq:daps-target}, with the noise-scaled misfit $\misfit(\pos)/c^2$.
As~$\rho\to 0$, the marginal matches the stated posterior only at $c=1$, whereas in practice the scaling factor~$c$ is tuned on development cases to offset likelihood-step approximations~\cite{Zheng2025-blade-arxiv}.

Where Blade departs sharply from DAPS and MMPS is in how it samples equation~\eqref{eq:blade-target}.
Starting from $\pos_i=\denoised_i$, Blade evolves all $\nens$ particles jointly by overdamped Langevin iterations of size $\dstep$ preconditioned by the live ensemble covariance $\Cens=\frac{1}{\nens}\sum_{j=1}^{\nens}\tilde{\pos}_j\tilde{\pos}_j\T$, where $\tilde{\pos}_j=\pos_j-\bar{\pos}$ is each particle's deviation from the ensemble mean $\bar{\pos}$:
\begin{equation}\label{eq:blade-step}
    \pos_i\leftarrow\pos_i-\dstep\,\mathbf{e}_i+\dstep\,\Big(\frac{1}{\rho^2}\Cens(\denoised_i-\pos_i)+\frac{\dimx+1}{\nens}\tilde{\pos}_i\Big)+\sqrt{\frac{2\dstep}{\nens}}\sum_{j=1}^{\nens}\Xi_{ij}\tilde{\pos}_j,
    \qquad
    \mathbf{e}_i=\frac{1}{\nens c^2}\sum_{j=1}^{\nens}\langle\mathbf{r}_i,\mathbf{r}_j-\bar{\mathbf{r}}\rangle\,\tilde{\pos}_j,
\end{equation}
with whitened residuals $\mathbf{r}_j=\obscov^{-1/2}\bigl(\obs-\obsop(\pos_j)\bigr)$, mean residual $\bar{\mathbf{r}}$, and independent standard normal draws~\mbox{$\Xi_{ij}\sim\gauss{0}{1}$}.
Here $\mathbf{e}_i$ replaces the preconditioned misfit gradient $\Cens\nabla\misfit(\pos_i)/c^2$ via ensemble statistical linearisation (exact for linear $\obsop$ within the ensemble span), while $\frac{\dimx+1}{\nens}\tilde{\pos}_i$ is the finite-ensemble divergence correction required because $\Cens$ moves with the particles~\cite{Zheng2025-blade-arxiv}.
At the end of the likelihood chain, the analysis particles $\post_i$ receive isotropic Gaussian noise whenever the ensemble spread falls below $\rho$, and the prior step treats each resulting noisy particle as an input at level $\rho$ and denoises it back to an updated forecast particle $\denoised_i$.

Blade thus needs only forward calls to the observation operator~$\obsop$ and denoiser~$\denoiser$, avoiding all derivatives.
However, every drift and noise term in equation~\eqref{eq:blade-step} is confined to the span of the ensemble deviations $\{\tilde{\pos}_j\}$ (at most~\mbox{$\nens-1$} dimensions), with only the isotropic re-noising before the prior step leaving that subspace.
For small ensembles in high dimensions or nonlinear operators, this subspace restriction, statistical linearisation and noise scaling factor~$c$ introduce substantial bias.
To avoid these biases, GenIPS uses exact gradients of the data misfit~$\misfit$, retains the smoothed diffusion prior inside the target density~$\target_i(\pos)$, and freezes its localised, identity-blended preconditioner~$\precond$ of main equation~(8) across each chain, preventing both the divergence term and subspace collapse.

\section{Evaluation metrics}\label{sec:metrics}
All four samplers are evaluated in physical space on identical test cases across five physical systems, comprising two benchmarks with reference posteriors and three high-dimensional applications.
These five systems are the chaotic Lorenz-63 system and two-dimensional Poisson source inversion, together with Turbulence (two-dimensional Rayleigh--B\'enard convection, RBC), Weather (fifth-generation European Centre for Medium-Range Weather Forecasts atmospheric reanalysis, ERA5) and Groundwater (continental United States water-table depth, CONUS), with full experimental setups given in Supplementary Note~\ref{sec:setups}.
Across all five systems, we evaluate each sampler along four complementary properties: mean accuracy through ensemble-mean root-mean-square error (mean RMSE), overall ensemble accuracy through the fair continuous ranked probability score (CRPS), uncertainty calibration through the finite-ensemble spread-skill ratio (SSR) and 90\% interval coverage, and joint distributional distance to the reference posterior through the sliced Wasserstein distance (SWD) on the two benchmarks.

\subsection{Metric definitions}\label{sec:metric-defs}
For a single test case, let $\{\mathbf{x}_i\}_{i=1}^{\nens}$ denote the evaluated physical-space ensemble of $\nens$ posterior states (\mbox{$\nens\ge 2$}) and~$\mathbf{x}^\star$ the corresponding true physical state, with~\mbox{$j=1,\dots,M$} indexing the scored scalar state entries $x_{i,j}$ and $x^\star_j$.
On Turbulence, each test case is a 20-frame window, and the scored entries span a designated band of unobserved forecast lead times after the observed frames (Supplementary Note~\ref{sec:setup-rbc}).
We thus refer to the resulting scores as lead-band RMSE and lead-band $\crps$.
On Weather, the scored entries cover every unobserved grid point across nine headline channels: 500~hPa geopotential, 850~hPa temperature, 700~hPa specific humidity,~850~hPa zonal and meridional wind, 2~m temperature,~10~m zonal and meridional wind, and mean sea-level pressure.
Horizontal averages on Weather carry cosine-latitude area weights to account for grid cells shrinking towards the poles, and sampler ratios are averaged across the nine channels on a logarithmic scale.

\paragraph{Mean RMSE.}
Let $\bar{\mathbf{x}}=\frac{1}{\nens}\sum_{i=1}^{\nens}\mathbf{x}_i$ denote the ensemble mean and $e_j=\bar{x}_j-x^\star_j$ its entrywise error.
The ensemble-mean root-mean-square error is then
\begin{equation}\label{eq:rmse}
    \mathrm{RMSE} = \sqrt{\frac{1}{M}\sum_{j=1}^{M} e_j^2}.
\end{equation}
On Poisson, where the exact posterior is available in closed form, we follow PosteriorBench~\cite{Yao2026-posteriorbench-arxiv} and measure mean accuracy by the relative $L_2$ error $\norm{\bar{\mathbf{x}}-\bar{\mathbf{x}}_{\mathrm{ref}}}_2 / \norm{\bar{\mathbf{x}}_{\mathrm{ref}}}_2$ against the exact posterior mean $\bar{\mathbf{x}}_{\mathrm{ref}}$ averaged over~1,000 exact draws.

\paragraph{Fair CRPS.}
To assess overall ensemble accuracy alongside the ensemble mean, we use the fair continuous ranked probability score~\cite{Gneiting2007-proper-scores,Ferro2014-fair-crps}, which extends absolute error from a single estimate to the ensemble distribution of each variable (defined entrywise in equation~(10) of the main text and averaged over all $M$ scored entries):
\begin{equation}\label{eq:crps}
    \crps = \frac{1}{M}\sum_{j=1}^{M}\left(\frac{1}{\nens}\sum_{i=1}^{\nens}\bigl\lvert x_{i,j}-x^\star_j\bigr\rvert - \frac{1}{2\nens(\nens-1)}\sum_{i\neq i'}\bigl\lvert x_{i,j}-x_{i',j}\bigr\rvert\right).
\end{equation}
At each entry $j$, the first term measures the average distance of ensemble members from the true state and the second rewards ensemble diversity, reducing to the absolute error for a single-point prediction so that a lower score reflects both smaller errors and well-calibrated spread.
The pairwise divisor $\nens(\nens-1)$ removes finite-ensemble bias so that $\crps$ is an unbiased estimator of the underlying distribution's CRPS for any ensemble size $\nens$~\cite{Ferro2014-fair-crps}.
On Poisson, Fig.~2 and Table~1 of the main text report the posterior-expected fair CRPS, obtained by evaluating equation~\eqref{eq:crps} with each of the 1,000 exact posterior draws in place of $\mathbf{x}^\star$ and averaging the resulting scores.
Because the true field is itself a draw from the posterior, this posterior-expected score has the same expectation as scoring against the single truth while reducing case-to-case variance.

\paragraph{Spread-skill ratio (SSR).}
To test whether ensemble spread matches estimation error, we define the unbiased entrywise ensemble variance
\begin{equation}\label{eq:ens-var}
    S_j^2 = \frac{1}{\nens-1}\sum_{i=1}^{\nens}(x_{i,j}-\bar{x}_j)^2,
\end{equation}
and form the finite-ensemble spread-skill ratio~\cite{Fortin2014-spread-skill} of equation~(10) of the main text:
\begin{equation}\label{eq:ssr}
    \ssr = \sqrt{\frac{\nens+1}{\nens}}\,\sqrt{\frac{\sum_{j=1}^{M} S_j^2}{\sum_{j=1}^{M} e_j^2}}.
\end{equation}
For a well-calibrated ensemble whose members and the true state $\mathbf{x}^\star$ are drawn from the same posterior distribution, the expected squared error of the ensemble mean exceeds the ensemble variance by a finite-sample factor of $(\nens+1)/\nens$, reflecting both the uncertainty of the truth and the sampling error of the $\nens$-member mean.
Including the prefactor~\mbox{$\sqrt{(\nens+1)/\nens}$} removes this finite-ensemble offset so that a calibrated ensemble has target $\ssr=1.0$ for any ensemble size $\nens$.
Therefore, values below~$1.0$ indicate under-dispersion (an overconfident ensemble whose spread is too narrow relative to actual errors), whereas values above~$1.0$ indicate over-dispersion (an overly conservative ensemble whose spread exceeds actual errors).
Across multiple test cases, $\ssr$ is aggregated in one of two ways: either by summing~$S_j^2$ and~$e_j^2$ over all scored entries and test cases before taking the ratio once (Lorenz-63 and Groundwater), or by computing $\ssr$ on each test case and averaging the resulting values (Turbulence).
On Weather,~$S_j^2$ and~$e_j^2$ are summed with cosine-latitude area weights within each channel to form a per-channel $\ssr$, which is then averaged across the nine headline channels.
On Poisson, where the exact posterior is known, Fig.~2 and Table~1 report the direct ratio of ensemble spread to exact reference spread (target $1.0$), with each spread defined as the Euclidean norm of the pixelwise standard deviation.
However, because $\ssr$ checks only an aggregate second-moment balance, $\ssr=1.0$ is necessary rather than sufficient for full posterior calibration~\cite{Dirkson2026-reliability}: under nonlinear, non-Gaussian or multimodal posteriors, validating the full distribution requires reading $\ssr$ alongside mean RMSE, CRPS, 90\% coverage and, where available, SWD against a reference posterior.

\paragraph{Central 90\% interval coverage.}
To complement $\ssr$ with a direct quantile check, we measure how often the true state falls inside the central 90\% prediction interval of the ensemble.
At each scored entry $j$, we sort the $\nens$ ensemble values from smallest to largest and extract the 5th and 95th percentiles, $q_{0.05,j}$ and $q_{0.95,j}$, by linear interpolation between adjacent sorted values (placing quantile $q$ at rank $1+(\nens-1)q$, the default NumPy percentile rule).
The 90\% interval coverage is then the percentage of scored entries whose true value $x^\star_j$ lies within $[q_{0.05,j}, q_{0.95,j}]$, averaged over the 1,000 exact posterior draws on Poisson.
However, because sample percentiles estimated from a finite ensemble of $\nens$ members are slightly narrower on average than population percentiles, even a calibrated $\nens$-member ensemble drawn from the exact posterior achieves an expected coverage below 90\% (ranging from 80.7\% at $\nens=16$ to 88.2\% at $\nens=100$), approaching~90\% only as~$\nens$ grows.
Therefore, we evaluate each sampler's~90\% coverage against this finite-ensemble target~$c^*$ rather than 90\%, whereas $\ssr$ has a fixed target of~\mbox{$c^*=1.0$}.
On Poisson, this coverage target is measured directly from exact $\nens$-member reference draws.
On the other four systems, it is computed by Monte Carlo simulation of calibrated $\nens$-member ensembles and truths under the same linear percentile rule (Supplementary Table~\ref{tab:cov-targets}).

\begin{table}[htbp]
\centering
\caption{\textbf{Ensemble sizes, scored test-case counts and finite-ensemble~90\% coverage targets.}
The rightmost column gives the target~$c^*$ for 90\% interval coverage (the expected coverage of a calibrated $\nens$-member ensemble under linear percentile interpolation, measured from exact reference draws on Poisson and by Monte Carlo simulation on the other four systems).
For $\ssr$, the target is fixed at $c^*=1.0$ across all systems.
A dash indicates systems without a reference posterior.
$^{\mathrm{a}}$Two seeds per trajectory (128 runs), with coverage using the first seed and reference-posterior SWD using the 60 validated trajectories whose particle-smoother reference passes both quality checks in Supplementary Note~\ref{sec:setup-l63}.
$^{\mathrm{b}}$Evaluated across 16 simulations and three tasks (Supplementary Note~\ref{sec:setup-rbc}).}
\label{tab:cov-targets}
\small
\setlength{\tabcolsep}{5pt}
\begin{tabular}{@{}lcccc@{}}
\toprule
Physical system & $\nens$ & Scored test cases & Reference posterior & \begin{tabular}{@{}c@{}}90\% coverage\\target~$c^*$ (\%)\end{tabular} \\
\midrule
Lorenz-63 & 25 & 64$^{\mathrm{a}}$ & Particle smoother (2,000 paths) & 83.5 \\
Poisson & 100 & 64 & Exact closed form (1,000 draws) & 88.2 \\
Turbulence (RBC) & 64 & 48$^{\mathrm{b}}$ & -- & 87.3 \\
Weather (ERA5) & 32 & 12 & -- & 85.0 \\
Groundwater (CONUS) & 16 & 74 & -- & 80.7 \\
\bottomrule
\end{tabular}
\end{table}

\paragraph{Sliced Wasserstein distance (SWD).}
On Lorenz-63 and Poisson, where reference posterior ensembles are available, we measure discrepancy between full joint posterior distributions using the sliced Wasserstein-1 distance~\cite{Bonneel2015-sliced-wasserstein}.
Given the empirical distribution $\hat{\mu}$ of the $\nens$ posterior states and the reference posterior ensemble $\mu_{\mathrm{ref}}$, SWD averages the one-dimensional Wasserstein-1 distance $W_1$ across $J$ random projection directions $\mathbf{w}_k$:
\begin{equation}\label{eq:swd}
    \mathrm{SWD}(\hat{\mu},\mu_{\mathrm{ref}}) = \frac{1}{J}\sum_{k=1}^{J} W_1\bigl(\mathbf{w}_k\T \hat{\mu},\, \mathbf{w}_k\T \mu_{\mathrm{ref}}\bigr),
\end{equation}
where $\mathbf{w}_k\T \hat{\mu}$ and $\mathbf{w}_k\T \mu_{\mathrm{ref}}$ are the one-dimensional distributions of the scalar projections $\mathbf{w}_k\T \mathbf{x}_i$, and each $W_1$ distance equals the mean absolute difference between their quantile functions.
Following each benchmark's protocol, these directions $\mathbf{w}_k$ are $J=200$ unit vectors drawn uniformly on the sphere on Lorenz-63 (with each $W_1$ evaluated on~400 midpoint quantiles), and $J=128$ smooth Gaussian random fields on Poisson following PosteriorBench~\cite{Yao2026-posteriorbench-arxiv}.
On Lorenz-63, SWD is evaluated against the 2,000 particle-smoother trajectories on the 60 of 64 test trajectories whose reference passes both particle-smoother quality checks in Supplementary Note~\ref{sec:setup-l63} (referred to below as the 60 validated trajectories), and is reported as the excess above the finite-sample floor of $\nens=25$ exact reference draws, bounded below by $0.05$ times that floor.
On Poisson, SWD is evaluated directly against the 1,000 exact posterior draws across all 64 test cases.

\subsection{Relative scores and bootstrap confidence intervals}\label{sec:relative-bootstrap}

\paragraph{Normalisation and aggregation in Fig.~2 and Table~1 of the main text.}
To compare all five metrics on a common radial scale in the radar plots of Fig.~2 of the main text, each metric value $c$ is mapped onto $(0,1.0]$ so that~$1.0$ at the outer ring always indicates optimal performance.
For mean RMSE, fair CRPS and SWD, each sampler is plotted at radius $c_{\min}/c$, where $c_{\min}$ is the lowest error achieved among the four samplers on that system.
For SSR and~90\% coverage, each sampler is plotted at radius $\min(c/c^*,\, c^*/c)$, with~\mbox{$c^*=1.0$} for SSR and~$c^*$ set to the finite-ensemble coverage target in Supplementary Table~\ref{tab:cov-targets} for 90\% coverage.
In Table~1 of the main text, the ensemble-accuracy columns report the ratio $\crps_{\mathrm{comp}}/\crps_{\mathrm{GenIPS}}$ (values above~$1.0$ favour GenIPS), while the spread-calibration columns report SSR directly (or ensemble spread over exact reference spread on Poisson).
All shaded cells share a logarithmic colour scale centred at~$1.0$ so reciprocal factors such as $0.5$ and $2.0$ carry equal visual weight.

Across multiple test cases or channels, positive scores and sampler ratios are often aggregated by their geometric mean (averaging their logarithms and exponentiating back), so that proportional factors such as $0.5\times$ and $2\times$ carry equal weight and no single high-error case dominates.
Following each benchmark's protocol, Lorenz-63 averages mean RMSE and paired per-trajectory $\crps$ ratios geometrically, while Poisson averages all error metrics and the spread ratio geometrically across test cases.
On Turbulence, absolute metrics are arithmetic means across test cases whereas the $\crps$ ratio is a geometric mean of paired per-simulation ratios.
On Groundwater, entrywise errors and variances are summed across all test cases before forming ratios, and on Weather, cosine-latitude-weighted sums are formed per channel and sampler ratios are averaged geometrically across the nine headline channels.
Finally,~90\% interval coverage is averaged arithmetically across test cases on Lorenz-63, Poisson and Turbulence, computed jointly across all scored entries on Groundwater, and computed per channel before averaging across the nine headline channels on Weather.

\paragraph{Paired ratios and bootstrap confidence intervals.}
To compare a competing sampler against GenIPS across~$n$ independent test cases on a benchmark (Fig.~3d of the main text), we pair the two samplers on each test case~\mbox{$k=1,\dots,n$} through the log-ratio
\begin{equation}\label{eq:log-ratio}
    \ell_k = \log\!\left(\frac{c_{\mathrm{comp},k}}{c_{\mathrm{GenIPS},k}}\right),
\end{equation}
where $c_{\mathrm{comp},k}$ and $c_{\mathrm{GenIPS},k}$ are their error metrics (fair $\crps$ or SWD) on case $k$.
Pairing on each test case removes baseline difficulty variation across cases so that the comparison isolates sampler performance.
We summarise the benchmark by the geometric-mean ratio $\exp\bigl(\frac{1}{n}\sum_{k=1}^{n}\ell_k\bigr)$, for which values above~$1.0$ indicate lower error for GenIPS.

To quantify how much this geometric-mean ratio could vary across a different finite test set, we compute 90\% confidence intervals by nonparametric percentile bootstrapping.
Specifically, we draw $n$ test cases at random with replacement from the test set, recompute the geometric-mean ratio on that resampled set, and repeat this procedure thousands of times (20,000 resamples on Lorenz-63 and 10,000 on Poisson).
The 5th and 95th percentiles of the resulting resampled ratios form the 90\% confidence interval.
On Lorenz-63, because each trajectory is run with two random seeds, we first average $\ell_k$ over the two seeds within each trajectory and then resample across the $n=60$ validated trajectories.
On Poisson, we resample directly across the $n=64$ independent test fields.
In Fig.~3d of the main text, any confidence interval narrower than the marker width (specifically DAPS on Poisson) is omitted for visual clarity and reported numerically in Supplementary Note~\ref{sec:ext-ratios}.

\paragraph{Selection of representative cases.}
All qualitative examples in Figs.~3 and~4 of the main text are selected by fixed median rules rather than manual inspection, taking the upper of the two central cases whenever the test-case count is even.
For Lorenz-63 (Fig.~3a,b), we show the trajectory at the median two-seed mean log $\crps$ ratio (GenIPS to MMPS) across the~60 validated trajectories, plotted for its first random seed.
For Poisson (Fig.~3c), we show the test field at the median GenIPS-to-reference $\crps$ ratio across the 64 test cases.
For the three high-dimensional applications (Fig.~4), we show the test case at the median per-case GenIPS-to-MMPS $\crps$ ratio over the 48 Turbulence test cases, the 12 Weather test cases and the 62 eastern Groundwater test cases (matching the eastern tile displayed in Fig.~4c).

\section{Experimental setups}\label{sec:setups}
Our evaluation spans five physical systems of increasing scale and complexity: two benchmarks with reference posteriors (Lorenz-63 and Poisson) followed by three high-dimensional applications, namely Turbulence, Weather and Groundwater (Supplementary Table~\ref{tab:systems}).
Across these five systems, the sampled state $\state$ spans dimensions from $\dimx=75$ to $\dimx=524{,}288$, encoding physical-space windows of up to $1.81\times10^7$ grid values on Weather.
Only Poisson is sampled directly in physical space ($\dimx=4{,}096$).
On the other four systems, sampling takes place in the compressed latent space of a pretrained convolutional neural network (CNN) autoencoder (one-dimensional temporal convolutions on Lorenz-63 and two-dimensional spatial convolutions per frame on Turbulence, Weather and Groundwater).
In these four latent-space systems, the state $\state$ is the encoded representation of a multi-frame physical window, and the observation operator $\obsop$ incorporates the decoder so that data assimilation remains tied directly to physical-space observations.
On every test case, all samplers share the same diffusion prior, observation operator and $m$ scalar observations, and return an ensemble of $\nens$ particles.
Below, we first summarise the diffusion-schedule mapping and sampler configurations shared across all five systems, and then detail each system in turn under a common four-part structure: physical system and data, representation and diffusion prior, observations and evaluation, and system-specific sampler settings.

\begin{table}[!htb]
\centering
\caption{\textbf{State spaces, observations and test sets across the five physical systems.}
Here~$\dimx$ denotes the dimension of the sampled state~$\state$ (latent CNN encoding on four systems, physical field on Poisson), $m$ is the number of scalar observations per test case and~$\nens$ is the ensemble size.
Turbulence is expanded into tasks 1 to 3, which share the same state space and 16 test simulations.}\label{tab:systems}
\small
\setlength{\tabcolsep}{4.5pt}
\begin{tabular}{@{}l l r r r l@{}}
\toprule
Physical system & Sampled state & $\dimx$ & $m$ & $\nens$ & Test cases \\
\midrule
Lorenz-63 & Latent, 1D CNN (400 steps) & 75 & 12 & 25 & 64 trajectories \\
Poisson & Physical ($64\times64$ field) & 4,096 & 32 & 100 & 64 source fields \\
\addlinespace[3pt]
Turbulence (RBC) & Latent, 2D CNN (20 frames) & 20,480 & & 64 & 16 simulations/task \\
\quad Task 1 & Observed frames 0 to 3 & & 1,024 & & scored frames 5 to 11 \\
\quad Task 2 & Observed frame 0 & & 256 & & scored frames 2 to 8 \\
\quad Task 3 & Observed frames 0, 4, 8, 12, 16 & & 1,280 & & scored frames 18, 19 \\
\addlinespace[3pt]
Weather (ERA5) & Latent, 2D CNN (32 frames) & 524,288 & 45,264 & 32 & 12 monthly windows \\
Groundwater (CONUS) & Latent, 2D CNN (16 frames) & 32,768 & 256 & 16 & 37 tiles $\times$ 2 windows \\
\bottomrule
\end{tabular}
\end{table}

\paragraph{Shared diffusion-schedule and sampler configuration.}
Across all five systems, GenIPS uses the noise-level schedule of Karras et al.~\cite{Karras2022-edm}, in which $\sig_\lev^{1/7}$ decreases linearly with the level index $\lev$.
On the four latent-space systems, however, the pretrained diffusion priors are noise-prediction networks $\epsilon_\theta$ trained on a discrete 1,000-step variance-preserving schedule~\cite{Ho2020-ddpm-neurips}, where noisy states take the form $\tilde{\noisy}_t=\sqrt{\nu_t}\,\state+\sqrt{1-\nu_t}\,\renoise$ with $\nu_t$ decreasing from~$1$ towards~$0$.
Rescaling by $\sqrt{\nu_t}$ maps these discrete priors directly onto the continuous additive-noise form of Supplementary Note~\ref{sec:prior-annealing}:
\begin{equation}\label{eq:vp}
    \noisy=\frac{\tilde{\noisy}_t}{\sqrt{\nu_t}},\qquad
    \sig_t=\sqrt{\frac{1-\nu_t}{\nu_t}},\qquad
    \denoiser(\noisy,\sig_t)=\noisy-\sig_t\,\epsilon_\theta(\tilde{\noisy}_t,t).
\end{equation}
Because each trained network recognises only its 1,000 discrete noise levels $\sig_t$, every level of the Karras schedule is snapped to the nearest $\sig_t$, and any \pfode{} step that lands on the same discrete level at low noise is skipped.
On Poisson, where the diffusion model is trained continuously, the \pfode{} always takes four second-order Heun steps followed by one Euler step (9 denoiser evaluations per forecast).

With this common prior interface in place, GenIPS runs with comparable algorithmic settings across all five systems (Supplementary Table~\ref{tab:genips-settings}).
At every noise level, each forecast particle undergoes a warm-up using three Krylov iterations of either conjugate gradients (CG) or the generalised minimal residual method (GMRES).
CG requires a symmetric positive definite linear operator (guaranteed for the exact denoiser but potentially lost for a trained denoiser), whereas GMRES handles any invertible operator.
The interacting Langevin chain then runs for 8 to~32 iterations per level.
Where spatial localisation applies (Poisson, Turbulence and Weather), the taper~$\taper$ uses the Gaspari--Cohn correlation function~\cite{Gaspari1999-correlation}.
Lorenz-63 and Groundwater use global ensemble covariance without localisation, and Poisson replaces the isotropic floor $\floor$ with the observation-conditioned preconditioner of equation~\eqref{eq:poisson-precond}.

Sampler settings for all four methods were tuned on separate development cases for each system (Supplementary Tables~\ref{tab:genips-settings} and~\ref{tab:baseline-settings}), except on Weather (where tuning used the 2019 evaluation dates) and GenIPS's 80-level schedule on Lorenz-63 (selected on the test trajectories).
MMPS uses at least as many noise levels as GenIPS.
On the four systems trained on a discrete 1,000-level schedule, snapping MMPS's schedule to the nearest trained noise levels merges duplicate low-noise points, leaving the unique level counts listed in Supplementary Table~\ref{tab:baseline-settings}.
Blade uses the same ensemble size $\nens$ as GenIPS except on Groundwater, where it propagates 64 particles for covariance stability and scores the first 16 to match GenIPS.
Across levels, Blade shrinks its coupling width from the largest to the smallest listed value, scales its likelihood step size inversely with the ensemble drift norm, and scales the observation noise by the factor $c$ of equation~\eqref{eq:blade-target}.

\begin{table}[!htb]
\centering
\caption{\textbf{GenIPS settings across the five physical systems.}
Notation follows Supplementary Note~\ref{sec:genips}.
A damping factor of 1 applies the full Kalman increment, whereas `search' selects the damping factor~$\kstep$ by repeated halving until the data misfit decreases (jointly across the ensemble on Weather, Supplementary Note~\ref{sec:setup-era5}, and per particle on Groundwater, Supplementary Note~\ref{sec:setup-conus}).
A dash indicates that a component does not apply (no missing data): Poisson uses equation~\eqref{eq:poisson-precond} rather than the isotropic floor~$\floor$ and is static in time, and Lorenz-63 and Groundwater use global covariance without localisation.}\label{tab:genips-settings}
\small
\begin{tabular}{@{}lccccc@{}}
\toprule
 & Lorenz-63 & Poisson & Turbulence & Weather & Groundwater \\
 & & & (RBC) & (ERA5) & (CONUS) \\
\midrule
\multicolumn{6}{@{}l}{\textit{Noise levels and forecast particle}}\\
Number of noise levels $\nlev$ & 80 & 25 & 34 & 59 & 34 \\
Largest noise level $\sig_\nlev$ & 5 & 10 & 20 & 100 & 100 \\
Smallest noise level $\sig_1$ & 0.015 & 0.010 & 0.010 & 0.015 & 0.019 \\
Steps of the \pfode{} & $\le5$ & 5 & $\le5$ & $\le5$ & $\le5$ \\
\addlinespace
\multicolumn{6}{@{}l}{\textit{Warm-up}}\\
Krylov method & GMRES & GMRES & GMRES & CG & CG \\
Krylov iterations & 3 & 3 & 3 & 3 & 3 \\
Damping factor $\kstep$ & 1 & 1 & 1 & search & search \\
\addlinespace
\multicolumn{6}{@{}l}{\textit{Interacting particle sampling}}\\
Langevin iterations $\nsteps$ & 8 & 16 & 8 & 8 & 32 \\
Retained velocity fraction $\retain$ & 0.5 & 0.5 & 0.5 & 0.5 & 0.5 \\
Step-size fraction $\stepfrac$ & 0.25 & 0.1 & 0.1 & 0.5 & 0.25 \\
Smoothing ratio $\smoothratio$ & 1 & 0.71 & 1 & 1 & 1 \\
Isotropic floor $\floor$ & 0.05 & -- & 0.05 & 0.05 & 0.05 \\
Half-width of $\taper$ in space & -- & 8 cells & 16 points & 2,500 km & -- \\
Half-width of $\taper$ in time & -- & -- & 4 frames & 4 frames & -- \\
Safeguard & on & off & on & on & on \\
\bottomrule
\end{tabular}
\end{table}

\begin{table}[!htb]
\centering
\caption{\textbf{Competing sampler settings across the five physical systems.}
For MMPS on discrete-schedule systems, level counts give the number of unique trained noise levels visited.
For Blade, the noise scaling factor $c$ scales the observation-error standard deviation in equation~\eqref{eq:blade-target}.}\label{tab:baseline-settings}
\small
\begin{tabular}{@{}lccccc@{}}
\toprule
 & Lorenz-63 & Poisson & Turbulence & Weather & Groundwater \\
 & & & (RBC) & (ERA5) & (CONUS) \\
\midrule
\multicolumn{6}{@{}l}{\textit{DAPS}}\\
Number of noise levels & 50 & 200 & 50 & 97 & 50 \\
Largest noise level & 10 & 10 & 20 & 100 & 10 \\
Smallest noise level & 0.1 & 0.1 & 0.2 & 0.015 & 0.1 \\
Steps of the \pfode{} & 5 & 5 & 5 & 5 & 5 \\
Langevin iterations per noise level & 50 & 100 & 50 & 32 & 50 \\
\addlinespace
\multicolumn{6}{@{}l}{\textit{MMPS}}\\
Number of noise levels & 191 & 100 & 99 & 191 & 221 \\
Krylov method & CG & GMRES & GMRES & CG & GMRES \\
Krylov iterations & 1 & 32 & 3 & 3 & 5 \\
\addlinespace
\multicolumn{6}{@{}l}{\textit{Blade}}\\
Number of particles & 25 & 100 & 64 & 32 & 64 \\
Number of coupling widths & 25 & 25 & 25 & 25 & 12 \\
Largest coupling width & 9.6 & 4.8 & 9.6 & 4.8 & 4.8 \\
Smallest coupling width & 0.16 & 0.01 & 0.16 & 0.08 & 0.08 \\
Langevin iterations per likelihood step & 50 & 50 & 50 & 50 & 50 \\
Step-size constant & 0.9 & 1.6 & 23.7 & 85 & 7.5 \\
Noise scaling factor $c$ & 0.15 & 0.23 & 0.0866 & 1 & 0.17 \\
\bottomrule
\end{tabular}
\end{table}

\subsection{Lorenz-63}\label{sec:setup-l63}

\paragraph{Physical system and data.}
The first benchmark assimilates sparse observations of the chaotic Lorenz-63 dynamical system~\cite{Lorenz1963-deterministic},
\begin{equation}\label{eq:lorenz}
    \dot{x}=\mu_1(y-x),\qquad
    \dot{y}=x(\mu_2-z)-y,\qquad
    \dot{z}=xy-\mu_3z,
\end{equation}
where the dot denotes the time derivative, with standard chaotic parameters $\mu_1=10$, $\mu_2=28$ and $\mu_3=8/3$.
Trajectories are integrated using the fourth-order Runge--Kutta scheme with time step $0.01$, discarding the first~1,500 steps as spin-up so that every retained trajectory lies on the attractor.
Each physical window holds all three components $(x,y,z)$ over 400 consecutive time steps (1,200 scalar entries), and 2,000 windows generated from random initial conditions form the training set.

\paragraph{Representation and diffusion prior.}
To compress each 400-step trajectory into a compact latent state, a one-dimensional convolutional autoencoder downsamples the time axis in four halving stages to 3 channels over~25 latent time steps.
Standardising the encoder output yields the sampled state $\state$ of dimension $\dimx=75$ ($16\times$ compression).
On this latent sequence, the diffusion prior is a diffusion transformer~\cite{Peebles2023-dit} with 2.98 million parameters (6 blocks, width~160,~5~attention heads) that processes the 25 latent time steps as tokens and predicts noise on the~\mbox{1,000-level} linear variance-preserving schedule~\cite{Ho2020-ddpm-neurips}.
The prior was trained for 4,000 epochs with AdamW (batch size~128, cosine learning rate from $3\times10^{-4}$ to $3\times10^{-5}$, weight decay $10^{-4}$), and sampling uses exponential moving average (EMA) weights with decay~$0.999$.

\paragraph{Observations and reference posterior.}
Observations record all three components at time steps 0, 100, 200 and 300 of the window (12 scalar observations in total), so the observation operator~$\obsop$ decodes the latent state and extracts those entries.
Observation errors are independent and Gaussian with a standard deviation equal to~$0.1$ times the Euclidean norm of the three noise-free values at each observed step plus $0.05$.
Evaluation covers 64 independent trajectories, each run with two random seeds per sampler.
To provide an exact-dynamics reference posterior in physical space, a bootstrap particle smoother~\cite{Gordon1993-bootstrap-pf} propagates $10^6$ particles from a flat initial-condition prior around the first observation, resampling at every observed step with Gaussian jitter of variance~$10^{-4}$ and tracing the ancestry of 2,000 final particles back to the initial time.
A reference trajectory is accepted only if both quality checks pass at every observed step: an effective sample size of at least 2,000 and at least 1,000 distinct ancestors among the 2,000 trajectories.
Both checks hold on 60 of the 64 test trajectories, which form the validated set for reference-posterior SWD comparisons.

\paragraph{System-specific sampler settings.}
On Lorenz-63, GenIPS specialises the general algorithm of Supplementary Notes~\ref{sec:warmup} and~\ref{sec:ips} in three ways.
First, because the warm-up linear system has only 12 unknowns, its $12\times12$ coefficient matrix is assembled explicitly via one vector-Jacobian product per row and particle and solved with GMRES on the CPU.
Second, the ensemble preconditioner uses global covariance without localisation (with the localisation taper~$\taper$ set to all ones) and normalises by the mean eigenvalue~$\operatorname{tr}(\Cens)/\dimx$ rather than the leading eigenvalue~$\eigmax$.
Third, the step size in equation~\eqref{eq:step} is computed per particle using the observation Jacobian at each forecast particle~$\denoised_i$ rather than at the forecast mean~$\dmean$, with the squared step size capped by the step-size fraction at~$\dstep^2\le\stepfrac$.
The implementation also retains the closing half kick of the final BAOAB iteration (9 gradient evaluations per level instead of $\nsteps=8$), which leaves the output positions $\post_i$ unchanged.

\subsection{Poisson source inversion}\label{sec:setup-poisson}

\paragraph{Physical system and data.}
The second benchmark is a two-dimensional linear inverse problem adapted from PosteriorBench~\cite{Yao2026-posteriorbench-arxiv}, in which an unknown source field $f$ generates a potential~$\phi$ on the unit square via the Poisson equation
\begin{equation}\label{eq:poisson}
    -\nabla^2\phi=f,
\end{equation}
with homogeneous Dirichlet boundary condition $\phi=0$.
Unlike the four latent-space systems, the sampled state~$\state$ is the physical source field directly on a $64\times64$ grid ($\dimx=4{,}096$), with the partial differential equation discretised as in PosteriorBench.

\paragraph{Exact prior and diffusion model.}
Following PosteriorBench~\cite{Yao2026-posteriorbench-arxiv}, the ground-truth prior over source fields is a mixture of Gaussian random fields spanning a $96\times64$ grid of correlation lengths and smoothness values (6,144 mixture components).
Because the Poisson equation is linear, this Gaussian-mixture prior admits an analytic Gaussian-mixture posterior from which exact reference states can be drawn.
However, all evaluated samplers receive a pretrained diffusion model rather than the analytic prior, so every sampler's discrepancy from the exact reference includes the common approximation error of the learned prior.
This diffusion model is a 54.1-million-parameter U-shaped neural operator from PosteriorBench~\cite{Yao2026-posteriorbench-arxiv} trained on 10,000 draws from the mixture (scaled to standard deviation $0.5$).
It operates across four resolutions from $64\times64$ down to $8\times8$ (64, 128, 256 and 256 channels, with four encoder and five decoder spectral-convolution blocks retaining half the Fourier modes per direction, plus self-attention at~\mbox{$16\times16$}).
Training followed the Karras et al.~\cite{Karras2022-edm} preconditioning and weighted denoising loss under log-normal noise ($\log\sig\sim\mathcal{N}(-1.2,\,1.2^2)$) with white perturbations matching the samplers' assumption (unlike PosteriorBench's default spatially correlated perturbations), running for 37,500 Adam steps (batch size~32, dropout~$0.13$, linear warm-up over $\approx$1,600 steps to learning rate $10^{-4}$, EMA half-life $\approx$1,600 steps).
On 200 development fields, this learned diffusion model exceeds the exact denoiser's mean squared error by 3 to 4\% for~$\sig>0.1$, rising to~10\% at~$\sig=0.03$ and~32\% at~\mbox{$\sig=0.003$}.

\paragraph{Observations and reference posterior.}
Observations measure the potential~$\phi$ at 32 randomly placed sensors, yielding an affine observation operator $\obsop(\state)=\mathsf{A}\state+\mathbf{a}$ with linear forward matrix~$\mathsf{A}$ and constant offset~$\mathbf{a}$.
Observation noise is independent and Gaussian with standard deviation equal to 5\% of the potential's standard deviation, giving observation-error covariance~$\obscov=(1.93\times10^{-4})^2\Id$.
Evaluation covers 64 held-out test source fields, each paired with~1,000 exact draws from the analytic Gaussian-mixture posterior.

\paragraph{System-specific sampler settings.}
On Poisson, the observation noise is very small, so the observation-misfit term curves far more sharply than the diffusion prior.
If Langevin sampling uses only the prior-based ensemble preconditioner of equation~(8) of the main text, this sharp observation curvature inflates the largest preconditioned target curvature $\lambda_{\max}(\precond\curv)$ in the step-size rule of equation~\eqref{eq:step}, forcing the step size $\dstep$ to become so small that 16 Langevin iterations barely move the particles across the posterior.
Because the Poisson observation operator is linear ($\obsop(\state)=\mathsf{A}\state+\mathbf{a}$), GenIPS avoids this bottleneck by folding the observation curvature directly into the preconditioner~$\precond$ through three Gaussian covariance updates:
\begin{equation}\label{eq:poisson-precond}
    \mathsf{B}=\mathsf{\Pi}\,(\Cens\circ\taper)\,\mathsf{\Pi}+\smooth^2\Id,\qquad
    \mathsf{C}=\mathsf{B}-\mathsf{B}\,(\mathsf{B}+\sig^2\Id)^{-1}\mathsf{B},\qquad
    \precond=\big(\mathsf{C}^{-1}+\mathsf{A}\T\obscov^{-1}\mathsf{A}\big)^{-1}.
\end{equation}
Here $\mathsf{B}$ forms the smoothed-prior covariance from the localised ensemble covariance after projecting out the spatial mean via $\mathsf{\Pi}$ (a mode where the learned diffusion model is unreliable), $\mathsf{C}$ conditions that covariance on the noisy state~$\noisy_i$, and~$\precond$ conditions further on the linear observations so that $\precond$ approximates the local posterior covariance directly.
With $\precond$ already matching the combined curvature of the prior and observations ($\curv\approx\precond^{-1}$), all directions share unit preconditioned curvature and the step size simplifies to $\dstep^2=4\stepfrac$ at every noise level.
In addition, we set the prior smoothing ratio to $\smoothratio=0.71$ with a lower floor $\smooth=\max(\smoothratio\sig,\,0.03)$ to avoid the diffusion model's low-noise inaccuracy, use four Heun steps plus one Euler step in the \pfode{}, and switch off the kick safeguard.

\subsection{Turbulence: Rayleigh--B\'enard convection}\label{sec:setup-rbc}

\paragraph{Physical system and data.}
The first high-dimensional application assimilates sparse temperature measurements of two-dimensional Rayleigh--B\'enard convection generated by direct numerical simulation of the Boussinesq equations in Dedalus~\cite{burns2020dedalus} at Rayleigh number $10^7$ and Prandtl number $1$.
Layer height, free-fall time and wall temperature difference serve as units on a horizontally periodic domain of width $4$ (lower wall temperature $1$, upper wall $0$, no-slip velocity at both walls), resolved by 512 Fourier modes horizontally and 128 Chebyshev polynomials vertically.
Each simulation starts from pure conduction plus a $10^{-3}$ random perturbation and runs for 50 free-fall times, storing snapshots every $0.25$ free-fall times.
Discarding the first 80 of~200 frames as transient leaves 120 retained frames indexed 0 to 119.
Across 1,048 independent simulations (838 training, 105 development and 105 test), the temperature field is interpolated onto a uniform vertical grid, $2\times2$ block-averaged to $256\times64$ points, and standardised using the mean and standard deviation of the retained frames on the solver grid.
Each physical window spans 20 consecutive frames, with test cases taken from the final window (retained frames 100 to 119).

\paragraph{Representation and diffusion prior.}
To reduce each $256\times64$ temperature frame to a manageable state, a two-dimensional convolutional autoencoder with 1.93 million parameters compresses every frame by $16\times$ to a single channel on a $64\times16$ latent grid.
Its encoder halves spatial resolution twice via strided convolutions with two residual blocks per resolution (64 and~128 channels), and its decoder mirrors this structure with nearest-neighbour upsampling followed by convolution.
All convolutions use periodic horizontal padding and zero vertical padding, and both encoder and decoder receive vertical height as an extra coordinate channel to account for wall inhomogeneity.
Trained on all 100,560 retained training frames with horizontal shift and reflection augmentation (squared error loss,~20,000~AdamW steps, batch size 64, cosine learning rate $10^{-3}$ to $5\times10^{-5}$, weight decay $10^{-4}$), the autoencoder achieves a test-window root-mean-square reconstruction error of $0.0016$ (1.2\% of temperature standard deviation).
Standardising the encoded frames yields the latent state $\state$ of dimension $\dimx=20\times64\times16=20{,}480$.
On this latent window, the diffusion prior is a 44.8-million-parameter diffusion transformer~\cite{Peebles2023-dit} (256 patches of $2\times2$ points per frame, 12 blocks, width 384, 6 heads, spatiotemporal attention and periodic horizontal position encoding) trained to predict noise on the~\mbox{1,000-level} linear variance-preserving schedule~\cite{Ho2020-ddpm-neurips}.
Training used 17,598 augmented windows (starting at retained frames 80 to 100 of the 838 training simulations) for 42,000 AdamW steps (batch size 32, weight decay~$10^{-4}$, \mbox{1,000-step} warm-up to~\mbox{$2\times10^{-4}$} then cosine decay to $5.8\times10^{-5}$, EMA decay $0.999$).

\paragraph{Observations and evaluation.}
In every observed frame, temperature is measured on a regular grid of 256 sites (every eighth grid point in both directions) with independent Gaussian noise of standard deviation $0.1$ in temperature units.
We define three tasks differing in which frames are observed and which unobserved forecast lead times are scored: task~1 observes frames 0 to~3 (1,024~observations) and scores frames 5 to 11, task~2 observes frame~0 alone (256~observations) and scores frames 2 to 8, and task~3 observes frames 0, 4, 8, 12 and~16 (1,280~observations) and scores frames 18 and 19.
Each scored band begins two frames after the last observation to focus evaluation on forecast skill rather than near-instantaneous interpolation, stopping after seven frames on tasks~1 and~2 before turbulent decorrelation dominates.
Evaluation covers 16 held-out test simulations across all three tasks (48 test cases in total).

\paragraph{System-specific sampler settings.}
On Turbulence, GenIPS uses the algorithm of Supplementary Notes~\ref{sec:warmup} and \ref{sec:ips} without modification.
Both leading eigenvalues, $\eigmax$ and the largest preconditioned curvature~$\lambda_{\max}(\precond\curv)$ in equation~\eqref{eq:step}, are estimated by power iteration using~30~matrix-vector products each, and Gaspari--Cohn localisation is applied on the latent grid with half-widths of 16 latent points in each spatial direction (64 points on the physical temperature grid) and 4 frames in time.

\subsection{Weather: global ERA5 reanalysis}\label{sec:setup-era5}

\paragraph{Physical system and data.}
The second application assimilates global atmospheric observations from the ERA5 reanalysis~\cite{Hersbach2020-era5} as distributed in WeatherBench~2~\cite{Rasp2024-weatherbench2} at $2.8125^\circ$ resolution ($64\times128$ latitude-longitude grid) and 6~h intervals.
Each frame holds 69 channels: five atmospheric variables (geopotential, temperature, zonal and meridional wind, and specific humidity) on 13 pressure levels from 50 to 1,000~hPa, together with four surface variables (2~m temperature,~10~m zonal and meridional wind, and mean sea-level pressure).
Every channel is standardised by its mean and standard deviation over the training years 1979 to 2018, and each physical window spans 32 consecutive frames (186~h).

\paragraph{Representation and diffusion prior.}
Because each 32-frame weather window has~\mbox{$1.81\times10^7$} entries, a two-dimensional convolutional autoencoder with 7.17 million parameters compresses each 69-channel frame by $34.5\times$ to~32 latent channels on a $16\times32$ grid, yielding a latent state~$\state$ of dimension $\dimx=524{,}288$ ($32\times32\times16\times32$).
Its convolutions are periodic in longitude, and it was trained for 20,000 AdamW steps (batch size 64, learning rate~$10^{-3}$) to minimise cosine-latitude area-weighted squared reconstruction error in normalised units.
The diffusion prior is a~\mbox{22.8-million-parameter} diffusion transformer acting on the full latent window ($2\times2$ patches per frame, 8~blocks, width~384, 6~heads, spatiotemporal attention) trained to predict noise on the \mbox{1,000-level} linear variance-preserving schedule~\cite{Ho2020-ddpm-neurips}.
Training spanned 1979 to 2018 for 80,000 AdamW steps (batch size 16, cosine learning rate $10^{-4}$, EMA decay $0.999$).

\paragraph{Observations and evaluation.}
Observations consist of full 69-channel atmospheric columns at 82 randomly selected grid points across the eight frames 0, 4, \dots, 28, giving 45,264 scalar observations per window ($82\times8\times69$).
Measurement noise is independent and Gaussian with standard deviation $0.1$ in normalised units.
To prevent the imperfect decoder from biasing assimilation, the diagonal observation-error covariance $\obscov$ adds each channel's normalised autoencoder squared reconstruction error to this measurement variance.
Evaluation covers the 12 windows starting at 00:00 Coordinated Universal Time (UTC) on the first day of each month of 2019, a year excluded from model training.

\paragraph{System-specific sampler settings.}
On Weather, the warm-up damping factor~$\kstep$ is chosen jointly across the ensemble at each noise level as the first candidate in $\{1,\,1/2,\,1/4\}$ that lowers the ensemble-mean data misfit (or $0$ if none does).
In the interacting Langevin chain, the largest preconditioned curvature~$\lambda_{\max}(\precond\curv)$ in equation~\eqref{eq:step} is estimated by power iteration using eight matrix-vector products with~$\precond\curv$, and the localisation taper uses a horizontal half-width of 2,500~km (straight-line distance between grid points) and a temporal half-width of 4 frames shared across all latent channels.
The safeguard is switched on, and every kick remained below its threshold in the logged diagnostic run.

\subsection{Groundwater: continental US water-table depth}\label{sec:setup-conus}

\paragraph{Physical system and data.}
The third application assimilates synthetic well measurements of continental US water-table depth from the ParFlow--Community Land Model (ParFlow-CLM) simulation~\cite{ONeill2021-parflow-conus} accessed through HydroData~\cite{Defnet2024-hf-hydrodata}.
The dataset comprises 147 continental maps at 1~km spatial resolution spaced 10 days apart from October 2002 to September 2006.
Each physical window covers a $64\times64$ cell tile ($64\times64$~km) over 16 frames (150 days), with depths shifted by $0.01$~m, log-transformed and standardised.

\paragraph{Representation and diffusion prior.}
A two-dimensional convolutional autoencoder (7.13 million parameters) compresses each $64\times64$ frame to 8 latent channels on a $16\times16$ grid ($2\times$ compression), giving a latent state $\state$ of dimension $\dimx=16\times8\times16\times16=32{,}768$.
Because encoding raw depth frames alone leaves static spatial errors that persist throughout a 16-frame window, both encoder and decoder also receive the cell-wise training mean and standard deviation of transformed depth, and the decoder predicts the training mean plus a learned anomaly.
The autoencoder was trained on random crops of the 97 training maps (defined below) for~130,000 AdamW steps (batch size~128, 500-step warm-up to $10^{-3}$ then cosine decay to $10^{-4}$, weight decay $10^{-4}$).
On the encoded windows, the diffusion prior is a 64.2-million-parameter diffusion transformer ($2\times2$ patches per frame, 12~blocks, width~512,~8~heads, spatiotemporal attention) trained on the 1,000-level linear variance-preserving schedule~\cite{Ho2020-ddpm-neurips}.
To let the prior capture static hydrogeological structure at each site, its transformer blocks also receive a cropped~\mbox{64-channel} learned map of the continental domain at 8~km resolution.
Prior training ran for~141,000 AdamW steps (batch size~32, cosine learning rate~$10^{-4}$, weight decay~$10^{-4}$, EMA decay~$0.999$).

\paragraph{Observations and evaluation.}
In an identical-twin experiment, each tile contains 32 synthetic wells placed at random cells whose training mean depth is below 50~m.
Each well reports water-table depth across the first eight frames with independent Gaussian noise of standard deviation $0.05$~m (256 observations in total), leaving the second eight frames as a forecast.
The observation operator $\obsop$ decodes the latent window, inverts the log-standardisation and extracts the well locations.
Because autoencoder reconstruction error at a given well is strongly correlated across the eight observed frames, treating frames as independent in the observation-error covariance~$\obscov$ would overcount information about the well's mean depth.
Therefore, we transform each well's eight observations into the orthonormal discrete cosine transform basis (whose first component is proportional to the temporal mean), in which the covariance~$\obscov$ is diagonal with variance $(0.05~\mathrm{m})^2+\delta_g^2$ for component~$g$.
Here the first term preserves the observation noise under the orthonormal transform, while $\delta_g^2$ is the reconstruction-error variance measured on development tiles and tabulated by mean cell depth.

Training and evaluation are separated in time: two 16-frame windows starting on 16 October~2003 and~13~April~2004 are held out for evaluation, while both networks are trained on the 97 maps at least 90 days away from either window across the full continental domain.
Evaluation covers 37 spatially separated test tiles across both held-out windows (6 in the arid western third and 31 in the humid eastern two thirds), giving 74 test cases scored across all~16 frames on cells whose training mean depth is below 5~m.

\paragraph{System-specific sampler settings.}
On Groundwater, the warm-up damping factor $\kstep$ is selected per particle by the halving search of Supplementary Note~\ref{sec:warmup} with at most four halvings.
In the preconditioner, the ensemble covariance enters globally without localisation (with the localisation taper~$\taper$ set to all ones, so the normalisation factor~$\eigmax$ is its leading eigenvalue), and the largest preconditioned curvature~$\lambda_{\max}(\precond\curv)$ in equation~\eqref{eq:step} is estimated by power iteration using six matrix-vector products with~$\precond\curv$.
Among the competing samplers, MMPS uses GMRES on Groundwater for numerical stability.

\section{Ablation studies}\label{sec:ablations}
GenIPS combines two sequential assimilation steps, Kalman warm-up and interacting particle sampling, and relies on two core design choices inside Step~2, ensemble preconditioning and prior smoothing.
Below, we first isolate the complementary roles of the two steps across all five physical systems, and then examine ensemble preconditioning and prior smoothing within the Langevin chain.

\subsection{Warm-up and interacting particle sampling}\label{sec:ablation-parts}
We compare full GenIPS against two reduced variants: omitting the Kalman warm-up so that interacting particle sampling starts directly from each denoised forecast particle, and running the warm-up alone without Langevin updates~(\mbox{$\nsteps=0$}).
To compare overall ensemble accuracy across systems on a common scale, we divide each reduced variant's $\crps$ by that of full GenIPS, so values above~$1.0$ indicate that the removed step lowers $\crps$ (Supplementary Fig.~\ref{fig:ablation-parts}).
Two ablation runs have no matched counterpart and appear as three blank rows in Supplementary Fig.~\ref{fig:ablation-parts}: Weather has no matched without-warm-up run (panel~\textbf{a}), and Groundwater has no warm-up-alone run (panels~\textbf{b} and~\textbf{c}).

\begin{figure}[htbp]
\centering
\includegraphics[width=156.8mm]{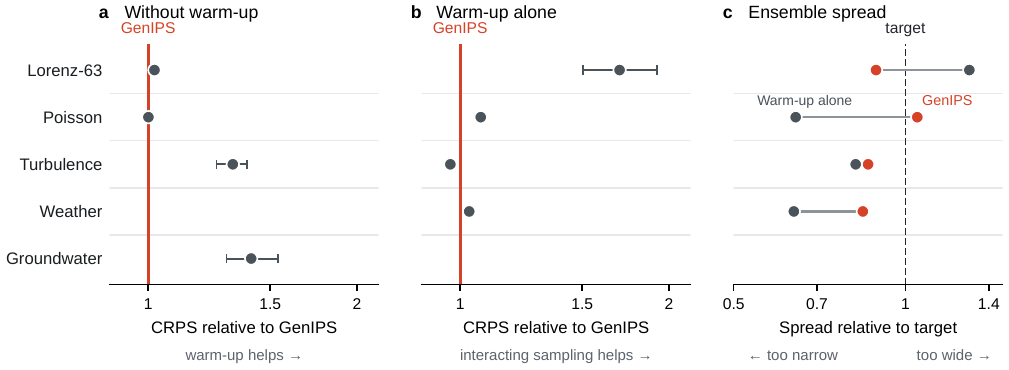}
\caption{\textbf{Component ablations of warm-up and interacting particle sampling across all five physical systems.}
Each reduced variant omits either Step~1 or Step~2 from full GenIPS, with variants and reference lines labelled directly on the panels.
\textbf{a},~$\crps$ without warm-up relative to full GenIPS, where values above~$1.0$ favour warm-up.
\textbf{b},~$\crps$ for warm-up alone relative to full GenIPS, where values above~$1.0$ favour interacting particle sampling.
\textbf{c},~Ensemble spread relative to the calibrated target of~$1.0$, measured by $\ssr$ or by ensemble-to-reference spread ratio on Poisson.
Error bars show bootstrap confidence intervals (95\% on Lorenz-63 and Turbulence, 90\% on Poisson, Weather and Groundwater) where wider than a marker, and blank rows mark the two unmatched ablation runs noted in the text.}
\label{fig:ablation-parts}
\end{figure}

The warm-up delivers its largest accuracy gains on high-dimensional physical fields, where sparse observations must constrain tens of thousands of state degrees of freedom (Supplementary Fig.~\ref{fig:ablation-parts}a).
On the two lower-dimensional benchmarks, Lorenz-63 and Poisson, removing the warm-up leaves $\crps$ virtually unchanged because the short Langevin chain can bridge the gap between prior forecasts and observations on its own (on Poisson, the without-warm-up run also omits localisation).
On the high-dimensional latent fields, by contrast, removing the warm-up degrades $\crps$ substantially: the Kalman warm-up cuts $\crps$ by 25\% on Turbulence (8 test simulations, and the gain persists without localisation) and by 29\% on Groundwater (96 held-out development cases on separate tiles).
These gains confirm that the warm-up supplies an informed starting point that a short Langevin chain alone cannot reach in high dimensions.

Interacting particle sampling plays the complementary role, reducing remaining state error on the benchmarks and correcting ensemble spread miscalibration across every evaluated system (Supplementary Fig.~\ref{fig:ablation-parts}b,c).
On Lorenz-63, warm-up alone leaves both high error and an overly wide ensemble.
Adding interacting particle sampling cuts $\crps$ by 41\% and contracts spread towards the calibrated target of~$1.0$.
On Poisson with the learned diffusion prior, warm-up alone leaves a larger mean error and severe under-dispersion.
Adding interacting particle sampling lowers both $\crps$ and SWD (by 33\%) while expanding spread and 90\% coverage close to target.
On Weather and Turbulence, where warm-up alone already gives an accurate ensemble mean, interacting particle sampling consistently widens the under-dispersed warm-up ensemble towards target without post-hoc spread inflation, lowering raw $\crps$ on Weather while leaving mean RMSE unchanged (Turbulence warm-up-alone runs use six development cases, where full GenIPS has 3\% higher raw $\crps$ than warm-up alone due to the localisation taper).
One diagnostic caveat on Poisson points directly to the next section: when the learned-prior smoothing ratio $\smoothratio=0.71$ is applied under the exact analytic prior across 16 test cases, warm-up alone achieves lower $\crps$ than full GenIPS because~\mbox{$\smoothratio=0.71$} over-smooths the exact prior score.

\subsection{Ensemble preconditioning and prior smoothing}\label{sec:ablation-precond}
Within Step~2, two choices govern how effectively a short Langevin chain explores the target posterior: preconditioning the dynamics with the localised ensemble covariance $\precond$, and evaluating the prior score at the smoothed scale $\smooth=\smoothratio\sig$.

\paragraph{Ensemble preconditioning.}
To test how ensemble preconditioning improves sampling on high-dimensional fields, we replace the localised ensemble preconditioner $\precond$ on Weather with an isotropic preconditioner ($\precond=\Id$) under the same warm-up, chain length ($\nsteps=8$) and step-size rule of equation~\eqref{eq:step} (Supplementary Table~\ref{tab:ablation-precond}).
Across both the 12 real ERA5 test cases and 8 synthetic test fields drawn directly from the learned diffusion prior, removing ensemble preconditioning degrades fair $\crps$ slightly and narrows ensemble spread substantially.
Equivalently, ensemble preconditioning widens spread by nearly 20\% towards calibration on both sets.
This wider spread stems directly from how the preconditioner~$\precond$ interacts with the stability-limited step size of equation~\eqref{eq:step}: on logged Weather dates, replacing the isotropic preconditioner with the localised ensemble preconditioner lowers the largest preconditioned curvature~$\lambda_{\max}(\precond\curv)$ roughly twentyfold, expanding the stable squared step size~$\dstep^2$ nearly twentyfold so particles move over four times further per iteration along uncertain directions without violating stability or adding iterations.
An earlier four-date Weather check without warm-up further confirms that spatial localisation is essential for this gain, as unlocalised global ensemble covariance performs no better than the isotropic preconditioner relative to a fixed DAPS reference.

\begin{table}[htbp]
\centering
\caption{\textbf{Effect of ensemble preconditioning on Weather and Poisson.}
Comparison of an isotropic preconditioner against GenIPS's ensemble preconditioner: on Weather, the isotropic baseline sets $\precond=\Id$, and on Poisson (12 development cases, exact prior, without warm-up or localisation), it replaces the ensemble covariance in equation~\eqref{eq:poisson-precond} with an isotropic prior covariance.
Synthetic prior fields are ground-truth trajectories drawn directly from the learned diffusion prior so that there is no prior mismatch.
All error ratios divide isotropic by ensemble so that values above~$1.0$ favour ensemble preconditioning, and $\ssr$ shows isotropic followed by ensemble.}
\label{tab:ablation-precond}
\small
\setlength{\tabcolsep}{6pt}
\begin{tabular}{@{}lcccc@{}}
\toprule
\multicolumn{5}{@{}l}{\textit{Weather (learned diffusion prior)}} \\
\addlinespace[2pt]
Metric & \multicolumn{2}{c}{Real ERA5 (12 cases)} & \multicolumn{2}{c}{Synthetic prior fields (8 cases)} \\
\cmidrule(lr){2-3}\cmidrule(lr){4-5}
Fair $\crps$ ratio & \multicolumn{2}{c}{$1.01$} & \multicolumn{2}{c}{$1.01$} \\
$\ssr$ & \multicolumn{2}{c}{$0.71 \rightarrow 0.84$} & \multicolumn{2}{c}{$0.84 \rightarrow 1.01$} \\
\midrule
\multicolumn{5}{@{}l}{\textit{Poisson (exact prior)}} \\
\addlinespace[2pt]
Metric & $\smoothratio=1.00$ & $\smoothratio=0.71$ & $\smoothratio=0.50$ & $\smoothratio=0.25$ \\
\cmidrule(lr){2-5}
SWD ratio & $0.99$ & $1.13$ & $1.74$ & $2.14$ \\
\bottomrule
\end{tabular}
\end{table}

On Poisson, replacing the ensemble covariance inside the observation-conditioned preconditioner of equation~\eqref{eq:poisson-precond} with an isotropic prior covariance reveals a complementary trend under the exact prior (Supplementary Table~\ref{tab:ablation-precond}).
As prior smoothing weakens, ensemble preconditioning becomes progressively more beneficial, cutting SWD by more than half when the target is sharp.

\begin{figure}[htbp]
\centering
\includegraphics[width=153.6mm]{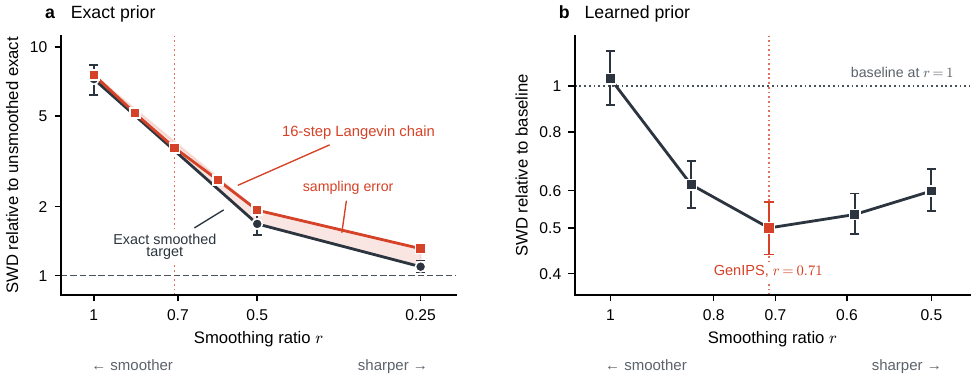}
\caption{\textbf{Trade-off between target error and sampling error across prior smoothing ratios~$\smoothratio$ on Poisson.}
Ensemble-preconditioned Langevin chain without warm-up or localisation on 12 development cases with 25 noise levels, with the vertical dotted line marking GenIPS's chosen ratio $\smoothratio=0.71$.
\textbf{a},~Exact prior: SWD relative to unsmoothed exact draws for exact smoothed draws as circles and the 16-step Langevin chain as squares, with the shaded band highlighting sampling error.
\textbf{b},~Learned diffusion prior: SWD to the exact posterior relative to an unconditioned baseline chain at $\smoothratio=1.0$, highlighting GenIPS's chosen ratio $\smoothratio=0.71$.
Error bars show 90\% bootstrap intervals where wider than a marker.}
\label{fig:ablation-smoothing}
\end{figure}

\paragraph{Prior smoothing.}
To trace the trade-off between target error and sampling error controlled by the prior smoothing ratio~$\smoothratio=\smooth/\sig$, we sweep~$\smoothratio$ across the same 12 Poisson development cases (Supplementary Fig.~\ref{fig:ablation-smoothing}).
Under the exact prior, exact draws from the smoothed target isolate target error alone and approach the unsmoothed posterior monotonically as smoothing weakens (Supplementary Fig.~\ref{fig:ablation-smoothing}a).
The 16-step Langevin chain tracks this decline down to~$\smoothratio=0.25$, yet the shaded sampling-error gap between the chain and exact smoothed draws widens steadily as~$\smoothratio$ decreases.
Because the step size stays fixed on Poisson while a smaller smoothing scale~$\smooth$ shrinks the preconditioner~$\precond$ through the $\smooth^2\Id$ term in equation~\eqref{eq:poisson-precond}, a fixed 16-step chain covers less distance at small~$\smoothratio$, mixes less completely and becomes under-dispersed.

Under the learned diffusion prior, this trade-off turns over earlier (Supplementary Fig.~\ref{fig:ablation-smoothing}b).
Reducing the smoothing ratio~$\smoothratio$ below~$1.0$ improves steadily over an unconditioned baseline chain and reaches its minimum at~$\smoothratio=0.71$, cutting SWD in half while keeping both ensemble spread and 90\% coverage close to target.
Lowering~$\smoothratio$ further reverses this gain and narrows coverage as sampling and learned-score errors grow, motivating our choice of~$\smoothratio=0.71$ with the lower floor~$\smooth\ge 0.03$.

\section{Extended results}\label{sec:extended-results}
Full quantitative results behind Figs.~2 and~3d and Table~1 of the main text are compiled below alongside system-specific evaluations of GenIPS, MMPS, DAPS and Blade.
We first summarise performance across all five physical systems and assess the statistical reliability of the main-text ratios (Supplementary Note~\ref{sec:ext-all}), before examining each system in turn with additional diagnostics, task and regional breakdowns, and extra test cases beyond the main text (Supplementary Note~\ref{sec:ext-single}).
Together, these evaluations support the main-text findings while marking GenIPS's boundaries: MMPS achieves slightly lower $\crps$ on Turbulence and leads in several specific Weather regimes, Blade achieves lower $\crps$ on the western Groundwater tiles, and GenIPS over-disperses the finest spatial scales of the Poisson source field.

\subsection{Results across physical systems}\label{sec:ext-all}
\label{sec:ext-metrics}
Exact values for all five evaluation metrics across all four samplers and five physical systems back Fig.~2 and Table~1 of the main text (Supplementary Table~\ref{tab:full-metrics}).
Each metric follows the definition and aggregation protocol of Supplementary Note~\ref{sec:metrics}.
On Turbulence, the $\crps$ spoke of Fig.~2 plots paired per-simulation ratios rather than ratios of arithmetic means.
Although other variational-type samplers exist in the literature, such as diffusion posterior sampling and score-based data assimilation, our evaluation focuses on MMPS and DAPS as representative variational-type comparators alongside the ensemble-type sampler Blade.

\begin{table}[htbp]
\centering
\caption{\textbf{Full quantitative metrics behind Fig.~2 and Table~1 of the main text.}
Metrics follow Supplementary Note~\ref{sec:metrics}, with lower values better for mean RMSE, fair $\crps$ and SWD, values closer to~$1.0$ better for $\ssr$, and 90\% coverage in per cent compared against each system's finite-ensemble target~$c^*$ listed in the adjacent Target column (Supplementary Table~\ref{tab:cov-targets}).
Dashes mark systems without a reference posterior, and small errors on Poisson and Turbulence retain three decimal places so samplers remain distinguishable.
$^{\mathrm{a}}$Evaluated over~64 trajectories (two seeds), with fair $\crps$ as the paired ratio to GenIPS ($1.00$) and SWD over the~60 validated trajectories.
$^{\mathrm{b}}$Mean RMSE is relative $L_2$ error to the exact posterior mean, fair $\crps$ is posterior-expected, and $\ssr$ is the ratio to exact reference spread.
$^{\mathrm{c}}$Mean RMSE and fair $\crps$ are geometric-mean ratios to MMPS ($1.00$) across the nine headline channels.}
\label{tab:full-metrics}
\small
\setlength{\tabcolsep}{4.5pt}
\begin{tabular}{@{}llcccccc@{}}
\toprule
 & & & & & \multicolumn{2}{c}{90\% cov.\ (\%)} & \\
\cmidrule(lr){6-7}
Physical system & Sampler & Mean RMSE & Fair $\crps$ & $\ssr$ & Value & Target~$c^*$ & SWD \\
\midrule
Lorenz-63$^{\mathrm{a}}$ & GenIPS & $2.71$ & $1.00$ & $0.89$ & $77.2$ & $83.5$ & $0.30$ \\
 & MMPS & $6.00$ & $2.44$ & $1.21$ & $90.4$ & & $4.45$ \\
 & DAPS & $5.40$ & $2.07$ & $1.15$ & $84.5$ & & $3.56$ \\
 & Blade & $2.92$ & $1.18$ & $0.72$ & $56.1$ & & $0.83$ \\
\midrule
Poisson$^{\mathrm{b}}$ & GenIPS & $0.073$ & $0.067$ & $1.05$ & $89.4$ & $88.2$ & $0.67$ \\
 & MMPS & $0.053$ & $0.067$ & $0.77$ & $77.5$ & & $0.57$ \\
 & DAPS & $0.116$ & $0.070$ & $1.08$ & $89.4$ & & $1.02$ \\
 & Blade & $0.116$ & $0.072$ & $0.90$ & $74.5$ & & $1.22$ \\
\midrule
Turbulence & GenIPS & $0.033$ & $0.016$ & $0.98$ & $84.7$ & $87.3$ & -- \\
 & MMPS & $0.033$ & $0.016$ & $1.07$ & $86.2$ & & -- \\
 & DAPS & $0.056$ & $0.028$ & $1.22$ & $93.2$ & & -- \\
 & Blade & $0.038$ & $0.019$ & $1.36$ & $93.6$ & & -- \\
\midrule
Weather$^{\mathrm{c}}$ & GenIPS & $0.97$ & $0.96$ & $0.84$ & $76.7$ & $85.0$ & -- \\
 & MMPS & $1.00$ & $1.00$ & $0.75$ & $73.3$ & & -- \\
 & DAPS & $1.34$ & $1.33$ & $0.79$ & $75.9$ & & -- \\
 & Blade & $1.85$ & $1.96$ & $0.91$ & $69.2$ & & -- \\
\midrule
Groundwater & GenIPS & $0.41$ & $0.15$ & $0.78$ & $75.2$ & $80.7$ & -- \\
 & MMPS & $0.41$ & $0.15$ & $0.81$ & $70.3$ & & -- \\
 & DAPS & $0.67$ & $0.32$ & $0.44$ & $43.5$ & & -- \\
 & Blade & $0.40$ & $0.16$ & $0.88$ & $63.4$ & & -- \\
\bottomrule
\end{tabular}
\end{table}

Overall, GenIPS outperforms DAPS on 20 of the 22 radar spokes in Fig.~2 of the main text and outperforms Blade on 19.
Against MMPS, GenIPS achieves lower or matched fair $\crps$ on four of the five systems: it leads decisively on Lorenz-63 and by 4\% on Weather, matches MMPS on Poisson and Groundwater, and trails by 4\% on Turbulence.
In uncertainty quantification, GenIPS sits nearer to the calibrated targets than MMPS on 8 of the 10 readings across $\ssr$ and 90\% coverage, including a 5 percentage-point advantage in 90\% coverage on Groundwater where their $\ssr$ values are close.

\paragraph{Statistical reliability of the main-text ratios.}\label{sec:ext-ratios}
To confirm that the comparator-to-GenIPS ratios in Table~1 and Fig.~3d of the main text hold reliably across test cases, we compute percentile bootstrap confidence intervals over 10,000 to 20,000 resamples (95\% for Lorenz-63 $\crps$ and Turbulence DAPS $\crps$, and 90\% for all remaining ratios).
In fair $\crps$, every interval lies strictly above~$1.0$ in favour of GenIPS against DAPS across all five systems and against Blade on four systems, with Blade's lower bound on Groundwater bordering~$1.0$.
Against MMPS, the fair $\crps$ intervals favour GenIPS on Lorenz-63 and Weather, cross~$1.0$ on Poisson and Groundwater, and favour MMPS on Turbulence.
In SWD (Fig.~3d of the main text), every~90\% interval favours GenIPS on Lorenz-63.
On Poisson, MMPS lies below~$1.0$ while Blade and DAPS remain well above~$1.0$, with DAPS's narrow interval omitted from Fig.~3d spanning~$1.42$ to~$1.61$.
Across Lorenz-63, Poisson, Turbulence and Weather, we also verified that enlarging Blade's ensemble up to 100 to 512 particles does not close its accuracy gap to GenIPS.

\subsection{Results by physical system}\label{sec:ext-single}

\subsubsection{Lorenz-63: interval coverage and dynamical consistency}\label{sec:ext-l63}
Beyond the error and spread metrics of Supplementary Table~\ref{tab:full-metrics}, we evaluate two diagnostic checks across the 64 Lorenz-63 test trajectories: central 50\% interval coverage beside 90\% coverage, and the median ordinary differential equation (ODE) dynamical residual of decoded trajectories (Supplementary Table~\ref{tab:l63-diag}).

\begin{table}[htbp]
\centering
\caption{\textbf{Lorenz-63: interval coverage and dynamical consistency.}
Central 50\% and 90\% interval coverage across all 64 test trajectories (finite-ensemble targets $46.2\%$ and $83.5\%$ for $\nens=25$) and median ODE dynamical residual of decoded trajectories across all runs (two seeds per trajectory).}
\label{tab:l63-diag}
\small
\setlength{\tabcolsep}{5pt}
\begin{tabular}{@{}lccc@{}}
\toprule
Sampler & 50\% cov.\ (\%) & 90\% cov.\ (\%) & ODE residual \\
\midrule
GenIPS & $42.8$ & $77.2$ & $0.018$ \\
MMPS & $55.9$ & $90.4$ & $0.019$ \\
DAPS & $49.7$ & $84.5$ & $0.196$ \\
Blade & $25.4$ & $56.1$ & $0.018$ \\
\bottomrule
\end{tabular}
\end{table}

GenIPS, MMPS and Blade all keep decoded trajectories close to the Lorenz-63 dynamics, whereas DAPS exhibits an 11-fold larger ODE residual (Supplementary Table~\ref{tab:l63-diag}).
This large residual confirms that DAPS's isotropic Langevin updates pull particles off the physical attractor even when marginal coverage looks close to target.
Across both interval levels, MMPS over-covers because trajectories scatter onto the opposite attractor wing (Fig.~3a,b of the main text), while Blade severely under-covers, leaving GenIPS closest to calibrated coverage among the dynamically consistent samplers alongside the lowest $\crps$ and SWD.

\subsubsection{Poisson: spatial-scale spread and interval coverage}\label{sec:ext-poisson-scales}
\begin{figure}[htbp]
\centering
\includegraphics[width=108.8mm]{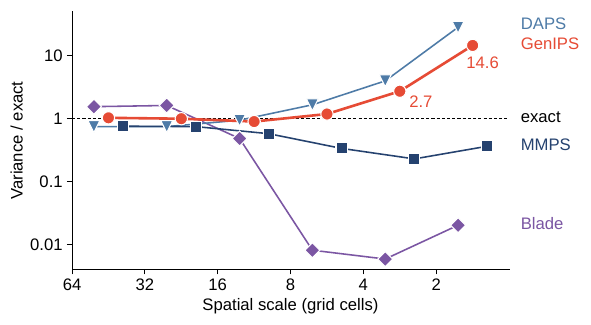}
\caption{\textbf{Scale-resolved posterior variance on Poisson.}
Ratio of ensemble variance to exact posterior variance across six radial DCT spatial-scale bands (in grid cells of the $64\times 64$ domain) over all 64 test cases ($\nens=100$).
The dashed line at~$1.0$ marks the exact posterior, and markers are offset horizontally within each band for visibility.}
\label{fig:poisson-scales}
\end{figure}

Because the pixelwise spread ratios in Table~1 of the main text average across spatial features of very different scale, we decompose each $64\times 64$ source field into six radial wavenumber bands of the two-dimensional discrete cosine transform (DCT).
Here spatial scale is defined as $64/\lvert\mathbf{k}\rvert$ grid cells for radial DCT wavenumber~$\lvert\mathbf{k}\rvert$, spanning domain-wide structures of~64 grid cells down to fine-scale fluctuations below~2 grid cells.
For each band, we compute the ratio of ensemble variance to exact posterior variance averaged over all 64 test cases (Supplementary Fig.~\ref{fig:poisson-scales}).
Because all four samplers use the shared learned diffusion prior while the reference comes from the analytic Gaussian-mixture prior, every curve reflects both sampler error and learned-prior approximation error, whereas independent exact draws sit at~$1.0$ across all six bands.

GenIPS tracks the exact posterior variance within 18\% across all scales of~4 grid cells and larger, overshooting only in the two finest bands where prior smoothing injects small-scale variance (Supplementary Fig.~\ref{fig:poisson-scales}).
However, MMPS under-disperses across every band, explaining its narrow pixel spread and low coverage despite an accurate ensemble mean.
DAPS under-disperses coarse structures while amplifying the finest band nearly thirtyfold, and Blade inflates coarse scales while collapsing below~8 grid cells.
Case by case, GenIPS stays nearer to the exact variance than 100-level MMPS on most of the 64 test fields (46 to 58 cases) across all five bands of~2 grid cells and larger, with MMPS nearer only in the finest band below~2 grid cells.

Moving from scale-resolved spread to joint spatial scores, we compare comparator-to-GenIPS ratios for posterior-expected $\crps$, variogram score, SWD and variance-inflated $\crps$, alongside MMPS matched to GenIPS's 25 noise levels (Supplementary Table~\ref{tab:poisson-extra}).
Comparison with~100 exact draws from the analytic posterior shows that a substantial portion of the remaining error stems from the shared learned diffusion prior.
Against DAPS and Blade, GenIPS leads across every raw and inflated metric in Supplementary Table~\ref{tab:poisson-extra} and on nearly every individual test case (56 to 63 of 64).
Against 100-level MMPS, GenIPS matches raw $\crps$, variogram score and posterior-expected energy score, edges ahead of 25-level MMPS in raw $\crps$, and surpasses 100-level MMPS in SWD once both samplers are variance-inflated.
Scoring against the single true field rather than exact draws leaves this accuracy ranking unchanged, even though single-truth scoring favours narrower ensembles such as MMPS.

\begin{table}[htbp]
\centering
\caption{\textbf{Poisson: multivariate and inflation-equalised ratios to GenIPS.}
Paired comparator-to-GenIPS ratios across all 64 test cases (values above~$1.0$ favour GenIPS).
Both $\crps$ and variogram scores are posterior-expected against 1,000 exact draws, and inflated $\crps$ scales each ensemble about its mean by a development-fitted factor.
Every DAPS and Blade ratio excludes~$1.0$ at the 90\% bootstrap level.
Cell shading follows Table~1 of the main text, \mbox{centred at~$1.0$: \swatch{98A3AF}\,$0.5$, \swatchbox{FFFEFE}\,$1.0$, \swatch{F6CFB0}\,$1.5$, \swatch{EFA973}\,$2.0$.}}
\label{tab:poisson-extra}
\small
\setlength{\tabcolsep}{5pt}
\renewcommand{\arraystretch}{1.35}
\begin{tabular}{@{}lcccc@{}}
\toprule
Comparator & Raw $\crps$ & Variogram & Raw SWD & Inflated $\crps$ \\
\midrule
MMPS (100 levels) & \cellcolor[HTML]{FFFEFE}$1.00$ & \cellcolor[HTML]{FEFEFF}$0.99$ & \cellcolor[HTML]{ECEFF2}$0.85$ & \cellcolor[HTML]{FEFEFF}$0.99$ \\
MMPS (25 levels) & \cellcolor[HTML]{FFFDFC}$1.02$ & \cellcolor[HTML]{FFFDFC}$1.02$ & \cellcolor[HTML]{F7F9FA}$0.94$ & \cellcolor[HTML]{FEFEFF}$0.99$ \\
DAPS & \cellcolor[HTML]{FEF9F5}$1.05$ & \cellcolor[HTML]{FDF3EB}$1.10$ & \cellcolor[HTML]{F6CEAD}$1.51$ & \cellcolor[HTML]{FEF9F5}$1.05$ \\
Blade & \cellcolor[HTML]{FDF5EE}$1.09$ & \cellcolor[HTML]{FDF3EB}$1.11$ & \cellcolor[HTML]{F2B98B}$1.81$ & \cellcolor[HTML]{FDF5EE}$1.09$ \\
\bottomrule
\end{tabular}
\end{table}

Beyond these spatial scores, we evaluate 50\% and 90\% interval coverage against exact posterior draws alongside the pooled $\ssr$ of equation~\eqref{eq:ssr} (Supplementary Table~\ref{tab:poisson-calib}).
On this pooled ratio, GenIPS is statistically indistinguishable from 100 exact posterior draws, and it sits closest to both coverage targets among the four samplers.
Paired bootstrap tests across the 64 cases confirm this calibration advantage over MMPS: GenIPS lies nearer to a pixel spread ratio of~$1.0$ on 51 of 64 cases and nearer to the 90\% coverage target on 55 of 64 cases, whereas MMPS and Blade substantially under-cover at both levels.
Against DAPS, spread and 90\% coverage do not separate at the~90\% level, while Blade's low pooled $\ssr$ reflects severe under-dispersion on the high-variance fields that dominate pooled sums.

\begin{table}[htbp]
\centering
\caption{\textbf{Poisson: interval coverage and pooled spread-skill ratio against exact posterior draws.}
Averages over all 64 test cases ($\nens=100$) and 1,000 exact draws per case.
The bottom row scores 100 exact draws identically to provide the finite-ensemble targets.}
\label{tab:poisson-calib}
\small
\setlength{\tabcolsep}{5pt}
\begin{tabular}{@{}lccc@{}}
\toprule
Sampler & 50\% cov.\ (\%) & 90\% cov.\ (\%) & Pooled $\ssr$ \\
\midrule
GenIPS & $51.7$ & $89.4$ & $1.00$ \\
MMPS (100 levels) & $39.0$ & $77.5$ & $0.73$ \\
DAPS & $54.6$ & $89.4$ & $0.89$ \\
Blade & $39.4$ & $74.5$ & $0.65$ \\
\midrule
100 exact draws & $49.0$ & $88.2$ & $1.00$ \\
\bottomrule
\end{tabular}
\end{table}

\subsubsection{Turbulence: performance across observation tasks}\label{sec:ext-rbc}
Breaking down the pooled Turbulence summary of Table~1 of the main text, we evaluate task-level lead-band $\crps$ ratios and $\ssr$ across the three tasks of Supplementary Note~\ref{sec:setup-rbc}: forecasting from four initial frames (task~1), forecasting from one initial frame (task~2) and sparse-frame assimilation (task~3, Supplementary Table~\ref{tab:rbc-summary}).
We also report the corresponding absolute errors and interval coverages (Supplementary Table~\ref{tab:rbc-tasks}), together with full-window $\crps$ across all~20 frames and multivariate energy and variogram scores on the 32 leading proper orthogonal decomposition (POD) modes of the scored forecast frames (Supplementary Table~\ref{tab:rbc-joint}).

\begin{table}[htbp]
\centering
\caption{\textbf{Turbulence: overall ensemble accuracy and spread calibration by observation task.}
Left: lead-band $\crps$ ratio divided by GenIPS (values above~$1.0$ favour GenIPS).
Right: lead-band $\ssr$ (target~$1.0$).
Cell shading follows the logarithmic scale of Table~1 of the main text, \mbox{centred at~$1.0$: \swatch{98A3AF}\,$0.5$, \swatchbox{FFFEFE}\,$1.0$, \swatch{F6CFB0}\,$1.5$, \swatch{EFA973}\,$2.0$.}}
\label{tab:rbc-summary}
\small
\setlength{\tabcolsep}{2.5pt}
\renewcommand{\arraystretch}{1.35}
\begin{tabular}{@{}l@{\hspace{6pt}} NNN @{\hspace{10pt}} N@{\hspace{6pt}}NNN@{}}
\toprule
 & \multicolumn{3}{c}{\textbf{Ensemble accuracy} ($\crps$ ratio)} & \multicolumn{4}{c}{\textbf{Spread calibration} ($\ssr$)} \\[-2pt]
 & \multicolumn{3}{c}{{\scriptsize\textcolor{black!65}{Above $1.0$: GenIPS better}}} & \multicolumn{4}{c}{{\scriptsize\textcolor{black!65}{Closer to~$1.0$: better}}} \\
\cmidrule(lr){2-4}\cmidrule(lr){5-8}
Task & MMPS & DAPS & Blade & \multicolumn{1}{c}{\textbf{GenIPS}} & MMPS & DAPS & Blade \\
\midrule
Task 1 (4 initial frames) & \cellcolor[HTML]{FAFBFC}$0.96$ & \cellcolor[HTML]{F6CEAD}$1.52$ & \cellcolor[HTML]{FCEFE4}$1.15$ & \cellcolor[HTML]{F6F7F9}$0.93$ & \cellcolor[HTML]{FDF7F2}$1.06$ & \cellcolor[HTML]{F9E1CD}$1.29$ & \cellcolor[HTML]{F9E3D0}$1.28$ \\
Task 2 (1 initial frame) & \cellcolor[HTML]{FEFEFF}$0.99$ & \cellcolor[HTML]{F2B98B}$1.83$ & \cellcolor[HTML]{F9E3D0}$1.28$ & \cellcolor[HTML]{FDF7F2}$1.07$ & \cellcolor[HTML]{FCF2E9}$1.12$ & \cellcolor[HTML]{FEFAF7}$1.05$ & \cellcolor[HTML]{F5C8A4}$1.60$ \\
Task 3 (5 sparse frames) & \cellcolor[HTML]{F6F7F9}$0.93$ & \cellcolor[HTML]{F7D5B9}$1.44$ & \cellcolor[HTML]{FDF5EE}$1.09$ & \cellcolor[HTML]{F7F9FA}$0.94$ & \cellcolor[HTML]{FEFAF7}$1.04$ & \cellcolor[HTML]{F9DFC9}$1.32$ & \cellcolor[HTML]{FBEBDD}$1.19$ \\
\bottomrule
\end{tabular}
\end{table}

\begin{table}[htbp]
\centering
\caption{\textbf{Turbulence: absolute errors and interval coverage by observation task.}
Test metrics on 16 simulations per task following Supplementary Note~\ref{sec:metrics}, with finite-ensemble targets of $48.5\%$ for 50\% coverage and $87.3\%$ for 90\% coverage.}
\label{tab:rbc-tasks}
\small
\setlength{\tabcolsep}{4.5pt}
\begin{tabular}{@{}llcccc@{}}
\toprule
Task & Sampler & Mean RMSE & Lead-band $\crps$ & 50\% cov.\ (\%) & 90\% cov.\ (\%) \\
\midrule
Task 1 (4 initial frames) & GenIPS & $0.032$ & $0.016$ & $43.4$ & $82.9$ \\
 & MMPS & $0.032$ & $0.015$ & $47.0$ & $85.4$ \\
 & DAPS & $0.051$ & $0.026$ & $64.5$ & $94.2$ \\
 & Blade & $0.036$ & $0.018$ & $53.7$ & $92.3$ \\
\midrule
Task 2 (1 initial frame) & GenIPS & $0.041$ & $0.020$ & $46.8$ & $86.7$ \\
 & MMPS & $0.042$ & $0.020$ & $48.8$ & $87.4$ \\
 & DAPS & $0.077$ & $0.038$ & $65.8$ & $89.6$ \\
 & Blade & $0.048$ & $0.026$ & $66.1$ & $97.5$ \\
\midrule
Task 3 (5 sparse frames) & GenIPS & $0.027$ & $0.013$ & $44.9$ & $84.4$ \\
 & MMPS & $0.025$ & $0.012$ & $47.3$ & $85.8$ \\
 & DAPS & $0.039$ & $0.020$ & $60.2$ & $95.9$ \\
 & Blade & $0.029$ & $0.014$ & $53.1$ & $90.9$ \\
\bottomrule
\end{tabular}
\end{table}

\begin{table}[htbp]
\centering
\caption{\textbf{Turbulence: full-window and POD-mode score ratios to GenIPS.}
Comparator-to-GenIPS ratios across the 16 test simulations (values above~$1.0$ favour GenIPS).
Energy and variogram scores act on the 32 leading POD modes of the scored forecast frames, and every 95\% bootstrap interval excludes~$1.0$ except MMPS lead-band RMSE, whose upper bound reaches $1.00$.
Cell shading follows Table~1 of the main text, \mbox{centred at~$1.0$: \swatch{98A3AF}\,$0.5$, \swatchbox{FFFEFE}\,$1.0$, \swatch{F6CFB0}\,$1.5$, \swatch{EFA973}\,$2.0$.}}
\label{tab:rbc-joint}
\small
\setlength{\tabcolsep}{5pt}
\renewcommand{\arraystretch}{1.35}
\begin{tabular}{@{}lcccc@{}}
\toprule
Comparator & Lead-band RMSE & Full-window $\crps$ & Energy (POD) & Variogram (POD) \\
\midrule
MMPS & \cellcolor[HTML]{FCFCFD}$0.97$ & \cellcolor[HTML]{FAFBFC}$0.96$ & \cellcolor[HTML]{F7F9FA}$0.94$ & \cellcolor[HTML]{F6F7F9}$0.93$ \\
Blade & \cellcolor[HTML]{FCF1E7}$1.13$ & \cellcolor[HTML]{FBECE0}$1.17$ & \cellcolor[HTML]{FAE6D4}$1.24$ & \cellcolor[HTML]{F8DDC6}$1.33$ \\
\bottomrule
\end{tabular}
\end{table}

Across all three tasks, GenIPS and MMPS stay closely matched and consistently achieve lower error than DAPS and Blade (Supplementary Tables~\ref{tab:rbc-summary} and~\ref{tab:rbc-tasks}).
GenIPS trails MMPS modestly on tasks~1 and~3 and in the joint POD scores (Supplementary Table~\ref{tab:rbc-joint}), while staying statistically tied with MMPS on task~2.
Simulation by simulation, Blade incurs higher lead-band $\crps$ than GenIPS on all 16 test simulations (and worse full-window and POD-mode scores on at least 15 of 16), and DAPS trails GenIPS on every tested simulation, whereas MMPS achieves lower lead-band $\crps$ on 14 of 16 simulations overall.

In uncertainty calibration, Blade and DAPS are consistently over-dispersed on every task, exceeding both $\ssr$ and coverage targets throughout (Supplementary Tables~\ref{tab:rbc-summary} and~\ref{tab:rbc-tasks}).
In contrast, GenIPS and MMPS stay close to calibration without either dominating every reading: MMPS lies nearer both coverage targets on every task and nearer $\ssr=1.0$ on tasks~1 and~3, whereas GenIPS lies closer to~$1.0$ in pooled $\ssr$ because slight under-dispersion on tasks~1 and~3 offsets slight over-dispersion on task~2.
Rescaling every sampler by a per-task spread factor fitted on the two development simulations leaves the overall accuracy ranking unchanged, confirming that spread differences do not drive the $\crps$ ordering.
As a sanity check, unconditional draws from the diffusion prior achieve near-calibrated spread yet more than double GenIPS's lead-band $\crps$, reinforcing that calibration must always be read alongside accuracy.
Note also that on task~2, DAPS's $\crps$ approaches that of the unconditional prior.
Its step size was tuned on task~1 alone over three development values and sits at the upper edge of that grid, so its optimality on tasks~2 and~3 was not tested.

\subsubsection{Weather: additional observation and forecast setups}\label{sec:ext-era5}
Whereas the main text reports Weather results for the 82-column reanalysis alone, we also compare GenIPS against MMPS across 13 additional regimes spanning denser and regular column grids, coarse block averages, nonlinear wind-speed observations, real-data forecasting, synthetic test fields, radiosonde and surface stations, landfalling tropical cyclones and a strongly nonlinear stress test (Supplementary Table~\ref{tab:era5-regimes}).

\begin{table}[htbp]
\centering
\caption{\textbf{Weather: MMPS-to-GenIPS ratios across observation setups, forecasting and storm regimes.}
Paired MMPS-to-GenIPS fair $\crps$ and mid-range variogram (500 to 2,000~km) ratios (values above~$1.0$ favour GenIPS).
GenIPS lower counts test cases where GenIPS achieves lower $\crps$.
Every $\crps$ ratio excludes~$1.0$ at the 90\% bootstrap level except the two long-lead forecast rows marked with $\dagger$, and dashes mark metrics not tabulated for a regime.
Cell shading follows Table~1 of the main text, \mbox{centred at~$1.0$: \swatch{98A3AF}\,$0.5$, \swatchbox{FFFEFE}\,$1.0$, \swatch{F6CFB0}\,$1.5$, \swatch{EFA973}\,$2.0$.}}
\label{tab:era5-regimes}
\small
\setlength{\tabcolsep}{5pt}
\renewcommand{\arraystretch}{1.35}
\begin{tabular}{@{}lcccc@{}}
\toprule
Regime & Cases & $\crps$ ratio & Variogram & GenIPS lower \\
\midrule
\multicolumn{5}{@{}l}{\textit{Real ERA5 reanalysis and forecasting (2019)}} \\
82 random columns (main text) & 12 & \cellcolor[HTML]{FEFAF7}$1.04$ & \cellcolor[HTML]{FEFAF7}$1.05$ & 12 / 12 \\
410 random columns (denser) & 12 & \cellcolor[HTML]{FFFDFC}$1.02$ & \cellcolor[HTML]{FFFDFC}$1.02$ & 12 / 12 \\
128 regular-grid columns & 12 & \cellcolor[HTML]{FEFCF9}$1.03$ & \cellcolor[HTML]{FEFCF9}$1.03$ & 12 / 12 \\
$4\times 4$ block means (512 blocks) & 12 & \cellcolor[HTML]{FFFEFE}$1.01$ & \cellcolor[HTML]{FFFEFE}$1.01$ & 12 / 12 \\
Nonlinear wind speed (82 col.) & 12 & \cellcolor[HTML]{FEF9F5}$1.05$ & \cellcolor[HTML]{FDF7F2}$1.06$ & 12 / 12 \\
Forecast, 6 to 72~h (82 col.) & 12 & \cellcolor[HTML]{FFFDFC}$1.02$ & \cellcolor[HTML]{FFFDFC}$1.02$ & 8 / 12 \\
Forecast, 78 to 144~h (82 col.) & 12 & \cellcolor[HTML]{FFFEFE}$1.01^{\dagger}$ & \cellcolor[HTML]{FFFEFE}$1.00$ & 8 / 12 \\
\midrule
\multicolumn{5}{@{}l}{\textit{Synthetic fields, stations, cyclones and stress test}} \\
Decoded ERA5 fields (82 col.) & 12 & \cellcolor[HTML]{FEFAF7}$1.04$ & -- & -- \\
Synthetic prior fields (82 col.) & 8 & \cellcolor[HTML]{FAFBFC}$0.96$ & \cellcolor[HTML]{F9FAFB}$0.95$ & -- \\
Radiosonde and surface stations & 12 & \cellcolor[HTML]{FAFBFC}$0.96$ & \cellcolor[HTML]{F9FAFB}$0.95$ & 1 / 12 \\
17 cyclones, 6 to 72~h (3-day obs.) & 17 & \cellcolor[HTML]{FAFBFC}$0.96$ & \cellcolor[HTML]{FAFBFC}$0.96$ & 0 / 17 \\
17 cyclones, 78 to 120~h (3-day obs.) & 17 & \cellcolor[HTML]{FEFEFF}$1.00^{\dagger}$ & \cellcolor[HTML]{FEFEFF}$0.99$ & 7 / 17 \\
Hurricane Laura, 6 to 72~h (3-day obs.) & 4 runs & \cellcolor[HTML]{F7F9FA}$0.93$ & -- & 0 / 4 \\
Signed-square stress test ($a\lvert a\rvert$) & 12 & \cellcolor[HTML]{D0D6DD}$0.69$ & \cellcolor[HTML]{E3E7EB}$0.79$ & 0 / 12 \\
\bottomrule
\end{tabular}
\end{table}

Across the first five real-data reanalysis setups, GenIPS beats MMPS in fair $\crps$ on every one of the 12 monthly dates and improves the mid-range variogram score, achieving its largest gain under nonlinear wind-speed observations (Supplementary Table~\ref{tab:era5-regimes}).
GenIPS also preserves this advantage on short-range forecasts (6 to 72~h) and on the decoded ERA5 fields, which share the underlying 2019 trajectories with real ERA5.

In four regimes, however, MMPS achieves lower $\crps$: synthetic prior fields drawn directly from the learned diffusion prior (where GenIPS still achieves an $\ssr$ near~$1.0$), the dense inhomogeneous station setup, short-lead tropical-cyclone forecasts (narrowing to near parity beyond~72~h) and the strongly nonlinear signed-square stress test, where many GenIPS members diverged.
On every Weather test where DAPS and Blade were run, GenIPS achieves lower fair $\crps$ than both.
Interval coverage follows the same regime split: across all five reanalysis setups, GenIPS sits 2 to 6 percentage points closer to the 85\% target than MMPS, on the station setup the two tie, and on forecasts, cyclones and the signed-square test, MMPS sits slightly closer to target.
Both samplers remain under-dispersed across all real-data regimes, so GenIPS's spread advantage holds specifically on the reanalysis setups.

Focusing on all four samplers for the main 82-column task, MMPS, DAPS and Blade incur higher fair $\crps$ than GenIPS on every single monthly date of 2019 (Supplementary Table~\ref{tab:era5-dates}).
We then evaluate calibration across real ERA5 alongside two synthetic benchmarks (Supplementary Table~\ref{tab:era5-calib}): decoded ERA5 fields, which use autoencoder reconstructions of the 12 real windows as truths to remove decoder error, and synthetic prior fields, which use 8 truths drawn from the learned diffusion prior so there is no prior mismatch.

\begin{table}[htbp]
\centering
\caption{\textbf{Weather: per-date fair $\crps$ ratios across the 12 monthly dates of 2019.}
Main~\mbox{82-column} task (\mbox{$\nens=32$}), where each cell gives the comparator-to-GenIPS ratio (values above~$1.0$ favour GenIPS).
Cell shading follows Table~1 of the main text, \mbox{centred at~$1.0$: \swatch{98A3AF}\,$0.5$, \swatchbox{FFFEFE}\,$1.0$, \swatch{F6CFB0}\,$1.5$, \swatch{EFA973}\,$2.0$.}
Because Table~1 pools scores across dates before forming ratios, its values can differ from the monthly geometric mean in the second decimal.}
\label{tab:era5-dates}
\small
\setlength{\tabcolsep}{1.8pt}
\renewcommand{\arraystretch}{1.35}
\begin{tabular}{@{}l@{\hspace{5pt}}*{12}{M}@{}}
\toprule
Sampler & Jan & Feb & Mar & Apr & May & Jun & Jul & Aug & Sep & Oct & Nov & Dec \\
\midrule
MMPS & \cellcolor[HTML]{FEFAF7}$1.04$ & \cellcolor[HTML]{FEFCF9}$1.03$ & \cellcolor[HTML]{FEFAF7}$1.04$ & \cellcolor[HTML]{FEFCF9}$1.03$ & \cellcolor[HTML]{FEFAF7}$1.05$ & \cellcolor[HTML]{FEFCF9}$1.03$ & \cellcolor[HTML]{FEFAF7}$1.04$ & \cellcolor[HTML]{FEFCF9}$1.03$ & \cellcolor[HTML]{FEFAF7}$1.04$ & \cellcolor[HTML]{FEFCF9}$1.03$ & \cellcolor[HTML]{FEFCF9}$1.02$ & \cellcolor[HTML]{FEF9F5}$1.06$ \\
DAPS & \cellcolor[HTML]{F8DBC2}$1.37$ & \cellcolor[HTML]{F8DCC4}$1.35$ & \cellcolor[HTML]{F7D6BB}$1.42$ & \cellcolor[HTML]{F7D8BD}$1.40$ & \cellcolor[HTML]{F7D6BB}$1.42$ & \cellcolor[HTML]{F8DCC4}$1.36$ & \cellcolor[HTML]{F8DBC2}$1.36$ & \cellcolor[HTML]{F9DFC9}$1.32$ & \cellcolor[HTML]{F9E3D0}$1.28$ & \cellcolor[HTML]{F8DCC4}$1.36$ & \cellcolor[HTML]{F6D1B2}$1.48$ & \cellcolor[HTML]{F6CFB0}$1.51$ \\
Blade & \cellcolor[HTML]{EFA973}$2.01$ & \cellcolor[HTML]{F0AD79}$1.97$ & \cellcolor[HTML]{EDA166}$2.10$ & \cellcolor[HTML]{EC9B5D}$2.17$ & \cellcolor[HTML]{EEA369}$2.09$ & \cellcolor[HTML]{EFAB76}$1.97$ & \cellcolor[HTML]{F0AF7C}$1.94$ & \cellcolor[HTML]{F0AD79}$1.97$ & \cellcolor[HTML]{F1B17F}$1.91$ & \cellcolor[HTML]{EEA56D}$2.06$ & \cellcolor[HTML]{EDA166}$2.11$ & \cellcolor[HTML]{EEA56D}$2.05$ \\
\bottomrule
\end{tabular}
\end{table}

\begin{table}[htbp]
\centering
\caption{\textbf{Weather: calibration of the four samplers on the main 82-column task.}
Cosine-latitude-weighted $\ssr$, central 50\% and 90\% coverage and share of truths outside the 32-member range, averaged across the nine headline channels.
The top row lists calibrated 32-member targets (outside share $2/33$).}
\label{tab:era5-calib}
\small
\setlength{\tabcolsep}{5pt}
\begin{tabular}{@{}lcccc@{}}
\toprule
Sampler & $\ssr$ & 50\% cov.\ (\%) & 90\% cov.\ (\%) & Outside (\%) \\
\midrule
Target & $1.00$ & $47.1$ & $85.0$ & $6.1$ \\
\midrule
\multicolumn{5}{@{}l}{\textit{Real ERA5 reanalysis (12 dates)}} \\
GenIPS & $0.84$ & $40.3$ & $76.7$ & $12.1$ \\
MMPS & $0.75$ & $37.6$ & $73.3$ & $14.7$ \\
DAPS & $0.79$ & $39.7$ & $75.9$ & $12.5$ \\
Blade & $0.91$ & $35.6$ & $69.2$ & $18.3$ \\
\midrule
\multicolumn{5}{@{}l}{\textit{Decoded ERA5 fields (12 cases, no decoder error)}} \\
GenIPS & $0.95$ & $47.2$ & $84.4$ & $6.7$ \\
MMPS & $0.84$ & $43.5$ & $80.9$ & $8.9$ \\
DAPS & $0.85$ & $43.2$ & $80.0$ & $9.6$ \\
Blade & $0.95$ & $36.9$ & $71.9$ & $15.9$ \\
\midrule
\multicolumn{5}{@{}l}{\textit{Synthetic prior fields (8 cases, exact prior)}} \\
GenIPS & $1.01$ & $45.9$ & $83.6$ & $7.0$ \\
MMPS & $0.95$ & $44.3$ & $82.2$ & $7.8$ \\
DAPS & $0.99$ & $47.5$ & $84.8$ & $6.4$ \\
Blade & $1.12$ & $41.3$ & $76.7$ & $12.2$ \\
\bottomrule
\end{tabular}
\end{table}

GenIPS sits closer to the calibration targets than MMPS on every reading across real ERA5 and both synthetic benchmarks (Supplementary Table~\ref{tab:era5-calib}).
DAPS stays close to GenIPS on real ERA5 while trailing in $\ssr$, and sits slightly closer to target than GenIPS on the synthetic prior fields.
Blade records the $\ssr$ nearest $1.0$ on real ERA5 only because both its error and its spread are large, while showing the worst coverage and largest outside share across all three datasets.
Over half of the real-data coverage shortfall stems from autoencoder reconstruction error, which no latent sampler can remove: scoring the real-data ensembles against autoencoder reconstructions lifts 90\% coverage close to the 85\% target for GenIPS.

To examine multivariate spatial structure on the 12 real dates, we compute comparator-to-GenIPS ratios for fair $\crps$, ensemble-mean RMSE, fair energy score, equal-inflation fair $\crps$ (rescaling each sampler's spread per channel via leave-one-out factors) and the order-$1/2$ variogram score across three spatial distance bands (Supplementary Table~\ref{tab:era5-joint}).

\begin{table}[htbp]
\centering
\caption{\textbf{Weather: joint and distance-resolved ratios to GenIPS.}
Paired comparator-to-GenIPS ratios on the 12 real dates of 2019 (values above~$1.0$ favour GenIPS, and every entry excludes~$1.0$ at the~90\% bootstrap level).
Cell shading follows Table~1 of the main text, \mbox{centred at~$1.0$: \swatch{98A3AF}\,$0.5$, \swatchbox{FFFEFE}\,$1.0$, \swatch{F6CFB0}\,$1.5$, \swatch{EFA973}\,$2.0$.}}
\label{tab:era5-joint}
\small
\setlength{\tabcolsep}{5pt}
\renewcommand{\arraystretch}{1.35}
\begin{tabular}{@{}lcccc@{}}
\toprule
\multicolumn{5}{@{}l}{\textit{A. Fair $\crps$, RMSE, energy score and inflated $\crps$}} \\
Comparator & Fair $\crps$ & Mean RMSE & Energy score & Inflated $\crps$ \\
\midrule
MMPS & \cellcolor[HTML]{FEFAF7}$1.04$ & \cellcolor[HTML]{FEFCF9}$1.03$ & \cellcolor[HTML]{FEFAF7}$1.05$ & \cellcolor[HTML]{FEFCF9}$1.03$ \\
DAPS & \cellcolor[HTML]{F8D9BF}$1.39$ & \cellcolor[HTML]{F8D9BF}$1.38$ & \cellcolor[HTML]{F8D9BF}$1.39$ & \cellcolor[HTML]{F8D9BF}$1.38$ \\
Blade & \cellcolor[HTML]{EEA56D}$2.03$ & \cellcolor[HTML]{F1B17F}$1.91$ & \cellcolor[HTML]{F1B17F}$1.91$ & \cellcolor[HTML]{EEA56D}$2.03$ \\
\midrule
\multicolumn{5}{@{}l}{\textit{B. Variogram score by distance between grid points}} \\
Comparator & 0 to 500~km & 500 to 2,000~km & 2,000 to 6,000~km & \\
\midrule
MMPS & \cellcolor[HTML]{FEFCF9}$1.03$ & \cellcolor[HTML]{FEFAF7}$1.05$ & \cellcolor[HTML]{FEF9F5}$1.06$ & \\
DAPS & \cellcolor[HTML]{FBECE0}$1.17$ & \cellcolor[HTML]{F7D8BD}$1.40$ & \cellcolor[HTML]{F5CAA6}$1.58$ & \\
Blade & \cellcolor[HTML]{F5CAA6}$1.57$ & \cellcolor[HTML]{EFA973}$1.99$ & \cellcolor[HTML]{EA8D47}$2.36$ & \\
\bottomrule
\end{tabular}
\end{table}

GenIPS outperforms MMPS, DAPS and Blade across mean RMSE, energy score and all three variogram distance bands, with its advantage widening steadily with separation distance (Supplementary Table~\ref{tab:era5-joint}).
After equal spread inflation, GenIPS retains nearly three quarters of its raw $\crps$ advantage over MMPS and most of its long-range variogram lead, while requiring a smaller optimal inflation factor than MMPS on every headline channel.
Without spatial localisation, 32-particle Blade incurs the largest deficits across every column and remains close to an unconditional ensemble in this 524,288-dimensional latent space.

\subsubsection{Groundwater: regional performance across the US}\label{sec:ext-conus}
Complementing the pooled Groundwater summary of Table~1 and the eastern tile of Fig.~4c of the main text, we split the 74 held-out test cases into the arid western third (12 cases on 6 tiles) and the more humid eastern two thirds (62 cases on 31 tiles), alongside two no-assimilation baselines: the unconditional diffusion prior and training-period climatology (Supplementary Table~\ref{tab:conus-regions}).

\begin{table}[htbp]
\centering
\caption{\textbf{Groundwater: regional metrics across eastern and western test tiles.}
Pooled fair $\crps$, $\ssr$ and 90\% coverage across the 74 held-out test cases, with finite-ensemble coverage targets of $80.7\%$ for~\mbox{16-member} ensembles and~$30.4\%$ for the two-year climatology baseline.}
\label{tab:conus-regions}
\small
\setlength{\tabcolsep}{6pt}
\begin{tabular}{@{}llccc@{}}
\toprule
Region & Method & Fair $\crps$ (m) & $\ssr$ & 90\% cov.\ (\%) \\
\midrule
East (62 cases) & GenIPS & $0.13$ & $0.94$ & $77.0$ \\
 & MMPS & $0.14$ & $0.90$ & $70.6$ \\
 & DAPS & $0.30$ & $0.48$ & $43.4$ \\
 & Blade & $0.15$ & $0.98$ & $63.6$ \\
 & Unconditional prior & $0.26$ & $0.99$ & $73.4$ \\
 & Climatology & $0.21$ & $1.21$ & $26.8$ \\
\midrule
West (12 cases) & GenIPS & $0.30$ & $0.51$ & $58.5$ \\
 & MMPS & $0.31$ & $0.67$ & $67.0$ \\
 & DAPS & $0.51$ & $0.33$ & $44.6$ \\
 & Blade & $0.23$ & $0.59$ & $61.1$ \\
 & Unconditional prior & $0.43$ & $0.75$ & $74.0$ \\
 & Climatology & $0.28$ & $1.25$ & $32.8$ \\
\bottomrule
\end{tabular}
\end{table}

On the eastern tiles, assimilating the 32 wells with GenIPS halves fair $\crps$ relative to the unconditional prior, cuts error by over a third relative to climatology, and achieves near-calibrated spread and the coverage closest to target among all methods (Supplementary Table~\ref{tab:conus-regions}).
However, DAPS performs worse than both no-assimilation baselines in both regions.
On the deeper western water tables, all samplers incur larger errors and stronger under-dispersion: GenIPS and MMPS remain closely matched, Blade achieves lower $\crps$ with overlapping bootstrap intervals, and MMPS maintains wider spread than GenIPS, though these western contrasts rest on only 6 independent tiles.

\begin{figure}[htbp]
\centering
\includegraphics[width=153.6mm]{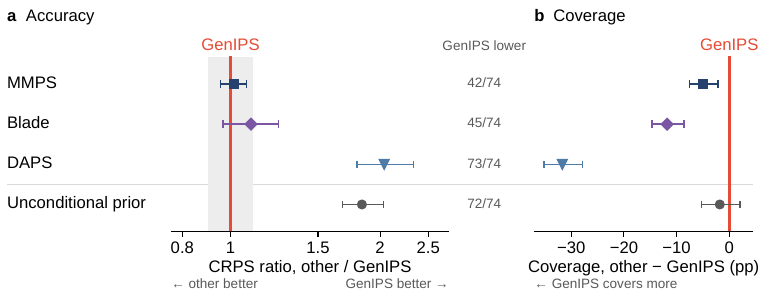}
\caption{\textbf{Groundwater: paired accuracy and coverage contrasts with GenIPS on the 74 held-out test cases.}
Vertical reference lines mark GenIPS across the~37 held-out tiles in two seasonal windows.
\textbf{a},~Paired fair $\crps$ ratio divided by GenIPS with family-wise 99\% tile-bootstrap intervals (95\% for the unconditional prior), where values above~$1.0$ favour GenIPS, the grey band marks the $\pm 10\%$ equivalence margin ($0.90$ to $1.10$), and the right column counts test cases favouring GenIPS.
\textbf{b},~Pooled 90\% coverage difference (comparator minus GenIPS, in percentage points) with 90\% tile-block intervals, where negative values favour GenIPS, which achieves~75.2\% against the~80.7\% target.}
\label{fig:conus-units}
\end{figure}

Because regional summaries remain pooled sums, we evaluate paired per-case accuracy and coverage contrasts across all 74 held-out test cases (37 tiles across two held-out windows), resampled by tile bootstrapping against a preset $\pm 10\%$ equivalence margin in $\crps$ covering ratios from $0.90$ to $1.10$ (Supplementary Fig.~\ref{fig:conus-units}).
GenIPS completes all 74 test cases without failure or unphysical outliers.
Against MMPS, the 99\% $\crps$ interval lies wholly inside the $\pm 10\%$ margin while GenIPS covers 5 percentage points more than MMPS, confirming near-parity in accuracy alongside better calibration.
Against DAPS and the unconditional prior, GenIPS leads well beyond the~10\% margin on~73 and~72 of the 74 test cases, respectively.
Against Blade, the overall 99\% $\crps$ interval crosses~$1.0$ while GenIPS covers~12 percentage points more.
Regionally, GenIPS leads across the 31 eastern tiles whereas Blade leads across the 6 western tiles.
Splitting the 74 test cases between the winter and summer held-out windows preserves the same overall ranking, with GenIPS separating ahead of Blade in summer while tying in winter.

Finally, per-case spread statistics explain why pooled $\ssr$ understates typical calibration on Groundwater: because high-error western tiles dominate pooled sums, GenIPS's median per-case $\ssr$ ($0.91$) sits much closer to~$1.0$ than its pooled value ($0.78$).
On this per-case basis, DAPS remains severely under-dispersed, whereas Blade's median per-case $\ssr$ ($0.95$) sits slightly closer to~$1.0$ than GenIPS despite substantially lower interval coverage.

\section{Computational cost}\label{sec:cost}
The practical cost of generative posterior sampling is governed mainly by neural-network passes through the diffusion model's denoiser~$\denoiser$ and, on the four latent-space systems, through the decoder inside the observation operator~$\obsop$.
Measured wall times on matching GPUs within each system and the underlying hardware-independent evaluation counts per ensemble member quantify this cost across all five systems (Supplementary Table~\ref{tab:cost}).

\subsection{Runtime}\label{sec:cost-compare}\label{sec:cost-count}
All samplers were timed on matching GPUs within each system: an idle RTX~6000 Ada on Lorenz-63 and Turbulence (apart from DAPS on Turbulence, which ran on an RTX~5090), an RTX~5090 on Poisson, and H100 GPUs on Weather and Groundwater.
Because hardware differs across systems, wall times are compared only within each physical system rather than between systems.
On the four larger systems, where deep networks saturate GPU compute and reverse passes through the diffusion model are costly, GenIPS runs faster than MMPS on Poisson, Turbulence and Groundwater, and matches MMPS within typical shared-node variability of roughly 30\,s on Weather (Supplementary Table~\ref{tab:cost}).
Against the remaining samplers, Blade is faster than GenIPS on the three latent-space applications and slower on Poisson, whereas DAPS is faster on Groundwater and slower on Poisson and Weather.
On Turbulence, runtimes also vary across the three tasks of Supplementary Note~\ref{sec:setup-rbc} because they observe different numbers of frames (four initial frames in task~1, one in task~2 and five sparse frames in task~3), so decoding and differentiating through the observation operator~$\obsop$ scales with the observed-frame count, most steeply for DAPS.
On Lorenz-63, all four samplers finish a posterior in a few seconds, with GenIPS taking 4.7\,s versus 2.3 to 3.0\,s for the competing samplers.
GenIPS takes roughly two seconds longer there because the small 75-dimensional state and~\mbox{25-member} ensemble leave an RTX~6000 Ada GPU under-utilised, making wall time sensitive to sequential kernel launches across its 80 noise levels and eight Langevin iterations rather than network arithmetic.

\begin{table}[!htb]
\centering
\caption{\textbf{Network evaluations and wall time per posterior.}
Evaluation counts are per ensemble member (per particle for Blade) as recorded by the runs, where VJP denotes a vector-Jacobian product, and GPU hardware is matched within each physical system as detailed in the text.
A dash indicates that a sampler does not compute that gradient.
$^{\mathrm{a}}$DAPS ran on an RTX~5090 rather than an RTX~6000 Ada and is not directly comparable with the other Turbulence wall times.
$^{\mathrm{b}}$Blade propagates 64 particles (16 evaluated), giving 19,392 denoiser evaluations per posterior versus 20,608 for GenIPS.}\label{tab:cost}
\small
\setlength{\tabcolsep}{4.5pt}
\begin{tabular}{@{}llrrrr@{}}
\toprule
System & Quantity & GenIPS & MMPS & DAPS & Blade \\
\midrule
Lorenz-63 & Denoiser evaluations & 1,188 & 192 & 250 & 1,236 \\
($\nens=25$) & Denoiser VJPs & 960 & 2,292 & -- & -- \\
 & Operator VJPs & 2,640 & 2,292 & 2,512 & -- \\
 & Wall time (s) & 4.7 & 2.3 & 2.7 & 3.0 \\
\addlinespace
Poisson & Denoiser evaluations & 650 & 100 & 1,000 & 1,248 \\
($\nens=100$) & Denoiser VJPs & 100 & 3,300 & -- & -- \\
 & Operator VJPs & 500 & 3,300 & 20,000 & -- \\
 & Wall time (s) & 97.6 & 439.4 & 126.1 & 149.4 \\
\addlinespace
Turbulence (RBC) & Denoiser evaluations & 469 & 99 & 235 & 1,261 \\
($\nens=64$) & Denoiser VJPs & 136 & 396 & -- & -- \\
 & Operator VJPs & 408 & 396 & 2,500 & -- \\
 & Wall time, task 1 (s) & 945 & 1,620 & 1,145$^{\mathrm{a}}$ & 756 \\
 & Wall time, task 2 (s) & 704 & 1,069 & 308$^{\mathrm{a}}$ & 599 \\
 & Wall time, task 3 (s) & 1,043 & 1,767 & 1,404$^{\mathrm{a}}$ & 814 \\
\addlinespace
Weather (ERA5) & Denoiser evaluations & 817 & 192 & 475 & 1,066 \\
($\nens=32$) & Denoiser VJPs & 177 & 573 & -- & -- \\
 & Operator VJPs & 649 & 573 & 3,104 & -- \\
 & Wall time (s) & 447 & 474 & 866 & 290 \\
\addlinespace
Groundwater (CONUS) & Denoiser evaluations & 1,288 & 222 & 250 & 303$^{\mathrm{b}}$ \\
($\nens=16$) & Denoiser VJPs & 136 & 1,326 & -- & -- \\
 & Operator VJPs & 1,428 & 1,326 & 2,500 & -- \\
 & Wall time (s) & 142 & 204 & 79 & 106 \\
\bottomrule
\end{tabular}
\end{table}

These runtime differences follow directly from how each sampler distributes neural-network passes across the run settings of Supplementary Tables~\ref{tab:genips-settings} and~\ref{tab:baseline-settings}.
At each of its $\nlev$ noise levels, GenIPS calls the denoiser $n_{\mathrm{ode}}$ times along the \pfode{} to form the forecast particle, once for the warm-up mean $\tmean_i$ and once at each of the $\nsteps$ Langevin iterations for the smoothed prior score (equation~\eqref{eq:smooth-score}).
Reverse passes through the denoiser, known as vector-Jacobian products (VJPs), occur only during the warm-up linear solve, where $n_{\mathrm{it}}$ Krylov iterations and the final product with the Tweedie covariance~$\Ctw[i]$ require $n_{\mathrm{it}}+1$ denoiser VJPs.
Each Langevin iteration also uses one backward pass through the observation operator~$\obsop$ for the data-misfit gradient, while building the ensemble preconditioner~$\precond$ and estimating the step size require no denoiser calls.
Summing across $\nlev$ noise levels gives
\begin{equation}\label{eq:cost-genips}
    n_{\mathrm{fwd}}=\nlev\,(n_{\mathrm{ode}}+1+\nsteps),\qquad
    n_{\mathrm{vjp}}=\nlev\,(n_{\mathrm{it}}+1)
\end{equation}
denoiser forward evaluations and denoiser VJPs per ensemble member.
Small departures from equation~\eqref{eq:cost-genips} in Supplementary Table~\ref{tab:cost} arise from implementation details: skipping repeated low-noise discrete \pfode{} steps lowers denoiser counts slightly, whereas power iteration for the step size in equation~\eqref{eq:step}, Krylov-product reuse on Weather and explicit assembly of the~\mbox{12-observation} system on Lorenz-63 shift VJP counts.

Across all five systems, this profile places GenIPS between the extremes of the competing samplers (Supplementary Table~\ref{tab:cost}).
Compared with MMPS, which evaluates the denoiser once per reverse level but solves a linear system at every level, GenIPS performs more denoiser forward passes yet requires less than half as many expensive denoiser VJPs on every system.
Compared with DAPS, which confines denoiser passes to its \pfode{}, GenIPS calls the denoiser more often on most systems but avoids DAPS's load of thousands of observation-operator VJPs on the four larger problems.
Compared with Blade, which avoids derivatives entirely but runs roughly 600 to 1,300 forward passes of the observation operator~$\obsop$ per particle, GenIPS uses fewer denoiser passes per particle on every system except Groundwater, where Blade's~\mbox{64-particle} ensemble still brings its total denoiser passes per posterior close to GenIPS.

\subsection{Memory}\label{sec:cost-scaling}
In high dimensions, forming or multiplying a dense covariance matrix would quickly become prohibitive.
GenIPS avoids this barrier by never building the ensemble preconditioner~$\precond$ explicitly (Supplementary Note~\ref{sec:ips}): it stores only the $\nens$ scaled forecast deviations~$\dev_j$ and applies the preconditioner~$\precond$ or draws preconditioned noise directly through equation~\eqref{eq:precond-ops}.
One matrix-vector product with the localised ensemble covariance~$\Cens\circ\taper$ thus costs~\mbox{$\mathcal{O}(\nens\dimx)$} operations for a global covariance, as on Lorenz-63 and Groundwater, and at most $\mathcal{O}(\nens\dimx b)$ for a localisation taper with $b$ nonzero entries per row.
On Weather, where state dimension~$\dimx=524{,}288$ and ensemble size~$\nens=32$, storing these deviations takes just 67\,MB in single precision, whereas forming the localised covariance~$\Cens\circ\taper$ densely would require 1.1\,TB.

Because the preconditioner uses negligible memory, peak GPU memory in practice is governed by differentiating through the diffusion model.
Therefore, on Weather, GenIPS and MMPS peaked at 24.5 and 22.0\,GiB, whereas DAPS and Blade, which avoid denoiser VJPs, needed only 5.8 and 4.6\,GiB.
The same divide appeared on Turbulence, where GenIPS and MMPS both peaked between 19.0 and 22.4\,GiB across the three tasks, compared with 6.6 to 8.8\,GiB for DAPS.

\renewcommand{\refname}{Supplementary References}
\putbib
\end{bibunit}


\begin{thebibliography}{10}
\expandafter\ifx\csname url\endcsname\relax
  \def\url#1{\burl{#1}}\fi
\expandafter\ifx\csname urlprefix\endcsname\relax\def\urlprefix{URL }\fi
\providecommand{\bibinfo}[2]{#2}
\providecommand{\eprint}[2][]{\url{#2}}
\providecommand{\doi}[1]{\url{https://doi.org/#1}}
\bibcommenthead

\bibitem{Bauer2015-quiet-revolution}
\bibinfo{author}{Bauer, P.}, \bibinfo{author}{Thorpe, A.} \&
  \bibinfo{author}{Brunet, G.}
\newblock \bibinfo{title}{The quiet revolution of numerical weather
  prediction}.
\newblock \emph{\bibinfo{journal}{Nature}} \textbf{\bibinfo{volume}{525}},
  \bibinfo{pages}{47--55} (\bibinfo{year}{2015}).

\bibitem{Allen2025-aardvark}
\bibinfo{author}{Allen, A.} \emph{et~al.}
\newblock \bibinfo{title}{End-to-end data-driven weather prediction}.
\newblock \emph{\bibinfo{journal}{Nature}} \textbf{\bibinfo{volume}{641}},
  \bibinfo{pages}{1172--1179} (\bibinfo{year}{2025}).

\bibitem{Price2024-gencast}
\bibinfo{author}{Price, I.} \emph{et~al.}
\newblock \bibinfo{title}{Probabilistic weather forecasting with machine
  learning}.
\newblock \emph{\bibinfo{journal}{Nature}} \textbf{\bibinfo{volume}{637}},
  \bibinfo{pages}{84--90} (\bibinfo{year}{2025}).

\bibitem{Houtekamer2016-enkf}
\bibinfo{author}{Houtekamer, P.~L.} \& \bibinfo{author}{Zhang, F.}
\newblock \bibinfo{title}{Review of the ensemble {Kalman} filter for
  atmospheric data assimilation}.
\newblock \emph{\bibinfo{journal}{Monthly Weather Review}}
  \textbf{\bibinfo{volume}{144}}, \bibinfo{pages}{4489--4532}
  (\bibinfo{year}{2016}).

\bibitem{Wan2026-genfocal}
\bibinfo{author}{Wan, Z.~Y.} \emph{et~al.}
\newblock \bibinfo{title}{Regional climate risk assessment from climate models
  using probabilistic machine learning}.
\newblock \emph{\bibinfo{journal}{Nature Machine Intelligence}}
  \textbf{\bibinfo{volume}{8}}, \bibinfo{pages}{1560--1568}
  (\bibinfo{year}{2026}).

\bibitem{Stuart2010-bayesian-inverse}
\bibinfo{author}{Stuart, A.~M.}
\newblock \bibinfo{title}{Inverse problems: A {Bayesian} perspective}.
\newblock \emph{\bibinfo{journal}{Acta Numerica}}
  \textbf{\bibinfo{volume}{19}}, \bibinfo{pages}{451--559}
  (\bibinfo{year}{2010}).

\bibitem{Bannister2017-envar}
\bibinfo{author}{Bannister, R.~N.}
\newblock \bibinfo{title}{A review of operational methods of variational and
  ensemble-variational data assimilation}.
\newblock \emph{\bibinfo{journal}{Quarterly Journal of the Royal Meteorological
  Society}} \textbf{\bibinfo{volume}{143}}, \bibinfo{pages}{607--633}
  (\bibinfo{year}{2017}).

\bibitem{Evensen1994-enkf}
\bibinfo{author}{Evensen, G.}
\newblock \bibinfo{title}{Sequential data assimilation with a nonlinear
  quasi-geostrophic model using {Monte Carlo} methods to forecast error
  statistics}.
\newblock \emph{\bibinfo{journal}{Journal of Geophysical Research: Oceans}}
  \textbf{\bibinfo{volume}{99}}, \bibinfo{pages}{10143--10162}
  (\bibinfo{year}{1994}).

\bibitem{Ho2020-ddpm-neurips}
\bibinfo{author}{Ho, J.}, \bibinfo{author}{Jain, A.} \&
  \bibinfo{author}{Abbeel, P.}
\newblock \bibinfo{title}{Denoising diffusion probabilistic models}.
\newblock \emph{\bibinfo{journal}{Advances in Neural Information Processing
  Systems 33 (NeurIPS 2020)}} \bibinfo{pages}{6840--6851}
  (\bibinfo{year}{2020}).

\bibitem{Li2024-lagrangian-turbulence}
\bibinfo{author}{Li, T.}, \bibinfo{author}{Biferale, L.},
  \bibinfo{author}{Bonaccorso, F.}, \bibinfo{author}{Scarpolini, M.~A.} \&
  \bibinfo{author}{Buzzicotti, M.}
\newblock \bibinfo{title}{Synthetic {Lagrangian} turbulence by generative
  diffusion models}.
\newblock \emph{\bibinfo{journal}{Nature Machine Intelligence}}
  \textbf{\bibinfo{volume}{6}}, \bibinfo{pages}{393--403}
  (\bibinfo{year}{2024}).

\bibitem{Wang2026-fundiff}
\bibinfo{author}{Wang, S.}, \bibinfo{author}{Dou, Z.}, \bibinfo{author}{Shan,
  S.}, \bibinfo{author}{Liu, T.-R.} \& \bibinfo{author}{Lu, L.}
\newblock \bibinfo{title}{{FunDiff}: diffusion models over function spaces for
  physics-informed generative modeling}.
\newblock \emph{\bibinfo{journal}{Nature Communications}}
  \textbf{\bibinfo{volume}{17}}, \bibinfo{pages}{5749} (\bibinfo{year}{2026}).

\bibitem{Rozet2023-sda-neurips}
\bibinfo{author}{Rozet, F.} \& \bibinfo{author}{Louppe, G.}
\newblock \bibinfo{title}{Score-based data assimilation}.
\newblock \emph{\bibinfo{journal}{Advances in Neural Information Processing
  Systems 36 (NeurIPS 2023)}} \bibinfo{pages}{40521--40541}
  (\bibinfo{year}{2023}).

\bibitem{Hodyss2026-diffusion-da}
\bibinfo{author}{Hodyss, D.} \& \bibinfo{author}{Morzfeld, M.}
\newblock \bibinfo{title}{Using diffusion models to do data assimilation}.
\newblock \emph{\bibinfo{journal}{Monthly Weather Review}}
  \textbf{\bibinfo{volume}{154}}, \bibinfo{pages}{165--182}
  (\bibinfo{year}{2026}).

\bibitem{Zhou2026-engf}
\bibinfo{author}{Zhou, X.-H.} \& \bibinfo{author}{Han, J.}
\newblock \bibinfo{title}{Ensemble generative filtering for sequential data
  assimilation in dynamical systems}.
\newblock \bibinfo{howpublished}{Preprint at https://arxiv.org/abs/2609.14078}
  (\bibinfo{year}{2026}).

\bibitem{Janati2025-dps-mc-survey}
\bibinfo{author}{Janati, Y.}, \bibinfo{author}{Moulines, E.},
  \bibinfo{author}{Olsson, J.} \& \bibinfo{author}{Oliviero-Durmus, A.}
\newblock \bibinfo{title}{Bridging diffusion posterior sampling and {Monte
  Carlo} methods: a survey}.
\newblock \emph{\bibinfo{journal}{Philosophical Transactions of the Royal
  Society A: Mathematical, Physical and Engineering Sciences}}
  \textbf{\bibinfo{volume}{383}}, \bibinfo{pages}{20240331}
  (\bibinfo{year}{2025}).

\bibitem{Turan2026-daps-e}
\bibinfo{author}{Turan, B.}, \bibinfo{author}{Liu, Z.} \&
  \bibinfo{author}{Xiao, H.}
\newblock \bibinfo{title}{Toward principled generative data assimilation of
  turbulent flows from sparse observations}.
\newblock \bibinfo{howpublished}{Preprint at https://arxiv.org/abs/2609.37983}
  (\bibinfo{year}{2026}).

\bibitem{Oommen2026-adv-no}
\bibinfo{author}{Oommen, V.}, \bibinfo{author}{Khodakarami, S.},
  \bibinfo{author}{Bora, A.}, \bibinfo{author}{Wang, Z.} \&
  \bibinfo{author}{Karniadakis, G.~E.}
\newblock \bibinfo{title}{Learning turbulent flows with generative models for
  super resolution and sparse flow reconstruction}.
\newblock \emph{\bibinfo{journal}{Nature Communications}}
  \textbf{\bibinfo{volume}{17}}, \bibinfo{pages}{3707} (\bibinfo{year}{2026}).

\bibitem{Denker2024-deft}
\bibinfo{author}{Denker, A.} \emph{et~al.}
\newblock \bibinfo{title}{{DEFT}: Efficient fine-tuning of diffusion models by
  learning the generalised $h$-transform}.
\newblock \emph{\bibinfo{journal}{Advances in Neural Information Processing
  Systems 37 (NeurIPS 2024)}} \bibinfo{pages}{19636--19682}
  (\bibinfo{year}{2024}).
\newblock \bibinfo{note}{{arXiv:2406.01781}}.

\bibitem{Venkatraman2024-rtb}
\bibinfo{author}{Venkatraman, S.} \emph{et~al.}
\newblock \bibinfo{title}{Amortizing intractable inference in diffusion models
  for vision, language, and control}.
\newblock \emph{\bibinfo{journal}{Advances in Neural Information Processing
  Systems 37 (NeurIPS 2024)}} \bibinfo{pages}{76080--76114}
  (\bibinfo{year}{2024}).
\newblock \bibinfo{note}{{arXiv:2405.20971}}.

\bibitem{Du2024-confild}
\bibinfo{author}{Du, P.}, \bibinfo{author}{Parikh, M.~H.},
  \bibinfo{author}{Fan, X.}, \bibinfo{author}{Liu, X.-Y.} \&
  \bibinfo{author}{Wang, J.-X.}
\newblock \bibinfo{title}{Conditional neural field latent diffusion model for
  generating spatiotemporal turbulence}.
\newblock \emph{\bibinfo{journal}{Nature Communications}}
  \textbf{\bibinfo{volume}{15}}, \bibinfo{pages}{10416} (\bibinfo{year}{2024}).

\bibitem{Chung2023-dps-iclr}
\bibinfo{author}{Chung, H.}, \bibinfo{author}{Kim, J.},
  \bibinfo{author}{McCann, M.~T.}, \bibinfo{author}{Klasky, M.~L.} \&
  \bibinfo{author}{Ye, J.~C.}
\newblock \bibinfo{title}{Diffusion posterior sampling for general noisy
  inverse problems}.
\newblock \emph{\bibinfo{journal}{International Conference on Learning
  Representations (ICLR)}}  (\bibinfo{year}{2023}).

\bibitem{Song2023-pigdm}
\bibinfo{author}{Song, J.}, \bibinfo{author}{Vahdat, A.},
  \bibinfo{author}{Mardani, M.} \& \bibinfo{author}{Kautz, J.}
\newblock \bibinfo{title}{Pseudoinverse-guided diffusion models for inverse
  problems}.
\newblock \emph{\bibinfo{journal}{International Conference on Learning
  Representations (ICLR)}}  (\bibinfo{year}{2023}).

\bibitem{Efron2011-tweedie}
\bibinfo{author}{Efron, B.}
\newblock \bibinfo{title}{{Tweedie}'s formula and selection bias}.
\newblock \emph{\bibinfo{journal}{Journal of the American Statistical
  Association}} \textbf{\bibinfo{volume}{106}}, \bibinfo{pages}{1602--1614}
  (\bibinfo{year}{2011}).

\bibitem{Boys2023-tmpd-arxiv}
\bibinfo{author}{Boys, B.} \emph{et~al.}
\newblock \bibinfo{title}{{Tweedie} moment projected diffusions for inverse
  problems}.
\newblock \emph{\bibinfo{journal}{Transactions on Machine Learning Research}}
  (\bibinfo{year}{2024}).
\newblock \bibinfo{note}{{arXiv:2310.06721}}.

\bibitem{Rozet2024-diem-neurips}
\bibinfo{author}{Rozet, F.}, \bibinfo{author}{Andry, G.},
  \bibinfo{author}{Lanusse, F.} \& \bibinfo{author}{Louppe, G.}
\newblock \bibinfo{title}{Learning diffusion priors from observations by
  expectation maximization}.
\newblock \emph{\bibinfo{journal}{Advances in Neural Information Processing
  Systems 37 (NeurIPS 2024)}} \bibinfo{pages}{87647--87682}
  (\bibinfo{year}{2024}).

\bibitem{Zhang2025-daps-cvpr}
\bibinfo{author}{Zhang, B.} \emph{et~al.}
\newblock \bibinfo{title}{Improving diffusion inverse problem solving with
  decoupled noise annealing}.
\newblock \emph{\bibinfo{journal}{2025 IEEE/CVF Conference on Computer Vision
  and Pattern Recognition (CVPR)}} \bibinfo{pages}{20895--20905}
  (\bibinfo{year}{2025}).

\bibitem{Zheng2025-enkg-tmlr}
\bibinfo{author}{Zheng, H.} \emph{et~al.}
\newblock \bibinfo{title}{Ensemble {Kalman} diffusion guidance: A
  derivative-free method for inverse problems}.
\newblock \emph{\bibinfo{journal}{Transactions on Machine Learning Research}}
  (\bibinfo{year}{2025}).
\newblock \bibinfo{note}{{arXiv:2409.20175}}.

\bibitem{Zheng2025-blade-arxiv}
\bibinfo{author}{Zheng, H.} \emph{et~al.}
\newblock \bibinfo{title}{{Blade}: A derivative-free {Bayesian} inversion
  method using diffusion priors}.
\newblock \emph{\bibinfo{journal}{Transactions on Machine Learning Research}}
  (\bibinfo{year}{2026}).
\newblock \bibinfo{note}{{arXiv:2510.10968}}.

\bibitem{Leimkuhler2018-ensemble-precond}
\bibinfo{author}{Leimkuhler, B.}, \bibinfo{author}{Matthews, C.} \&
  \bibinfo{author}{Weare, J.}
\newblock \bibinfo{title}{Ensemble preconditioning for {M}arkov chain {M}onte
  {C}arlo simulation}.
\newblock \emph{\bibinfo{journal}{Statistics and Computing}}
  \textbf{\bibinfo{volume}{28}}, \bibinfo{pages}{277--290}
  (\bibinfo{year}{2018}).

\bibitem{GarbunoInigo2020-eks}
\bibinfo{author}{Garbuno-Inigo, A.}, \bibinfo{author}{Hoffmann, F.},
  \bibinfo{author}{Li, W.} \& \bibinfo{author}{Stuart, A.~M.}
\newblock \bibinfo{title}{Interacting {Langevin} diffusions: Gradient structure
  and ensemble {Kalman} sampler}.
\newblock \emph{\bibinfo{journal}{SIAM Journal on Applied Dynamical Systems}}
  \textbf{\bibinfo{volume}{19}}, \bibinfo{pages}{412--441}
  (\bibinfo{year}{2020}).

\bibitem{GarbunoInigo2020-aldi}
\bibinfo{author}{Garbuno-Inigo, A.}, \bibinfo{author}{N{\"{u}}sken, N.} \&
  \bibinfo{author}{Reich, S.}
\newblock \bibinfo{title}{Affine invariant interacting {Langevin} dynamics for
  {Bayesian} inference}.
\newblock \emph{\bibinfo{journal}{SIAM Journal on Applied Dynamical Systems}}
  \textbf{\bibinfo{volume}{19}}, \bibinfo{pages}{1633--1658}
  (\bibinfo{year}{2020}).

\bibitem{Evensen2022-da-fundamentals}
\bibinfo{author}{Evensen, G.}, \bibinfo{author}{Vossepoel, F.~C.} \&
  \bibinfo{author}{van Leeuwen, P.~J.}
\newblock \emph{\bibinfo{title}{Data Assimilation Fundamentals: A Unified
  Formulation of the State and Parameter Estimation Problem}}
  (\bibinfo{publisher}{Springer}, \bibinfo{address}{Cham},
  \bibinfo{year}{2022}).

\bibitem{Wu2023-tds}
\bibinfo{author}{Wu, L.}, \bibinfo{author}{Trippe, B.~L.},
  \bibinfo{author}{Naesseth, C.~A.}, \bibinfo{author}{Blei, D.~M.} \&
  \bibinfo{author}{Cunningham, J.~P.}
\newblock \bibinfo{title}{Practical and asymptotically exact conditional
  sampling in diffusion models}.
\newblock \emph{\bibinfo{journal}{Advances in Neural Information Processing
  Systems 36 (NeurIPS 2023)}} \bibinfo{pages}{31372--31403}
  (\bibinfo{year}{2023}).

\bibitem{Kelvinius2025-ddsmc}
\bibinfo{author}{Ekstr{\"{o}}m~Kelvinius, F.}, \bibinfo{author}{Zhao, Z.} \&
  \bibinfo{author}{Lindsten, F.}
\newblock \bibinfo{title}{Solving linear-{Gaussian} {Bayesian} inverse problems
  with decoupled diffusion sequential {Monte Carlo}}.
\newblock \emph{\bibinfo{journal}{Proceedings of the 42nd International
  Conference on Machine Learning, PMLR 267}} \bibinfo{pages}{15148--15181}
  (\bibinfo{year}{2025}).

\bibitem{Wei2026-surge}
\bibinfo{author}{Wei, L.}, \bibinfo{author}{Ren, Y.}, \bibinfo{author}{Shi, N.}
  \& \bibinfo{author}{Lu, Y.}
\newblock \bibinfo{title}{{SURGE}: Approximation and training free particle
  filter for diffusion surrogate}.
\newblock \emph{\bibinfo{journal}{Proceedings of the 43rd International
  Conference on Machine Learning, PMLR 306}} \bibinfo{pages}{134046--134074}
  (\bibinfo{year}{2026}).
\newblock \bibinfo{note}{{arXiv:2605.18745}}.

\bibitem{Snyder2008-pf}
\bibinfo{author}{Snyder, C.}, \bibinfo{author}{Bengtsson, T.},
  \bibinfo{author}{Bickel, P.} \& \bibinfo{author}{Anderson, J.}
\newblock \bibinfo{title}{Obstacles to high-dimensional particle filtering}.
\newblock \emph{\bibinfo{journal}{Monthly Weather Review}}
  \textbf{\bibinfo{volume}{136}}, \bibinfo{pages}{4629--4640}
  (\bibinfo{year}{2008}).

\bibitem{vanLeeuwen2019-pf}
\bibinfo{author}{van Leeuwen, P.~J.}, \bibinfo{author}{K{\"u}nsch, H.~R.},
  \bibinfo{author}{Nerger, L.}, \bibinfo{author}{Potthast, R.} \&
  \bibinfo{author}{Reich, S.}
\newblock \bibinfo{title}{Particle filters for high-dimensional geoscience
  applications: A review}.
\newblock \emph{\bibinfo{journal}{Quarterly Journal of the Royal Meteorological
  Society}} \textbf{\bibinfo{volume}{145}}, \bibinfo{pages}{2335--2365}
  (\bibinfo{year}{2019}).

\bibitem{Zach2025-dps-benchmark}
\bibinfo{author}{Zach, M.}, \bibinfo{author}{Haouchat, Y.} \&
  \bibinfo{author}{Unser, M.}
\newblock \bibinfo{title}{A statistical benchmark for diffusion posterior
  sampling algorithms}.
\newblock \bibinfo{howpublished}{Preprint at https://arxiv.org/abs/2509.12821}
  (\bibinfo{year}{2025}).

\bibitem{Qiu2026-posterior-fidelity}
\bibinfo{author}{Qiu, X.}, \bibinfo{author}{Yang, T.}, \bibinfo{author}{Liu,
  Z.}, \bibinfo{author}{Wang, G.} \& \bibinfo{author}{Shen, L.}
\newblock \bibinfo{title}{Beyond accuracy: Evaluating posterior fidelity of
  diffusion inverse solvers}.
\newblock \bibinfo{howpublished}{Preprint at https://arxiv.org/abs/2602.04189}
  (\bibinfo{year}{2026}).

\bibitem{Yao2026-posteriorbench-arxiv}
\bibinfo{author}{Yao, J.} \emph{et~al.}
\newblock \bibinfo{title}{{PosteriorBench}: From point estimates to posterior
  matching in evaluating generative inverse solvers}.
\newblock \bibinfo{howpublished}{Preprint at https://arxiv.org/abs/2609.20794}
  (\bibinfo{year}{2026}).

\bibitem{Song2021-score-sde-iclr}
\bibinfo{author}{Song, Y.} \emph{et~al.}
\newblock \bibinfo{title}{Score-based generative modeling through stochastic
  differential equations}.
\newblock \emph{\bibinfo{journal}{International Conference on Learning
  Representations (ICLR)}}  (\bibinfo{year}{2021}).

\bibitem{Leimkuhler2013-baoab}
\bibinfo{author}{Leimkuhler, B.} \& \bibinfo{author}{Matthews, C.}
\newblock \bibinfo{title}{Rational construction of stochastic numerical methods
  for molecular sampling}.
\newblock \emph{\bibinfo{journal}{Applied Mathematics Research eXpress}}
  \textbf{\bibinfo{volume}{2013}}, \bibinfo{pages}{34--56}
  (\bibinfo{year}{2013}).

\bibitem{Tan2026-pickles-arxiv}
\bibinfo{author}{Tan, H.~Y.}, \bibinfo{author}{Osher, S.} \&
  \bibinfo{author}{Chen, Y.}
\newblock \bibinfo{title}{{PICKLES}: Covariance-preconditioned kinetic
  {Langevin} ensemble sampler}.
\newblock \bibinfo{howpublished}{Preprint at https://arxiv.org/abs/2610.24295}
  (\bibinfo{year}{2026}).

\bibitem{Lorenz1963-deterministic}
\bibinfo{author}{Lorenz, E.~N.}
\newblock \bibinfo{title}{Deterministic nonperiodic flow}.
\newblock \emph{\bibinfo{journal}{Journal of the Atmospheric Sciences}}
  \textbf{\bibinfo{volume}{20}}, \bibinfo{pages}{130--141}
  (\bibinfo{year}{1963}).

\bibitem{burns2020dedalus}
\bibinfo{author}{Burns, K.~J.}, \bibinfo{author}{Vasil, G.~M.},
  \bibinfo{author}{Oishi, J.~S.}, \bibinfo{author}{Lecoanet, D.} \&
  \bibinfo{author}{Brown, B.~P.}
\newblock \bibinfo{title}{{Dedalus}: A flexible framework for numerical
  simulations with spectral methods}.
\newblock \emph{\bibinfo{journal}{Physical Review Research}}
  \textbf{\bibinfo{volume}{2}}, \bibinfo{pages}{023068} (\bibinfo{year}{2020}).

\bibitem{Rasp2024-weatherbench2}
\bibinfo{author}{Rasp, S.} \emph{et~al.}
\newblock \bibinfo{title}{{WeatherBench} 2: A benchmark for the next generation
  of data-driven global weather models}.
\newblock \emph{\bibinfo{journal}{Journal of Advances in Modeling Earth
  Systems}} \textbf{\bibinfo{volume}{16}}, \bibinfo{pages}{e2023MS004019}
  (\bibinfo{year}{2024}).

\bibitem{ONeill2021-parflow-conus}
\bibinfo{author}{O'Neill, M. M.~F.}, \bibinfo{author}{Tijerina, D.~T.},
  \bibinfo{author}{Condon, L.~E.} \& \bibinfo{author}{Maxwell, R.~M.}
\newblock \bibinfo{title}{Assessment of the {ParFlow-CLM} {CONUS} 1.0
  integrated hydrologic model: evaluation of hyper-resolution water balance
  components across the contiguous {United States}}.
\newblock \emph{\bibinfo{journal}{Geoscientific Model Development}}
  \textbf{\bibinfo{volume}{14}}, \bibinfo{pages}{7223--7254}
  (\bibinfo{year}{2021}).

\bibitem{Ferro2014-fair-crps}
\bibinfo{author}{Ferro, C. A.~T.}
\newblock \bibinfo{title}{Fair scores for ensemble forecasts}.
\newblock \emph{\bibinfo{journal}{Quarterly Journal of the Royal Meteorological
  Society}} \textbf{\bibinfo{volume}{140}}, \bibinfo{pages}{1917--1923}
  (\bibinfo{year}{2014}).

\bibitem{Gneiting2007-proper-scores}
\bibinfo{author}{Gneiting, T.} \& \bibinfo{author}{Raftery, A.~E.}
\newblock \bibinfo{title}{Strictly proper scoring rules, prediction, and
  estimation}.
\newblock \emph{\bibinfo{journal}{Journal of the American Statistical
  Association}} \textbf{\bibinfo{volume}{102}}, \bibinfo{pages}{359--378}
  (\bibinfo{year}{2007}).

\bibitem{Fortin2014-spread-skill}
\bibinfo{author}{Fortin, V.}, \bibinfo{author}{Abaza, M.},
  \bibinfo{author}{Anctil, F.} \& \bibinfo{author}{Turcotte, R.}
\newblock \bibinfo{title}{Why should ensemble spread match the {RMSE} of the
  ensemble mean?}
\newblock \emph{\bibinfo{journal}{Journal of Hydrometeorology}}
  \textbf{\bibinfo{volume}{15}}, \bibinfo{pages}{1708--1713}
  (\bibinfo{year}{2014}).

\bibitem{Bonneel2015-sliced-wasserstein}
\bibinfo{author}{Bonneel, N.}, \bibinfo{author}{Rabin, J.},
  \bibinfo{author}{Peyr{\'e}, G.} \& \bibinfo{author}{Pfister, H.}
\newblock \bibinfo{title}{Sliced and {Radon} {Wasserstein} barycenters of
  measures}.
\newblock \emph{\bibinfo{journal}{Journal of Mathematical Imaging and Vision}}
  \textbf{\bibinfo{volume}{51}}, \bibinfo{pages}{22--45}
  (\bibinfo{year}{2015}).

\bibitem{Dirkson2026-reliability}
\bibinfo{author}{Dirkson, A.} \& \bibinfo{author}{Buehner, M.}
\newblock \bibinfo{title}{Are we misdiagnosing ensemble forecast reliability?
  {On} the insufficiency of spread-error and rank-based reliability metrics}.
\newblock \emph{\bibinfo{journal}{Quarterly Journal of the Royal Meteorological
  Society}} \textbf{\bibinfo{volume}{152}}, \bibinfo{pages}{e70186}
  (\bibinfo{year}{2026}).

\bibitem{Liu2025-ekhmc}
\bibinfo{author}{Liu, Z.}, \bibinfo{author}{Stuart, A.} \&
  \bibinfo{author}{Wang, Y.}
\newblock \bibinfo{title}{Second order ensemble {Langevin} method for sampling
  and inverse problems}.
\newblock \emph{\bibinfo{journal}{Communications in Mathematical Sciences}}
  \textbf{\bibinfo{volume}{23}}, \bibinfo{pages}{1299--1317}
  (\bibinfo{year}{2025}).

\bibitem{Sprungk2025-metropolis-ips}
\bibinfo{author}{Sprungk, B.}, \bibinfo{author}{Weissmann, S.} \&
  \bibinfo{author}{Zech, J.}
\newblock \bibinfo{title}{{Metropolis}-adjusted interacting particle sampling}.
\newblock \emph{\bibinfo{journal}{Statistics and Computing}}
  \textbf{\bibinfo{volume}{35}}, \bibinfo{pages}{64} (\bibinfo{year}{2025}).

\bibitem{Xia2026-nhmc}
\bibinfo{author}{Xia, Y.}, \bibinfo{author}{Tanomkiattikun, S.},
  \bibinfo{author}{Zhen, L.} \& \bibinfo{author}{Gu, Z.}
\newblock \bibinfo{title}{Noise-adaptive diffusion sampling for inverse
  problems without task-specific tuning}.
\newblock \emph{\bibinfo{journal}{International Conference on Learning
  Representations (ICLR)}}  (\bibinfo{year}{2026}).

\bibitem{Takao2026-waltz-arxiv}
\bibinfo{author}{Takao, S.}, \bibinfo{author}{Bellchambers, G.~D.},
  \bibinfo{author}{Ye, L.}, \bibinfo{author}{Ghosh, S.} \&
  \bibinfo{author}{Michaelides, M.}
\newblock \bibinfo{title}{Noise, denoise, correct: {MCMC} posterior sampling
  with diffusion priors in three steps}.
\newblock \bibinfo{howpublished}{Preprint at https://arxiv.org/abs/2610.09407}
  (\bibinfo{year}{2026}).

\bibitem{Karras2022-edm}
\bibinfo{author}{Karras, T.}, \bibinfo{author}{Aittala, M.},
  \bibinfo{author}{Aila, T.} \& \bibinfo{author}{Laine, S.}
\newblock \bibinfo{title}{Elucidating the design space of diffusion-based
  generative models}.
\newblock \emph{\bibinfo{journal}{Advances in Neural Information Processing
  Systems 35 (NeurIPS 2022)}} \bibinfo{pages}{26565--26577}
  (\bibinfo{year}{2022}).

\bibitem{Gaspari1999-correlation}
\bibinfo{author}{Gaspari, G.} \& \bibinfo{author}{Cohn, S.~E.}
\newblock \bibinfo{title}{Construction of correlation functions in two and
  three dimensions}.
\newblock \emph{\bibinfo{journal}{Quarterly Journal of the Royal Meteorological
  Society}} \textbf{\bibinfo{volume}{125}}, \bibinfo{pages}{723--757}
  (\bibinfo{year}{1999}).

\bibitem{Ohana2024-well}
\bibinfo{author}{Ohana, R.} \emph{et~al.}
\newblock \bibinfo{title}{The {Well}: A large-scale collection of diverse
  physics simulations for machine learning}.
\newblock \emph{\bibinfo{journal}{Advances in Neural Information Processing
  Systems (NeurIPS) Datasets and Benchmarks Track}}
  \textbf{\bibinfo{volume}{37}}, \bibinfo{pages}{44989--45037}
  (\bibinfo{year}{2024}).
\newblock \bibinfo{note}{{arXiv:2412.00568}}.

\end{thebibliography}


\begin{thebibliography}{10}
\expandafter\ifx\csname url\endcsname\relax
  \def\url#1{\burl{#1}}\fi
\expandafter\ifx\csname urlprefix\endcsname\relax\def\urlprefix{URL }\fi
\providecommand{\bibinfo}[2]{#2}
\providecommand{\eprint}[2][]{\url{#2}}
\providecommand{\doi}[1]{\url{https://doi.org/#1}}
\bibcommenthead

\bibitem{Ho2020-ddpm-neurips}
\bibinfo{author}{Ho, J.}, \bibinfo{author}{Jain, A.} \&
  \bibinfo{author}{Abbeel, P.}
\newblock \bibinfo{title}{Denoising diffusion probabilistic models}.
\newblock \emph{\bibinfo{journal}{Advances in Neural Information Processing
  Systems 33 (NeurIPS 2020)}} \bibinfo{pages}{6840--6851}
  (\bibinfo{year}{2020}).

\bibitem{Song2021-score-sde-iclr}
\bibinfo{author}{Song, Y.} \emph{et~al.}
\newblock \bibinfo{title}{Score-based generative modeling through stochastic
  differential equations}.
\newblock \emph{\bibinfo{journal}{International Conference on Learning
  Representations (ICLR)}}  (\bibinfo{year}{2021}).

\bibitem{Karras2022-edm}
\bibinfo{author}{Karras, T.}, \bibinfo{author}{Aittala, M.},
  \bibinfo{author}{Aila, T.} \& \bibinfo{author}{Laine, S.}
\newblock \bibinfo{title}{Elucidating the design space of diffusion-based
  generative models}.
\newblock \emph{\bibinfo{journal}{Advances in Neural Information Processing
  Systems 35 (NeurIPS 2022)}} \bibinfo{pages}{26565--26577}
  (\bibinfo{year}{2022}).

\bibitem{Zhang2025-daps-cvpr}
\bibinfo{author}{Zhang, B.} \emph{et~al.}
\newblock \bibinfo{title}{Improving diffusion inverse problem solving with
  decoupled noise annealing}.
\newblock \emph{\bibinfo{journal}{2025 IEEE/CVF Conference on Computer Vision
  and Pattern Recognition (CVPR)}} \bibinfo{pages}{20895--20905}
  (\bibinfo{year}{2025}).

\bibitem{Calvello2025-enkf-meanfield}
\bibinfo{author}{Calvello, E.}, \bibinfo{author}{Reich, S.} \&
  \bibinfo{author}{Stuart, A.~M.}
\newblock \bibinfo{title}{Ensemble {Kalman} methods: A mean-field perspective}.
\newblock \emph{\bibinfo{journal}{Acta Numerica}}
  \textbf{\bibinfo{volume}{34}}, \bibinfo{pages}{123--291}
  (\bibinfo{year}{2025}).

\bibitem{Efron2011-tweedie}
\bibinfo{author}{Efron, B.}
\newblock \bibinfo{title}{{Tweedie}'s formula and selection bias}.
\newblock \emph{\bibinfo{journal}{Journal of the American Statistical
  Association}} \textbf{\bibinfo{volume}{106}}, \bibinfo{pages}{1602--1614}
  (\bibinfo{year}{2011}).

\bibitem{Boys2023-tmpd-arxiv}
\bibinfo{author}{Boys, B.} \emph{et~al.}
\newblock \bibinfo{title}{{Tweedie} moment projected diffusions for inverse
  problems}.
\newblock \emph{\bibinfo{journal}{Transactions on Machine Learning Research}}
  (\bibinfo{year}{2024}).
\newblock \bibinfo{note}{{arXiv:2310.06721}}.

\bibitem{Rozet2024-diem-neurips}
\bibinfo{author}{Rozet, F.}, \bibinfo{author}{Andry, G.},
  \bibinfo{author}{Lanusse, F.} \& \bibinfo{author}{Louppe, G.}
\newblock \bibinfo{title}{Learning diffusion priors from observations by
  expectation maximization}.
\newblock \emph{\bibinfo{journal}{Advances in Neural Information Processing
  Systems 37 (NeurIPS 2024)}} \bibinfo{pages}{87647--87682}
  (\bibinfo{year}{2024}).

\bibitem{Leimkuhler2018-ensemble-precond}
\bibinfo{author}{Leimkuhler, B.}, \bibinfo{author}{Matthews, C.} \&
  \bibinfo{author}{Weare, J.}
\newblock \bibinfo{title}{Ensemble preconditioning for {M}arkov chain {M}onte
  {C}arlo simulation}.
\newblock \emph{\bibinfo{journal}{Statistics and Computing}}
  \textbf{\bibinfo{volume}{28}}, \bibinfo{pages}{277--290}
  (\bibinfo{year}{2018}).

\bibitem{Leimkuhler2013-baoab}
\bibinfo{author}{Leimkuhler, B.} \& \bibinfo{author}{Matthews, C.}
\newblock \bibinfo{title}{Rational construction of stochastic numerical methods
  for molecular sampling}.
\newblock \emph{\bibinfo{journal}{Applied Mathematics Research eXpress}}
  \textbf{\bibinfo{volume}{2013}}, \bibinfo{pages}{34--56}
  (\bibinfo{year}{2013}).

\bibitem{Zheng2025-blade-arxiv}
\bibinfo{author}{Zheng, H.} \emph{et~al.}
\newblock \bibinfo{title}{{Blade}: A derivative-free {Bayesian} inversion
  method using diffusion priors}.
\newblock \emph{\bibinfo{journal}{Transactions on Machine Learning Research}}
  (\bibinfo{year}{2026}).
\newblock \bibinfo{note}{{arXiv:2510.10968}}.

\bibitem{Yao2026-posteriorbench-arxiv}
\bibinfo{author}{Yao, J.} \emph{et~al.}
\newblock \bibinfo{title}{{PosteriorBench}: From point estimates to posterior
  matching in evaluating generative inverse solvers}.
\newblock \bibinfo{howpublished}{Preprint at https://arxiv.org/abs/2609.20794}
  (\bibinfo{year}{2026}).

\bibitem{Gneiting2007-proper-scores}
\bibinfo{author}{Gneiting, T.} \& \bibinfo{author}{Raftery, A.~E.}
\newblock \bibinfo{title}{Strictly proper scoring rules, prediction, and
  estimation}.
\newblock \emph{\bibinfo{journal}{Journal of the American Statistical
  Association}} \textbf{\bibinfo{volume}{102}}, \bibinfo{pages}{359--378}
  (\bibinfo{year}{2007}).

\bibitem{Ferro2014-fair-crps}
\bibinfo{author}{Ferro, C. A.~T.}
\newblock \bibinfo{title}{Fair scores for ensemble forecasts}.
\newblock \emph{\bibinfo{journal}{Quarterly Journal of the Royal Meteorological
  Society}} \textbf{\bibinfo{volume}{140}}, \bibinfo{pages}{1917--1923}
  (\bibinfo{year}{2014}).

\bibitem{Fortin2014-spread-skill}
\bibinfo{author}{Fortin, V.}, \bibinfo{author}{Abaza, M.},
  \bibinfo{author}{Anctil, F.} \& \bibinfo{author}{Turcotte, R.}
\newblock \bibinfo{title}{Why should ensemble spread match the {RMSE} of the
  ensemble mean?}
\newblock \emph{\bibinfo{journal}{Journal of Hydrometeorology}}
  \textbf{\bibinfo{volume}{15}}, \bibinfo{pages}{1708--1713}
  (\bibinfo{year}{2014}).

\bibitem{Dirkson2026-reliability}
\bibinfo{author}{Dirkson, A.} \& \bibinfo{author}{Buehner, M.}
\newblock \bibinfo{title}{Are we misdiagnosing ensemble forecast reliability?
  {On} the insufficiency of spread-error and rank-based reliability metrics}.
\newblock \emph{\bibinfo{journal}{Quarterly Journal of the Royal Meteorological
  Society}} \textbf{\bibinfo{volume}{152}}, \bibinfo{pages}{e70186}
  (\bibinfo{year}{2026}).

\bibitem{Bonneel2015-sliced-wasserstein}
\bibinfo{author}{Bonneel, N.}, \bibinfo{author}{Rabin, J.},
  \bibinfo{author}{Peyr{\'e}, G.} \& \bibinfo{author}{Pfister, H.}
\newblock \bibinfo{title}{Sliced and {Radon} {Wasserstein} barycenters of
  measures}.
\newblock \emph{\bibinfo{journal}{Journal of Mathematical Imaging and Vision}}
  \textbf{\bibinfo{volume}{51}}, \bibinfo{pages}{22--45}
  (\bibinfo{year}{2015}).

\bibitem{Gaspari1999-correlation}
\bibinfo{author}{Gaspari, G.} \& \bibinfo{author}{Cohn, S.~E.}
\newblock \bibinfo{title}{Construction of correlation functions in two and
  three dimensions}.
\newblock \emph{\bibinfo{journal}{Quarterly Journal of the Royal Meteorological
  Society}} \textbf{\bibinfo{volume}{125}}, \bibinfo{pages}{723--757}
  (\bibinfo{year}{1999}).

\bibitem{Lorenz1963-deterministic}
\bibinfo{author}{Lorenz, E.~N.}
\newblock \bibinfo{title}{Deterministic nonperiodic flow}.
\newblock \emph{\bibinfo{journal}{Journal of the Atmospheric Sciences}}
  \textbf{\bibinfo{volume}{20}}, \bibinfo{pages}{130--141}
  (\bibinfo{year}{1963}).

\bibitem{Peebles2023-dit}
\bibinfo{author}{Peebles, W.} \& \bibinfo{author}{Xie, S.}
\newblock \bibinfo{title}{Scalable diffusion models with transformers}.
\newblock \emph{\bibinfo{journal}{2023 IEEE/CVF International Conference on
  Computer Vision (ICCV)}} \bibinfo{pages}{4172--4182} (\bibinfo{year}{2023}).

\bibitem{Gordon1993-bootstrap-pf}
\bibinfo{author}{Gordon, N.~J.}, \bibinfo{author}{Salmond, D.~J.} \&
  \bibinfo{author}{Smith, A. F.~M.}
\newblock \bibinfo{title}{Novel approach to nonlinear/non-{Gaussian} {Bayesian}
  state estimation}.
\newblock \emph{\bibinfo{journal}{IEE Proceedings F Radar and Signal
  Processing}} \textbf{\bibinfo{volume}{140}}, \bibinfo{pages}{107--113}
  (\bibinfo{year}{1993}).

\bibitem{burns2020dedalus}
\bibinfo{author}{Burns, K.~J.}, \bibinfo{author}{Vasil, G.~M.},
  \bibinfo{author}{Oishi, J.~S.}, \bibinfo{author}{Lecoanet, D.} \&
  \bibinfo{author}{Brown, B.~P.}
\newblock \bibinfo{title}{{Dedalus}: A flexible framework for numerical
  simulations with spectral methods}.
\newblock \emph{\bibinfo{journal}{Physical Review Research}}
  \textbf{\bibinfo{volume}{2}}, \bibinfo{pages}{023068} (\bibinfo{year}{2020}).

\bibitem{Hersbach2020-era5}
\bibinfo{author}{Hersbach, H.} \emph{et~al.}
\newblock \bibinfo{title}{The {ERA5} global reanalysis}.
\newblock \emph{\bibinfo{journal}{Quarterly Journal of the Royal Meteorological
  Society}} \textbf{\bibinfo{volume}{146}}, \bibinfo{pages}{1999--2049}
  (\bibinfo{year}{2020}).

\bibitem{Rasp2024-weatherbench2}
\bibinfo{author}{Rasp, S.} \emph{et~al.}
\newblock \bibinfo{title}{{WeatherBench} 2: A benchmark for the next generation
  of data-driven global weather models}.
\newblock \emph{\bibinfo{journal}{Journal of Advances in Modeling Earth
  Systems}} \textbf{\bibinfo{volume}{16}}, \bibinfo{pages}{e2023MS004019}
  (\bibinfo{year}{2024}).

\bibitem{ONeill2021-parflow-conus}
\bibinfo{author}{O'Neill, M. M.~F.}, \bibinfo{author}{Tijerina, D.~T.},
  \bibinfo{author}{Condon, L.~E.} \& \bibinfo{author}{Maxwell, R.~M.}
\newblock \bibinfo{title}{Assessment of the {ParFlow-CLM} {CONUS} 1.0
  integrated hydrologic model: evaluation of hyper-resolution water balance
  components across the contiguous {United States}}.
\newblock \emph{\bibinfo{journal}{Geoscientific Model Development}}
  \textbf{\bibinfo{volume}{14}}, \bibinfo{pages}{7223--7254}
  (\bibinfo{year}{2021}).

\bibitem{Defnet2024-hf-hydrodata}
\bibinfo{author}{Defnet, A.} \emph{et~al.}
\newblock \bibinfo{title}{{hf\_hydrodata}: A {Python} package for accessing
  hydrologic simulations and observations across the {United States}}.
\newblock \emph{\bibinfo{journal}{Journal of Open Source Software}}
  \textbf{\bibinfo{volume}{9}}, \bibinfo{pages}{6623} (\bibinfo{year}{2024}).

\end{thebibliography}
\end{document}